\documentclass[11pt,reqno]{amsart}
\usepackage[a4paper,hcentering,textwidth=158mm,textheight=241mm,includehead,headsep=7mm,footskip=10mm]{geometry}
\usepackage{amsmath,amssymb}
\usepackage{microtype}
\usepackage{tikz}
\usepackage{caption}
\usepackage{needspace}
\usepackage[hidelinks]{hyperref}
\ifdefined\pdfglyphtounicode
  \pdfglyphtounicode{parenleftbig}{0028}
  \pdfglyphtounicode{parenrightbig}{0029}
\fi
\hypersetup{bookmarksnumbered=true,pdftitle={Strong locality and sharp insertion radii for unitary vertex operator algebras},pdfauthor={Hao Wang and Jiang Yang}}
\newtheorem{theorem}{Theorem}[section]
\newtheorem{corollary}[theorem]{Corollary}
\newtheorem{lemma}[theorem]{Lemma}
\newtheorem{proposition}[theorem]{Proposition}
\theoremstyle{definition}
\newtheorem{definition}[theorem]{Definition}
\theoremstyle{remark}\newtheorem{remark}[theorem]{Remark}
\newcommand{\Om}{\Omega}
\newcommand{\HH}{\mathcal H}
\newcommand{\Vle}[1]{V_{\le #1}}
\newcommand{\BH}{\mathcal B(\HH)}
\newcommand{\opdom}{\operatorname{Dom}}
\newcommand{\gproj}[1]{\mathsf{P}(#1)}
\newcommand{\norm}[1]{\lVert #1\rVert}
\newcommand{\Z}{\mathbb Z}
\newcommand{\C}{\mathbb C}
\newcommand{\D}{\mathbb D}
\newcommand{\CP}{\mathbb P^1(\C)}
\newcommand{\LL}{L_0}
\newcommand{\Dom}{\mathcal D}
\newcommand{\Sch}{\mathcal S}
\newcommand{\sm}{\mathcal H^\infty}
\newcommand{\supp}{\operatorname{supp}}
\newcommand{\dist}{\operatorname{dist}}
\newcommand{\Int}{\operatorname{int}}
\numberwithin{equation}{section}
\title[Strong locality and sharp insertion radii]{Strong locality and sharp insertion radii\\for unitary vertex operator algebras}
\author{Hao Wang}
\author{Jiang Yang}
\newcommand{\WangMail}{whaomath@nwu.edu.cn}
\newcommand{\YangMail}{yangjiangdy@126.com}
\thanks{Hao Wang (corresponding author), School of Mathematics, Northwest University, Xi'an 710127, Shaanxi, China. Email \texttt{\WangMail}.}
\thanks{Jiang Yang, School of Mathematical Sciences, Guangxi Minzu University, Nanning 530006, Guangxi, China. Email \texttt{\YangMail}.}
\newcommand*{\FundingText}{The authors received no specific funding for this work.}
\newcommand*{\ConflictText}{The authors declare that they have no competing interests relevant to this work.}
\newcommand{\wn}[2]{\lVert #2\rVert_{[#1]}}
\newcommand{\op}{\mathrm{op}}
\date{}
\newcommand{\dif}{\mathop{}\!\mathrm{d}}
\newcommand{\Gr}{\operatorname{Gr}}
\newcommand{\doi}[1]{\url{https://doi.org/#1}}
\begin{document}

\begin{abstract}
We prove strong locality for simple unitary vertex operator
algebras in the vacuum representation and determine the sharp
exponential weights for two insertions in a disc. The first
estimate concerns a disc of center $2/3$ and radius $1/3$,
with a second insertion at the origin. Comparing two cuts
of a four-point sphere gives an exponential bound in the
energies of the labels. We iterate this bound on concentric
annuli and control the change to logarithmic coordinates
by the circle mean of a Schwarzian derivative. A moment
argument then removes the weight on the state in the tangent
disc. We obtain polynomial energy bounds and prove strong
commutation of closed smeared fields by a localized heat
evolution. We use the split property of the resulting conformal net
to bound insertions from disjoint closed discs. A second
cut on the doubled sphere treats the case of contact. At positive central
charge, weighting the state at the origin by $R^{L_0}$ gives
a bounded bilinear map exactly for $R\ge3$. Boundedness on
the Hilbert tensor product requires $R>3$ and holds throughout
that range. At $R=3$ the map from the weighted state space
to bounded insertion operators is noncompact. Its vacuum
coefficient, viewed as an operator into the continuous
linear dual of the Hilbert space, has essential norm one.
\end{abstract}
\maketitle

\section{Introduction}\label{sec:setup}

A chiral field can be local in two different senses. In a vertex
operator algebra (VOA), locality is the formal identity
\[
 (z-w)^N[Y(a,z),Y(b,w)]=0
\]
for a sufficiently large integer $N$ depending on the states
$a,b$ \cite{B,FHL}. In the operator-algebraic description, each
interval of the circle carries a von Neumann algebra, and the
algebras of disjoint intervals commute~\cite{GF,HK}. A unitary
structure on a VOA supplies a Hilbert space on which to compare
these assertions~\cite{DL}. There are two analytic obstacles.
The modes must first satisfy estimates that permit smearing by
smooth functions. One must then pass from commutation on smooth
vectors to commutation of the algebras generated by the closed
fields. Nelson's example~\cite{Nelson} shows why a common invariant
core alone cannot justify this passage, even for essentially
self-adjoint operators.

Carpi, Kawahigashi, Longo and Weiner~\cite{CKLW} call a unitary
VOA \emph{strongly local} when it satisfies polynomial energy
bounds and the resulting local algebras commute for disjoint
intervals. They conjectured that every simple unitary VOA
has this property. The first statement below addresses their
conjecture. The second follows from their construction of a
conformal net.

\begin{theorem}\label{thm}
Every simple unitary vertex operator algebra is strongly local.
Its smeared fields generate an irreducible conformal net on its
Hilbert completion.
\end{theorem}

We work in the vacuum representation and assume neither strong
rationality nor finite generation. We make no claim of priority
for the general strong locality assertion.

\Needspace{10\baselineskip}
Let $\HH$ be the Hilbert completion of $V$, let $\LL$ be the
conformal Hamiltonian and let $Y$ denote the state-field
correspondence. For $R>0$ and $u\in V$ write
$\wn{R}{u}=\norm{R^{\LL}u}$. For $R\ge1$ denote by $\mathcal V_R$
the domain of $R^{\LL}$ in $\HH$ with this norm. We first
give the state at the origin an exponential weight, leaving
the second state in its original Hilbert norm.

\begin{theorem}\label{tangent}
Let $V$ be a simple unitary VOA. There are constants $R>1$ and
$K\ge1$, depending only on $V$, such that
\begin{equation}\label{S}
 S_u v=Y(3^{-\LL}v,2/3)u,\qquad \norm{S_u v}\le K\wn{R}{u}\norm v\qquad(u,v\in V).
\end{equation}
Thus each $S_u$ acts boundedly on $\HH$, and $u\mapsto S_u$
extends uniquely to a bounded linear map from $\mathcal V_R$
to $\BH$ of norm at most $K$.
\end{theorem}

The map $z\mapsto(2+z)/3$ carries the unit disc onto a disc
tangent to it at $1$. The state $v$ travels with this disc,
while $u$ remains at the origin. In \emph{Integrable VOAs}
[\href{https://arxiv.org/abs/2612.14770v1}{arXiv:2612.14770v1}],
Henriques and Tener identify boundedness in $v$ for each
fixed $u$ as a criterion for strong locality. We prove
\eqref{S} and derive locality from it in Sections~\ref{sec:four}
and~\ref{sec:direct}. Any finite base $R>1$ in \eqref{S} suffices
for this argument.

To determine the smallest base, we use the split property
of the resulting net. The distinction between the bilinear norm and the Hilbert tensor
norm occurs precisely at the threshold.

\begin{theorem}\label{sharp}
Let $V$ be a simple unitary VOA of central charge $c>0$. For $R>0$
the following assertions hold.
\begin{enumerate}
\item[\textup{(a)}] There is a constant $K_R<\infty$ with
$\norm{S_u v}\le K_R\wn{R}{u}\norm v$ for all $u,v\in V$ if and only if $R\ge3$.
For each $R\ge3$ the resulting map $u\mapsto S_u$ extends
boundedly from $\mathcal V_R$ to $\BH$.
\item[\textup{(b)}] The linear map $u\otimes v\mapsto S_{R^{-\LL}u}v$
extends boundedly from the Hilbert tensor product
$\HH\otimes_2\HH$ to $\HH$ if and only if $R>3$.
\item[\textup{(c)}] For $R\ge3$, the map $\mathcal V_R\to\BH$ from
\textup{(a)} is compact if and only if $R>3$. For any positive sequence
$w_d=o(3^d)$ there is no finite $C$ such that
\[
 \norm{S_uv}\le C\left(\sum_{d\ge0}w_d^2\norm{u_d}^2\right)^{1/2}\norm v \qquad(u=\textstyle\sum_d u_d\in V,\ u_d\in V_d,\ v\in V).
\]
\end{enumerate}
\end{theorem}

At positive central charge the vacuum coefficient detects
the loss of compactness. For two insertions with radii $a,b>0$ and separation $z>0$,
it defines an operator from $\HH$ to the continuous linear
dual $\HH^*$ whenever $a+b\le z$. Proposition~\ref{weaktest}
shows that its norm is one throughout this range. Its distance
to the compact operators is zero for $a+b<z$ and one at
contact. In the strict case we determine all its singular
values and recover the vacuum character from the squared norm
of its linearization on the Hilbert tensor product. At contact
we pair two translates of the stress tensor
whose distances from the point of contact agree in the output
coordinate. Proposition~\ref{finitecost} quantifies the failure
of the Hilbert tensor bound at $R=3$ on a finite set of modes.

The geometry behind the result also gives sharp weights on
a line. For real centers $x_1<\cdots<x_k$ and radii $r_i>0$,
Theorem~\ref{realsharp} bounds the correlation by
$K_0^{k-1}\prod_i\wn{1/r_i}{v_i}$ whenever
$r_j+r_{j+1}\le x_{j+1}-x_j$. The constant $K_0$ depends
only on $V$. At positive central charge these inequalities are
necessary. Corollary~\ref{tensorline} shows that strict inequalities
characterize boundedness in the Hilbert tensor norm.

\subsection{Relation to other results}
For the moonshine module of Frenkel, Lepowsky and Meurman~\cite{FLM}, the smeared fields yield the moonshine net of
Kawahigashi and Longo~\cite{CKLW,KL}. In this and many other
examples one can establish strong locality by finding a suitable
family of generators of low weight~\cite{CKLW}. Carpi, Tanimoto
and Weiner~\cite{CTW,CTWe} developed local energy bounds to treat
fields of higher weight, including the weight-three generator in
unitary vacuum representations of the $\mathcal W_3$-algebra. Carpi and Tomassini~\cite{CT}
transfer energy bounds from a fixed-point subalgebra under a
compact group. Carpi and Gaudio~\cite{CG} established strong
graded locality for unitary minimal $W$-algebras. In the strongly
rational case the OpenAI preprint~[\href{https://github.com/openai/math/tree/main/preprints/Strongly-rational-unitary-vertex-operator-algebras-and-conformal-nets-September-25-2026}{Math~Release~280}] proposes a proof of
strong locality together with results on the representation
theory of the resulting net.

Several results explain the role of the two analytic steps in
this problem. Raymond, Tanimoto and Tener~\cite{RTT} relate
unitary vertex algebras to M\"obius-covariant Wightman fields of
uniformly bounded order. Domain questions for intertwining
operators also enter the study of strong braiding~\cite{Gui}.
In the reverse direction, Fredenhagen and J\"or{\ss}~\cite{FJ}
constructed pointlike fields from local algebras. For the net of
a simple strongly local VOA this construction recovers the
smeared quasi-primary fields~\cite{CKLW}. Geometric approaches
to the correspondence use bounded operators attached to
conformal embeddings~\cite{Ten}. Recent work of Henriques and
Tener constructs a unitary VOA and a genus-zero functorial
theory from a conformal net~[\href{https://arxiv.org/abs/2507.20735v3}{arXiv:2507.20735v3}, \href{https://arxiv.org/abs/2608.24437v1}{arXiv:2608.24437v1}]. For the affine
Heisenberg vertex algebra, Moriwaki~[\href{https://arxiv.org/abs/2603.06491v1}{arXiv:2603.06491v1}] identifies the operation
of two separated affine discs with the vertex product of two
dilated states. Our use of the
Virasoro algebra is influenced by Henriques and Tener's
\emph{Integrating positive energy representations of the Virasoro
algebra}~[\href{https://arxiv.org/abs/2506.08684v1}{arXiv:2506.08684v1}]. We construct the circle evolutions used
here by energy truncation and derive the required cut formula
by comparing the interior and exterior velocities of a moving
curve. This avoids a representation theorem for general
parametrized annuli in the proof of Theorem~\ref{thm}.

\subsection{How the endpoint estimate arises}
Our proof of the tangent-disc estimate starts with a recursion for the norm of
a two-insertion vector. The low grades in one cut involve a smaller
energy cutoff in a second cut. For the remaining grades we move the
cutting curve. This supplies enough decay to use one annulus width
for all the states of $V$. The resulting bound can be iterated with
an arbitrary number of insertions.

Let $f(z)=(2+z)/3$. Insert $u$ at zero in the region between
the two circles $f(S^1)$ and $S^1$, and denote the resulting
action by $S$. Reflect this marked annulus and attach it to the
original one. Write $B=S^\dagger S$ for the composite on the
span of disc vectors. A half-plane coordinate
sends the tangency point to infinity. In this coordinate each
application of $B$ translates the previous points by four and
inserts two new fields. Thus $\langle v,B^n v\rangle$ is a
correlation of $2n+2$ fields on a line. The only two insertions
involving $v$ are the endpoints.

The main issue is to keep the rate of growth in $n$ independent
of the energy of $v$. A uniform bound in the ordinary Hilbert
norm of a single varying label fails even for four insertions
(Remark~\ref{weightsmatter}). Instead, Proposition~\ref{line}
assigns an exponential weight to each label separately. For
the moment configuration this gives
\[
 0\le\langle v,B^n v\rangle \le (K\wn{R}{v})^2(K\wn{R}{u})^{2n}.
\]
For a fixed unit vector $v\in V$, successive applications of
Cauchy--Schwarz bound $\norm{S_u v}^2$ by the $2^j$-th root of
the moment of order $2^j$. The endpoint contribution tends to
one for this fixed vector. Only at this point do we take the supremum over $v$.

The passage from \eqref{S} to locality uses two scales.
Section~\ref{sec:direct} first straightens a strictly positive
rotation speed and then lets it vanish away from one of the
fields. The transformed test function concentrates on a short
arc. In each output grade, the change of the label supplies
exactly the power of the arc length needed to offset growth
of the regularized field. We first close the field graph
at fixed positive time and only then send time to zero. Section~\ref{sepsection}
then uses the split property and finite rotation averages to
construct the operation of two separated discs. The cut in
Fig.~\ref{fig:cut} reduces the remaining contact case to two
such operations.

\section{Fields, Hilbert spaces and sewing}\label{sec:prelim}
\subsection{Conventions and energy estimates}

We work over $\C$ and use the VOA conventions of~\cite{CKLW,FHL}, with vacuum
$\Om$, conformal vector $\omega$ and central charge $c$. The vacuum and
translation identities give
\[
 Y(\Om,z)=1,\qquad Y(a,z)\Om=e^{zL_{-1}}a,\qquad Y(L_{-1}a,z)=\partial_zY(a,z).
\]
The stress-energy field $T(z)=Y(\omega,z)=\sum_{n\in\Z}L_n z^{-n-2}$ satisfies
\[
 [L_m,L_n]=(m-n)L_{m+n}+\frac{c}{12}(m^3-m)\delta_{m+n,0}\,\mathrm{id}.
\]
For $a\in V_d=\ker(\LL-d)$ the shifted modes are given by
\[
 Y(a,z)=\sum_{n\in\Z}a_n z^{-n-d},\qquad a_n V_m\subset V_{m-n},\qquad \omega_n=L_n .
\]
We extend $a_n$ linearly in $a$, so that $Y(z^{\LL}a,z)=\sum_n a_nz^{-n}$ even
for an inhomogeneous state.

\begin{definition}\label{unitary}
A VOA is \emph{unitary} if it carries a positive definite invariant Hermitian
form with $\norm\Om=1$ \cite{CKLW}. We take the second variable to be linear.
In terms of modes, invariance means that there is an antilinear VOA
automorphism $\Theta$ such that, for $a,\xi,\eta\in V$ and $n\in\Z$,
\begin{equation}\label{adjmode}
 \langle\eta,a_n\xi\rangle=\langle(a^\sharp)_{-n}\eta,\xi\rangle, \qquad a^\sharp=e^{L_1}(-1)^{\LL}\Theta a .
\end{equation}
We call $\Theta$ the PCT operator (parity, charge conjugation
and time reversal). We call $V$
\emph{simple} if its only ideals are $0$ and $V$.
\end{definition}

The coordinate adjoint of a homogeneous field of weight $d$
uses the state $e^{\bar z L_1}(-\bar z^{-2})^d\Theta a$ at $1/\bar z$
\cite{CKLW}. In its $L_1^j$ term the state has weight $d-j$.
The power accompanying its mode $m$ is
$\bar z^{j-2d}\bar z^{m+d-j}=\bar z^{m-d}$.
Comparison with $\bar z^{-n-d}$ selects $m=-n$ and gives
\eqref{adjmode}, including the order of the two factors in $a^\sharp$.
This computation is coefficientwise on finite-energy vectors.
In the adjoint convention of \cite{CKLW} the inverse of the
PCT operator occurs first. Writing $\theta$ for that operator gives
$\Theta=\theta^{-1}$ in \eqref{adjmode}. The uniqueness and
involution result of \cite{CKLW} gives $\theta^{-1}=\theta$ and
antiunitarity. This operator fixes the conformal vector and
commutes with all $L_n$. Since $\Theta\omega=\omega$ and $L_1\omega=0$, the
adjoint identity
pairs $L_n$ with $L_{-n}$ on $V$. The Virasoro relation gives
$\norm{\omega}^2=\langle\Om,L_2L_{-2}\Om\rangle=c/2$, so $c\ge0$. Unless
stated otherwise, $V$ is simple and unitary. By~\cite{CKLW} it is of conformal field theory (CFT) type,
so that
\[
 V=\bigoplus_{h\ge0}V_h,\qquad \LL|_{V_h}=h\,\mathrm{id},\qquad V_0=\C\Om,\qquad \dim V_h<\infty .
\]
We write $\HH$ for the Hilbert completion and denote the self-adjoint closure
of the grading operator on $\HH$ by the same symbol $\LL$. For
$h,d\in\Z_{\ge0}$ let $\Pi_h$ be the orthogonal projection onto $V_h$ and put
\[
 P_d=\sum_{h=0}^d\Pi_h,\qquad \Vle{d}=P_d\HH=\bigoplus_{h=0}^d V_h,\qquad V=\bigcup_{d\ge0}\Vle{d}.
\]
We set $V_h=0$ and $\Pi_h=0$ for $h<0$. Every $v\in V$ has finite energy.
Since $\Theta$ commutes with $\LL$, each $\Vle{d}$ is $\Theta$-invariant.
For $R\ge1$ write
\begin{equation}\label{expnorm}
 \wn{R}{a}=\norm{R^{\LL}a} =\left(\sum_{h\ge0}R^{2h}\norm{\Pi_ha}^2\right)^{1/2},\qquad \mathcal V_R=\opdom(R^{\LL}).
\end{equation}
For $0<R<1$ the same finite sum defines $\wn{R}{\cdot}$ on $V$.
For $R\ge1$ the map $a\mapsto R^{\LL}a$ is an isometry onto $\HH$ since
$R^{-\LL}$ is a bounded inverse defined on all of $\HH$.
Thus $\mathcal V_R$ is complete.
Spectral truncation is dense in $\mathcal V_R$ for this norm since
the tail of the defining series tends to zero.

For $j\in\Z_{\ge0}$ put
\[
 \HH_j=\opdom((1+\LL)^j),\qquad \norm{\xi}_{\HH_j}=\norm{(1+\LL)^j\xi},\qquad \sm=\bigcap_{j\ge0}\HH_j .
\]
Here $\HH_0=\HH$ and $\sm$ is the space of smooth vectors for $\LL$. The
subscript of $\HH_j$ measures regularity, whereas the subscript of $V_h$
denotes energy. For $\xi\in\HH_j$ we have $P_N\xi\to\xi$ in $\HH_j$ by the
orthogonal sum formula for its norm.

\begin{lemma}\label{virbound}
There is a constant $b_c$ such that for $j\in\Z$ and $h\ge0$,
\[
 \norm{L_j\Pi_h}\le b_c(1+|j|)^{3/2}(1+h).
\]
Consequently the stress-energy field has a polynomial energy bound.
\end{lemma}
\begin{proof}
For $j>0$ and $x\in V_h$ the commutator and the adjoint relation give
\[
 \norm{L_{-j}x}^2=\norm{L_jx}^2+ \big(2jh+c(j^3-j)/12\big)\norm{x}^2 .
\]
Set $b(h)=\norm{L_{-j}\Pi_h}^2$, taking $b(h)=0$ for $h<0$.
The reverse blocks are adjoints, so $\norm{L_j\Pi_h}^2=b(h-j)$.
Taking the supremum on $V_h$ gives
$b(h)\le b(h-j)+2jh+c(j^3-j)/12$, also for a zero grade.
There are at most $1+\lfloor h/j\rfloor$ nonnegative grades in
this recursion. Each summand is bounded by its value at $h$. Thus
\[
 b(h)\le (1+h/j)\big(2jh+c(j^3-j)/12\big) \le (2+c/12)(1+j)^3(1+h)^2.
\]
This also bounds $b(h-j)$ by the same right hand side. For $j=0$
use $\norm{\LL\Pi_h}\le h$. For fixed $j$ the nonzero outputs of
the different input grades are orthogonal. Squaring, summing and
taking square roots therefore gives the asserted bound on $V$ with
$\norm{(1+\LL)x}$ in place of $(1+h)\norm{x}$.
\end{proof}

\subsection{Smearing and strong locality}
Write $\D=\{z\in\C:|z|\le1\}$, $\D^\circ=\Int\D$ and $S^1=\partial\D$. We
integrate on $S^1$ with $\dif\sigma(e^{i\theta})=\dif\theta/(2\pi)$.

\begin{definition}\label{defenergy}
We call $V$ \emph{energy-bounded}~\cite{CKLW} if each $a\in V$ satisfies a
\emph{polynomial energy bound}. This means that there exist $C_a\ge0$ and
$s,k\in\Z_{\ge0}$ such that
\begin{equation}\label{energydef}
 \norm{a_n\xi}\le C_a(1+|n|)^s\norm{(1+\LL)^k\xi} \qquad(n\in\Z,\ \xi\in V).
\end{equation}
\end{definition}

Since every state is a finite sum of homogeneous states, one can check
\eqref{energydef} on homogeneous states. Suppose that $a$ and $a^\sharp$
satisfy this bound. For $h\in C^\infty(S^1)$ put, as in~\cite{CKLW},
\begin{equation}\label{smear}
 X_0(a,h)\xi=\sum_{n\in\Z}\widehat h(n)a_n\xi,\qquad \widehat h(n)=\int_{S^1} h(z)z^{-n}\,\dif\sigma(z) \qquad(\xi\in V).
\end{equation}
For each integer $l>0$, integration by parts $l$ times bounds
$|\widehat h(n)|$ by $|n|^{-l}\sup|\partial_\theta^l h|$ when
$n\ne0$. Choosing $l>s+1$ makes the sum of the norms in
\eqref{smear} finite by \eqref{energydef}. Since $\widehat{\bar h}(-n)=\overline{\widehat h(n)}$, \eqref{adjmode} gives
\begin{equation}\label{formsmear}
 \langle\eta,X_0(a,h)\xi\rangle =\langle X_0(a^\sharp,\bar h)\eta,\xi\rangle\qquad(\eta,\xi\in V).
\end{equation}
Thus $X_0(a,h)^*$ is densely defined. We write $X(a,h)=\overline{X_0(a,h)}$
for the closed smeared field. Lemma~\ref{virbound} already allows us to smear
the Virasoro field.

Write $\BH$ for the bounded operators on $\HH$. For a von Neumann algebra
$M\subset\BH$ let $M'$ be its commutant. A closed densely defined operator $F$
is \emph{affiliated} with $M$ if every unitary in $M'$ preserves its domain
and commutes with it there. Let $\Gr(F)=\{(\xi,F\xi):\xi\in\opdom F\}$ and let
$\gproj F$
be its orthogonal projection in $\HH\oplus\HH$. We spell out
the connection with the standard definition in~\cite{CKLW},
since we will apply it to fields which need not be normal.

\begin{lemma}\label{graphs}
The four entries of $\gproj F$ generate the least von Neumann
algebra with which $F$ is affiliated. This algebra is
\[
 W^*(F)=\{D\in\BH:DF\subset FD,\ D^*F\subset FD^*\}'.
\]
\end{lemma}
\begin{proof}
Write $N$ for the algebra generated by the entries.
The inclusion $DF\subset FD$ means that $D$ preserves
$\opdom F$ and $DF\xi=FD\xi$ there. Equivalently,
$D\oplus D$ preserves $\Gr(F)$. Adding the same condition
for $D^*$ says that the graph also has invariant orthogonal
complement, which is equivalent to
\[
 (D\oplus D)\gproj F=\gproj F(D\oplus D).
\]
Taking the four entries gives exactly $D\in N'$. The
bicommutant theorem proves the displayed formula for $N$.
Every unitary in $N'$ thus preserves the domain and commutes
with $F$, so $F$ is affiliated with $N$. If it is affiliated
with another von Neumann algebra $M$, the same argument for
every unitary in $M'$ and its adjoint places these unitaries
in $N'$. They generate $M'$, hence $M'\subset N'$ and
$N\subset M$.
\end{proof}

\Needspace{10\baselineskip}
\begin{definition}\label{deflocal}
Let $I$ be a nonempty, nondense open arc of $S^1$. For an energy-bounded $V$ put
\[
 \mathcal A_V(I)= \bigvee\{W^*(X(a,h)): a\in V,\ h\in C^\infty(S^1),\ \supp h\subset I\}.
\]
Here $\bigvee$ denotes the von Neumann algebra generated by the indicated
family. The VOA is \emph{strongly local} if it is energy-bounded and
\[
 \mathcal A_V(I)\subset\mathcal A_V(J)' \qquad\text{whenever }I\cap J=\varnothing .
\]
By isotony this is equivalent to the condition with $J=\Int(S^1\setminus I)$ in~\cite{CKLW}.
\end{definition}

Recall the conventions of~\cite{CKLW}. A M\"obius covariant net on $S^1$
assigns a von Neumann algebra to each arc, respects inclusion and satisfies
locality for disjoint arcs. It has a strongly continuous unitary M\"obius
action implementing covariance, with nonnegative rotation generator and an
invariant unit vector cyclic for the global algebra. A \emph{conformal net}
also has a strongly continuous projective unitary action of the
orientation-preserving diffeomorphisms extending the M\"obius action. It
transports each interval algebra to that of the image interval, and a
diffeomorphism fixing an interval pointwise acts trivially on its algebra.
Irreducibility means that the global algebra is $\BH$.

\subsection{Transport by smooth circle maps}\label{realtransport}
We give the analytic details of the circle action needed below.
We use $\Sch$ for the Schwarzian, defined by
$\Sch f=f'''/f'-3(f''/f')^2/2$.
For real $x$ write $z=e^{ix}$, put $Q=1+\LL$, and on $\sm$ write
\[
 \mathcal T(x)=\sum_n L_ne^{-inx},\qquad T[b]=X(\omega,b)|_{\sm},\qquad D(b)=iT[b].
\]
Here $\mathcal T$ is an operator-valued distribution on smooth
vectors. We justify the restriction in the definition of $T[b]$.
On a nonzero block, $1+h-n\le(1+h)(1+|n|)$. Orthogonality of the
ranges for fixed $n$ and Lemma~\ref{virbound} give
\[
 \norm{L_n\xi}_{\HH_j}\le b_c(1+|n|)^{j+3/2}\norm{\xi}_{\HH_{j+1}}\qquad(\xi\in V).
\]
Thus the series $\sum_n\widehat b(n)L_n$ converges in operator
norm from $\HH_{j+1}$ to $\HH_j$. Approximating by $P_N\xi$
and using closedness of $X(\omega,b)$ identifies its sum on
$\sm$ with $T[b]$. The commutator with $Q$ adds a factor $-n$.
Rapid Fourier decay gives the same continuity for $[Q,D(b)]$,
with both bounds controlled by finitely many derivatives of $b$.
Passing to the limit in \eqref{formsmear} on the same truncations
gives $D(b)^*|_{\sm}=-D(\bar b)$.

\begin{lemma}\label{gal}
On a compact time interval let $b_t$ depend smoothly on
time and angle. Suppose $B_t=D(b_t)$ satisfies
$\Re\langle x,B_t x\rangle\le M\norm x^2$ for all $x\in\sm$.
For $s\le t$ there is a unique evolution
$U(t,s)$ solving $\dot x=B_t x$ with $U(s,s)=1$ on $\sm$.
It extends to a bounded, strongly continuous evolution on
every $\HH_j$.
On $\sm$ its derivatives in the two endpoints are
$B_tU(t,s)$ and $-U(t,s)B_s$. These evolutions converge strongly
on each level when the coefficients converge smoothly with a
common numerical bound. For real $b_t$ the evolution is unitary on $\HH$
and boundedly invertible on every $\HH_j$.
\end{lemma}
\begin{proof}
Solve first on $P_N\HH$ with generator $B_{t,N}=P_N B_tP_N$.
On $\sm$ the identity
\[
 [Q^j,B_t]Q^{-j}=\sum_{\ell=0}^{j-1} Q^\ell[Q,B_t]Q^{-\ell-1}
\]
gives an operator bounded on $\HH$, uniformly in $t$. The
rightmost power sends $\HH$ to $\HH_{\ell+1}$ and the bracket
takes that space to $\HH_\ell$. The same norm bound holds after
compression since $P_N$ commutes with $Q$. Differentiating the
squared $\HH_j$ norm bounds its derivative by $2(M+C_j)$ times that
squared norm. Thus $U_N(t,s)$ has norm at most
$e^{(M+C_j)(t-s)}$ on level $j$.

Start with $a\in\sm$ and $x_N(t)=U_N(t,s)P_Na$. For $N>L$ the
difference $P_Lx_N-x_L$ has zero initial value and solves the
compressed equation at cutoff $L$ with extra term $P_L B_t(1-P_L)x_N$.
Its forcing in $\HH_j$ is bounded by $C(1+L)^{-1}\norm a_{\HH_{j+2}}$,
by the preceding estimate and the spectral tail bound from
$\HH_{j+2}$ to $\HH_{j+1}$. Integrating the finite system gives
the same order for the difference, uniformly in the endpoints.
The tail $(1-P_L)x_N$ satisfies the same bound in $\HH_j$,
using the uniform estimate one level higher. The limit
therefore exists in every $\HH_j$, uniformly on the closed
time triangle. It is jointly continuous there. To pass to
the integral equation, write $x$ for the limit and use
\[
 P_N B_t x_N-B_tx=P_N B_t(x_N-x)-(1-P_N)B_tx .
\]
The first term tends uniformly to zero in $\HH_j$ by convergence
in $\HH_{j+1}$ and the second by the uniform bound on $x$ in
$\HH_{j+2}$. The limiting integrand is continuous, giving
the forward derivative on each level. The numerical bound applied to the difference of
solutions proves uniqueness and the composition law. The latter
and the integral equation give the initial-time derivative by
taking difference quotients at $s$. For $h>0$ use
$U(t,s+h)(1-U(s+h,s))a/h$. From the other side use the same
identity with $s-h$ in place of $s$.

Density and the uniform bounds give strong continuity on each level.
For two generators, differentiating $U_1(t,r)U_2(r,s)a$
in $r$ and taking the difference of the endpoint values
shows that $(U_1(t,s)-U_2(t,s))a$ for $a\in\sm$ is the integral of
$U_1(t,r)(B_{1,r}-B_{2,r})U_2(r,s)a$. The integrand on level $j$
is bounded by a constant times
$\norm{B_{1,r}-B_{2,r}}_{\HH_{j+1}\to\HH_j}\norm a_{\HH_{j+1}}$.
For smoothly convergent velocities the constants are uniform,
since the commutator bounds use only finitely many derivatives.
Thus the integral tends uniformly to zero.
Density proves the convergence assertion. For a real velocity
the generator is skew-symmetric on $\sm$, and the reverse equation
with negated velocity has the same estimates. Norm conservation
and uniqueness in both directions give mutually inverse
isometries on $\HH$. On higher levels the bounds for both
evolutions give bounded invertibility.
\end{proof}

Throughout, an angle lift means a smooth function $\gamma$
with $\gamma'>0$ and $\gamma(x+2\pi)=\gamma(x)+2\pi$.
For a smooth path of such lifts put $v_t=\dot\gamma_t\circ \gamma_t^{-1}$. If $\gamma_0$ is the identity, let $U_0=1$ and integrate
$\dot U_t=D(v_t)U_t$. For paths ending at the identity we
can instead impose $U_1=1$ and integrate backwards. An
arbitrary initial lift can be reached first by linear
interpolation from the identity. In that case use the terminal
unitary of the interpolation as initial value. Write
$\Sch_x$ for the Schwarzian with derivatives in $x$.

\begin{lemma}\label{stresscov}
On $\sm$ as distributions, with $\gamma=\gamma_t$, one has
\begin{equation}\label{angstress}
 U_t\mathcal T(x)U_t^*=\gamma'(x)^2\mathcal T(\gamma(x))+ E_\gamma(x)\,1 ,
\end{equation}
where
\[
 E_\gamma=\frac c{24}(1-\gamma'^2)-\frac c{12}\Sch_x\gamma .
\]
In particular $U_tD(p)U_t^*$ is $D((\gamma'p)\circ\gamma^{-1})$
plus a scalar for any complex smooth $p$.
\end{lemma}
\begin{proof}
For $v=e^{imx}$ the Virasoro relations, with the index on the
right shifted by $m$, give
\[
 [D(v),\mathcal T(x)]=v\mathcal T'(x)+2v'\mathcal T(x)-\frac c{12}(v'''+v')1 .
\]
The central coefficient is $ic(m^3-m)e^{imx}/12$.
The estimates above allow smooth Fourier summation on every pair
of smooth vectors. Differentiate the proposed right side of
\eqref{angstress}. The chain rule gives
$\partial_t(\Sch_x\gamma_t)=\gamma_t'^2 v_t'''\circ\gamma_t$ and
$\partial_t\gamma_t'=\gamma_t' v_t'\circ\gamma_t$. Thus its
derivative is the commutator of $D(v_t)$ with that right side.
Conjugating back by $U_t$ gives zero derivative. All products
can be differentiated after testing the distribution, by
Lemma~\ref{gal} and the one-level estimates. At the identity
the formula is exact. Integration and change of variables give
the final assertion.
\end{proof}

For a strictly positive smooth real $b$ put
$\beta=(\int b^{-1}\dif\sigma)^{-1}$ and choose $\gamma'=\beta/b$.
Interpolate linearly from the identity to this lift. This gives
\begin{equation}\label{straighten}
 U T[b]U^*=(\beta\LL+\kappa_b)|_{\sm},\qquad \kappa_b=\frac c{24}\left(\int b\,\dif\sigma-\beta-\int\frac{b'^2}{b}\,\dif\sigma\right).
\end{equation}
We identify scalars with multiples of the identity. Use $\Sch_x\gamma=-b''/b+b'^2/(2b^2)$,
$\int b\gamma'^2\dif\sigma=\beta$ and $\int b''\dif\sigma=0$.
Taking closures gives $U X(\omega,b)U^*=\beta\LL+\kappa_b$
as an equality of closed operators. Indeed $\sm$ contains
the defining core $V$ of $X(\omega,b)$ and lies in
its domain. It is also a core for $\LL$ by spectral truncation.
As $U$ and $U^*$ preserve $\sm$, it is a common core for
the two closed operators. In particular $X(\omega,b)$ is
self-adjoint when $b$ is strictly positive.

Taylor's inequality at $x-b'(x)/\norm{b''}_\infty$ gives
$b'^2\le2b\norm{b''}_\infty$ when the denominator is nonzero.
If it vanishes, periodicity makes $b$ constant. The arithmetic
mean dominates the harmonic mean by Cauchy--Schwarz. Applying
the resulting bound first to $b+\delta$ and then letting
$\delta\downarrow0$ gives the quadratic form inequality on $\sm$
\begin{equation}\label{qei}
 T[b]\ge -\frac c{12}\norm{b''}_\infty\,1\qquad (b\ge0).
\end{equation}
This form of the stress-energy inequality suffices here. For
background on such estimates and the circle action see
\cite{FH,GW}. In particular the numerical bound in Lemma~\ref{gal}
holds for $D(p)$ if $\Im p\ge0$, since its real part in a
quadratic form is $-T[\Im p]$. No general field has been smeared
in proving this estimate.

\subsection{Germs and local coordinates}
A marking consists of a state $a\in V$ and a local holomorphic parametrization
$\gamma$ with $\gamma(0)=x$ and $\gamma'(0)\ne0$. We write $a(x)$ when the
parametrization is $\zeta\mapsto x+\zeta$. For a change of coordinate $g$
fixing zero, write $g_*$ for its action on states, with the coordinate
conventions of~\cite{FBZ,Huang}. Thus the same marking in the translation
chart has label $(\gamma-x)_*a$. Under a conformal map $F$ its parametrization
becomes $F\circ\gamma$. At infinity the chart is $1/z$. Reflection conjugates
the parametrization and applies $\Theta$ to the label.

The order of composition is $(g\circ f)_*=g_*f_*$.
The dilation $\zeta\mapsto\alpha\zeta$ acts by $\alpha^{\LL}$, that is, by
$\alpha^h$ on $V_h$ for $\alpha\in\C^\times$. The infinitesimal action of
$\zeta^{n+1}\partial_\zeta$ is $L_n$ for $n\ge1$. Since these modes lower
energy, every $g_*$ preserves $\Vle{d}$. A product of positive modes with sum
of indices greater than $d$ vanishes on $\Vle{d}$. To see the jet dependence,
first remove the dilation by $g'(0)$.
A time-$b$ flow of $\zeta^{n+1}\partial_\zeta$ has expansion
$\zeta+b\zeta^{n+1}+O(\zeta^{n+2})$. Starting with $n=1$, use such
flows to match the successive coefficients through degree $d+1$.
Each new time is a polynomial in the coefficients of the normalized
jet and in the preceding times. The remaining flows have indices
greater than $d$ and act trivially on $\Vle{d}$. The exponentials
of the retained $L_n$ truncate on that space. To check the
composition convention directly, the group commutator of the
time-$s$ flow of $\zeta^{m+1}$ and the time-$t$ flow of
$\zeta^{n+1}$, in that order, has mixed coefficient
$(m-n)\zeta^{m+n+1}$. This agrees with $[L_m,L_n]$ for
$m,n\ge1$. The jets tangent to the identity are a unipotent
group (substitution in truncated power series is triangular
with diagonal one). The finite Baker--Campbell--Hausdorff
formula therefore gives the composition law on these jets.
Conjugating the $n$th flow by a dilation of factor $\alpha$
rescales its time by $\alpha^{-n}$, just as conjugation by
$\alpha^{\LL}$ rescales $L_n$. This also checks compatibility
with the linear term. The construction proves holomorphic dependence
of $g_*|_{\Vle{d}}$ in the $(d+1)$-jet. In particular, bounded jets with
linear terms bounded away from zero give uniformly bounded operators on each
fixed $\Vle{d}$.

\subsection{Disc vectors and reflection}\label{discs}
We follow the geometric interpretation of point insertions
in \cite{FBZ,Huang} and in \emph{Integrable VOAs}~[\href{https://arxiv.org/abs/2612.14770v1}{arXiv:2612.14770v1}].
Before proving locality we compose marked operators only
for round discs.

We recall why the grade components of the product of fields
on the vacuum have rational continuations \cite{FHL}. For
homogeneous labels $a_i$ of total weight $d$ choose locality
exponents $N_{ij}$ for all pairs, and set
\[
 P(z)=\prod_{i<j}(z_i-z_j)^{N_{ij}} .
\]
After multiplication by $P$, the ordered product on $\Om$
is independent of the order, coefficient by coefficient.
Indeed an adjacent exchange uses the factor for that pair,
and the other polynomial factors give only finite sums in
each coefficient. For any $i$, putting the $i$th field next
to the vacuum shows by creation that no negative power of
$z_i$ remains. Projecting to $V_h$ leaves total degree
$h-d+\deg P$. The resulting power series is thus a polynomial
(possibly zero). Dividing by $P$ gives a rational function
$w_h(z)$ with possible poles only at collisions. In a strict
radial ordering the corresponding expansion of $1/P$ is a
product of absolutely convergent binomial series. It recovers
the original product in that order, since multiplication by
$P$ is invertible in the ordered Laurent series expansion.
We denote the resulting sequence in $\prod_{h\ge0}V_h$ by
$|a_1(z_1)\cdots a_k(z_k)\rangle$. The notation for a configuration
$\mathcal C$ includes its local parameters. A change of parameter is understood as above. At infinity use the chart $1/z$.
Write $\langle\mathcal C\rangle_{\CP}$ for the vacuum component
after moving all points to the finite plane. This does not depend
on the choice of the sphere coordinate. Indeed the
commutator identity for $m\ge-1$ is
\begin{equation}\label{ward}
 [L_m,Y(a,z)]=\sum_{j=0}^{m+1}\binom{m+1}{j}z^{m+1-j}Y(L_{j-1}a,z).
\end{equation}
The zeroth term differentiates the point and the others act
on the centered coordinate by the Taylor coefficients of
$z^{m+1}\partial_z$. For $m=-1,0,1$ the vacuum and its dual
annihilate the corresponding infinitesimal actions. Applying
\eqref{ward} to each factor proves invariance along these flows.
Translations, dilations and the flow of $z^2\partial_z$ generate
the M\"obius group. The formulas extend past exceptional charts
by rational continuation, using a chart finite at the mark in
question. This defines correlations on any genus-zero sphere by
uniformization.

\begin{lemma}\label{vectors}
For distinct points of $\D^\circ$, the configuration vector belongs
to $\sm$ and is holomorphic in every $\HH_j$, even at equal moduli.
For two such configurations and $\iota(z)=1/\bar z$,
\begin{equation}\label{sewing}
 \langle\,|\mathcal C_1\rangle,|\mathcal C_2\rangle\,\rangle =\langle \iota_*\mathcal C_1\,\mathcal C_2\rangle_{\CP}.
\end{equation}
Antiholomorphic transport conjugates the parameter variable and
applies $\Theta$ to the state.
\end{lemma}
\begin{proof}
The empty configuration gives the vacuum. Otherwise we may
use translation charts and homogeneous labels with total
degree $d$. Write $w_h$ for the grade-$h$ component. The dilation
identity gives $w_h(tz)=t^{h-d}w_h(z)$. Consider the rational
correlation with the original configuration and its reflection,
scaling the original points and their local coordinates by $t$.
Write this scalar function as $C_z(t)$. Order the points
first by $1>|z_1|>\cdots>|z_k|>0$. For $0<|t|<|z_1|^{-2}$
the reflected points occur in reverse order of the indices
and lie outside all the scaled points. In the absolutely
convergent radial expansion of the scalar correlation, group
terms according to the intermediate grade $h$ immediately
after the fields of the inner configuration act on $\Om$. The inner
component is $t^d w_h(tz)=t^h w_h(z)$, since the local
parameters also scale. The reflected group restricted to
$V_h$ gives $x\mapsto\langle w_h(z),x\rangle$ by successive
applications of \eqref{adjmode} in reverse order. This
identity may first be read coefficientwise, with the two
groups expanded in their own radial orders. The grade space
is finite dimensional and the series within each group
converge absolutely by the polynomial argument above
(with an extra state at zero for a nonvacuum input).
It follows that
\[
 C_z(t)=\sum_{h\ge0}t^h\norm{w_h(z)}^2 .
\]
Only finite-grade pairings have been used. The only possible
nonzero finite poles in $t$ are $1/(z_i\bar z_j)$.
On a compact subset of the configuration space with
$\max|z_i|\le r<1$, choose $1<R<r^{-2}$. On $|t|=R$ there are
no collisions, also when a reflected point is at infinity.
The circle integrals for the Laurent coefficients are continuous
there in all point variables. Indeed near a reflected point
at infinity use the chart $1/z$, in which the reflected
translation parameter is again a translation. A sphere
coordinate avoiding all marks can be fixed locally around
each configuration on the integration circle. Thus the identities for the
coefficients, including vanishing for negative powers, extend by
density to equal moduli and zero. The maximum of $|C_z(t)|$ over this compact family and
$|t|=R$ is finite, say $C_R$. Cauchy's formula now gives
\[
 \norm{w_h(z)}^2\le C_R R^{-h},\qquad \sum_{h>M}(1+h)^{2j}\norm{w_h(z)}^2\le C_R\sum_{h>M}(1+h)^{2j}R^{-h}.
\]
The last tail tends uniformly to zero for every fixed $j$.
Thus the vector series converges locally uniformly in every indicated norm.
It gives a holomorphic map as each grade is holomorphic.
For two independent configurations the same expansion
at $t=1$ pairs their components of equal grade. This sum
is absolutely convergent by Cauchy--Schwarz. It gives
\eqref{sewing} first for ordered radii and then by continuity. The coordinate adjoint preceding Lemma~\ref{virbound}
is precisely transport by $\iota$, since the reflected parameter
at a nonzero point is $1/(\bar z+\zeta)$. Finite sums give
arbitrary labels.
\end{proof}

Write $[f,u]$ for the marking with local parameter $f$ and
label $u$ at $f(0)$. Let $\Dom$ be the linear span of the vectors
$|\mathcal C\rangle$ for all finite configurations of distinct
interior points, with arbitrary local parameters and labels
in $V$. The empty configuration gives $\Om$. We have
$V\subset\Dom\subset\sm$ by $|a(0)\rangle=a$ and
Lemma~\ref{vectors}, so $\Dom$ is dense in $\HH$. An automorphism of $\D$ acts unitarily by
transport of configurations, by \eqref{sewing} and its commutation
with $\iota$. This action agrees with real transport along a
path of disc automorphisms starting at the identity. Indeed
the infinitesimal velocity has only the modes $-1,0,1$.
Equation \eqref{ward} differentiates the transported product
to $D(v_t)$ applied to it, with zero term on the vacuum.
Lemma~\ref{vectors} gives differentiability at every level
and Lemma~\ref{gal} gives uniqueness. In particular no scalar
is needed for rotations. For a round subdisc strictly inside $\D$, any
M\"obius map onto it is a product of two such automorphisms and a
dilation. Indeed rotate its diameter onto a real interval $[l,u]$
and choose $a\in(l,u)$ so that $(z-a)/(1-az)$ sends the endpoints
to opposite numbers, by the intermediate value theorem. The image
is concentric and the remaining factor is an automorphism.
Consequently transport is contractive, since a dilation acts by
$r^{\LL}$. For a M\"obius embedding $f$ with boundary contact apply
this assertion to $q f$, $0<q<1$, and pass to the limit on
each finite sum of configuration vectors by Lemma~\ref{vectors}.
The inequality proves that the transport is well-defined on
$\Dom$ and extends contractively to $\HH$. Denote it by $A_f$.

\begin{proposition}\label{sewingrule}
For such a M\"obius embedding $f$ and extra marks $\mathcal E$
in $\D^\circ\setminus f(\D)$, the rule
\[
 J|\mathcal C\rangle=|f_*\mathcal C\,\mathcal E\rangle
\]
defines a linear map $\Dom\to\Dom$. Its reflected operator $J^\dagger$
uses $g=\iota f^{-1}\iota$ and the marks
$(\iota f^{-1})_*\mathcal E$. It satisfies
$\langle x,Jy\rangle=\langle J^\dagger x,y\rangle$ there.
\end{proposition}
\begin{proof}
The exterior of the open unit disc is sent by $f^{-1}$ into
the exterior of the open unit disc. The reflected extra marks
are inside $\D^\circ$ and outside $g(\D)$ by injectivity.
For single configurations, apply \eqref{sewing} and transform
the resulting sphere by $f^{-1}$. Its exterior group now consists
of $f^{-1}_*\iota_*\mathcal C_x$ and $f^{-1}_*\mathcal E$.
Reflection gives exactly the asserted adjoint rule.
A linear relation among the input vectors therefore gives an
output orthogonal to all configuration vectors. Density makes
that output zero. Applying the same argument to the reflected
rule proves the assertion for both maps. Composition now means
successive composition of the parameters and retention of
all the extra marks. For $0<r<1<R$ let $J_{r,R}(a)$ be the
operator with embedding $(r/R)\mathrm{id}$ and mark
$(R^{-\LL}a)(1/R)$. This is the round annulus with circles
of radii $r,R$ and mark $a(1)$ in its original coordinate.
\end{proof}

\subsection{Strict inclusions and smooth cuts}\label{cuttransport}
We next prove the nonround estimates. For a smooth Jordan
disc use a Riemann map to give a configuration its vector and
norm. Two such choices differ by a disc automorphism.
For the unbounded complementary disc the reflected vector uses
the exterior coordinate followed by $\iota$.

\begin{proposition}\label{discaction}
Let $f$ embed $\D$ smoothly and conformally into $\D^\circ$,
with nonzero boundary derivative. Transport of configuration
vectors extends to a bounded operator $A_f$. If $f(0)=0$, let $\phi=f$ and
let $\chi$ map the exterior of $\D$ onto the exterior of
$f(\D)$, fixing infinity. Write $\chi^{-1}\phi(e^{ix})=e^{i\gamma(x)}$.
There is then a unitary $U$ satisfying \eqref{angstress} for this
$\gamma$ such that
\begin{equation}\label{weldvac}
 A_f^*\Om\ \text{is a nonzero scalar multiple of}\ U^*\Om .
\end{equation}
More generally, for a fixed smooth Jordan cut of a sphere, the
absolute value of a correlation is bounded by a constant for the
cut times the product of the two configuration norms.
\end{proposition}
\begin{proof}
First assume $f(0)=0$. Sweep from $f(S^1)$ to $S^1$ by
the concentric circles in a uniformization of the intervening
annulus, using increasing radius. We recall the regularity
needed in this construction. Solve the Dirichlet problem with
values zero and one, respectively, on the two boundaries.
The solution $u$ is smooth up to the boundary \cite{GT}.
Its harmonic conjugate $v$ has positive outer period $p$ by
the Hopf lemma. The exponential of $2\pi(u+iv)/p$ is single
valued since every period is a multiple of $p$. On each
boundary it has winding one counterclockwise and nonzero
derivative by the signs of the two normal derivatives. For
a point between the image circles, the argument principle
counts one preimage with multiplicity by subtraction of
the two windings about that point. This gives the required
smooth conformal coordinate.

Let $\phi_t,\chi_t$ be the interior and exterior maps for these
curves, $0\le t\le1$, fixing zero and infinity, respectively.
We may take $\phi_0=f$, $\phi_1=\chi_1=\mathrm{id}$, choosing
rotations smoothly. The maps vary smoothly up to the curves.
Here are details of parameter dependence. Near a fixed time
extend the boundary velocity to a smooth vector field in a
tubular neighborhood, using a cutoff away from zero and
infinity. Its flow identifies the domains with a fixed domain
and fixes the pole. To construct the interior conformal map
onto $\D$, solve for a harmonic function with boundary values
$\log|z|$, subtract it from $\log|z|$ and exponentiate with
the harmonic conjugate. The period is $2\pi$ by the simple
logarithmic singularity. The argument principle gives degree
one and the Hopf lemma gives nonvanishing boundary derivative.
After pulling back, the Dirichlet operators including the trace
are smooth families of bounded isomorphisms from
$C^{k+2,\alpha}$ to $C^{k,\alpha}$ times the boundary space
$C^{k+2,\alpha}$, for $k\ge0$, $0<\alpha<1$, by classical
Dirichlet theory \cite{GT}. In fixed coordinates the trace
map is constant, while the coefficients of the second-order
operator vary smoothly in $C^{k,\alpha}$. The product estimate
in this space gives smooth dependence in operator norm.
Inversion is smooth by the local Neumann series. This argument
works with several smooth parameters and uses no continuity
in operator norm of composition on a fixed H\"older space. The normalized conjugate of the regular harmonic
part is obtained by path integration, so it also varies smoothly.
The inverse function theorem gives the assertion for $\phi_t$.
Inversion in the circle gives the same argument at infinity.
For a single smooth Jordan domain this boundary regularity
also follows from the Kellogg--Warschawski theorem \cite{Pom}.
For its one-parameter version see Bertrand and Gong \cite{BG}.

In the following ratios the maps are evaluated at $z=e^{ix}$.
Put
\[
 p_t=-\dot\phi_t/\partial_x\phi_t,\qquad q_t=-\dot\chi_t/\partial_x\chi_t .
\]
The first has only nonnegative Fourier modes and the second
only nonpositive ones, since the corresponding quotients by
$iz\phi_t'(z)$ and $iz\chi_t'(z)$ are regular at zero and
infinity, respectively. The velocity of an expanding curve
has nonnegative outward component, so $\Im p_t\ge0$ (divide
the outward component by $|\partial_x\phi_t|$).

Keep an interior configuration fixed in the plane and let $y_t$
be its vector in the $\phi_t^{-1}$ coordinate. Its coordinate
velocity is the holomorphic vector field $izp_t(z)$.
We claim
\[
 \dot y_t=D(p_t)y_t .
\]
For one Fourier monomial this is \eqref{ward} applied to every
factor, with the term on the vacuum zero. The Taylor expansion
of the velocity at each mark differentiates both the center and
its local parameter, including all positive modes up to the
degree of the label. For smooth boundary values sum the modes.
The jets converge uniformly near the finitely many interior
points and the operator series converges from $\HH_{j+1}$
to $\HH_j$ for each $j$. Lemma~\ref{vectors} justifies
differentiating the configuration vectors. The claim follows
first at ordered radii and then everywhere by holomorphy.
The same equation holds for a finite linear combination.
Lemma~\ref{gal} and \eqref{qei} now bound $\norm{y_1}$ by a
constant times $\norm{y_0}$. In fact the norm of the transport is at most $\exp((c/12)\int_0^1\norm{(\Im p_t)''}_\infty\,\dif t)$.
This proves boundedness, including
independence of the presentation of the vector. For $f(0)\ne0$, postcompose with a disc automorphism
sending $f(0)$ to zero and use its unitary inverse. This
proves the bounded transport assertion in full. For the
vacuum formula we return to $f(0)=0$.

Let $\gamma_t$ be the angle lift of $\chi_t^{-1}\phi_t$ on the
circle, chosen to end at the identity, and take $U_t$ from
Lemma~\ref{stresscov} with $U_1=1$. Differentiating the boundary
identity gives
\[
 \dot\gamma_t=q_t\circ\gamma_t-\gamma_t'p_t .
\]
Although the two terms on the right can be complex, the
difference is real. Using \eqref{angstress} we obtain
\[
 \frac{\dif}{\dif t}(U_ty_t)=(D(q_t)+\lambda_t)U_ty_t,\qquad \lambda_t=i\int p_t E_{\gamma_t}\,\dif\sigma .
\]
For a fixed exterior configuration outside the final circle let
$x_t$ be its vector after applying $\iota\chi_t^{-1}$.
The reflected velocity is $iz\overline{q_t}$ on the circle,
as follows by differentiating $1/\bar z$ along $izq_t$.
It is holomorphic inside. Thus $\dot x_t=D(\bar q_t)x_t$.
The two nonscalar terms cancel in the derivative of
$\langle x_t,U_ty_t\rangle$ by the adjoint rule for $D$.
At $t=1$ use \eqref{sewing}. Integration yields
\begin{equation}\label{weldpair}
 \langle\mathcal C_{\rm out}\,\mathcal C_{\rm in}\rangle_{\CP} =\exp\!\left(\int_0^1\lambda_t\,\dif t\right)\langle x_0,U_0y_0\rangle .
\end{equation}
Both sides are holomorphic in the exterior configuration.
Indeed the reflected configuration vector depends
antiholomorphically on the centers and local parameter jets by
Lemma~\ref{vectors}. It occurs in the conjugate-linear slot.
For fixed translation labels this is holomorphy in the
centers, and expansion of the finite jets gives the same
conclusion for arbitrary markings. The space
of distinct ordered points in the exterior of the original
curve is connected, so the equality extends to that space.
At an exterior mark at infinity the formula is read
in the reciprocal chart. With empty exterior let $\Lambda=\int_0^1\lambda_t\,\dif t$.
For the dense set of initial configuration vectors $y_0$,
\[
 \langle A_f^*\Om,y_0\rangle=e^\Lambda\langle U_0^*\Om,y_0\rangle .
\]
Since the first slot is conjugate linear, this proves
$A_f^*\Om=e^{\overline\Lambda}U_0^*\Om$ and \eqref{weldvac}. For an arbitrary smooth
cut choose an interior point as zero and an exterior point as
infinity, and rescale so the cut is strictly inside the unit
disc. Formula \eqref{weldpair} proves the norm assertion.

\end{proof}

In particular consider a circle $|z-z_0|=r_0$ avoiding every
mark on a sphere. Use the chart $F(z)=(z-z_0)/r_0$ for its
interior and the reflected chart $G(z)=1/\overline{F(z)}$
for its exterior. Both agree on the boundary, because
$1/\bar w=w$ when $|w|=1$. An exterior parameter $\gamma$
becomes the holomorphic parameter
$\zeta\mapsto G(\gamma(\bar\zeta))$, with label $\Theta a$.
This formula also applies at infinity using $1/z$.
If $x$ is the resulting exterior vector and $y$ the interior
one, the normalized sphere correlation equals
$\langle x,y\rangle$. Indeed $F$ identifies the sphere
with the double of the unit disc, and the corresponding
vacuum pairing in \eqref{sewing} is one. In particular we can
bound the correlation by $\norm x\norm y$ and then use a
disc automorphism on just one of the two vectors to compute
its norm.

\subsection{Passing bounds through a change of coordinate}
We shall use two consequences of sewing. The first permits a
bound proved on $V$ to be used after further sewing.

\begin{lemma}\label{domain}
Let $J$ and $J^\dagger$ act on $\Dom$ with
$\langle x,Jy\rangle=\langle J^\dagger x,y\rangle$ there. If $J|_V=D|_V$ for a
bounded operator $D$ on $\HH$, then $J=D|_{\Dom}$.
\end{lemma}
\begin{proof}
For $x\in\Dom$ and $v\in V$,
$\langle J^\dagger x,v\rangle=\langle x,Dv\rangle=\langle D^*x,v\rangle$.
Density gives $J^\dagger x=D^*x$. For $y\in\Dom$ it follows that
$\langle x,Jy-Dy\rangle=0$ for all $x\in\Dom$. This proves the claim.
\end{proof}

For the second, fix an analytic germ $g$ at zero with $g(0)=0$, $g'(0)\ne0$.
Choose $0<r<1$ so that $z\mapsto g(rz)$ embeds $\D$ strictly inside
$\D^\circ$. By Proposition~\ref{discaction}, $A_{g(r\,\cdot)}=g_*r^{\LL}$ on
$V$. Hence there is $C_g\ge1$ with
\begin{equation}\label{germ}
 \norm{g_*P_d}\le\norm{A_{g(r\,\cdot)}}r^{-d}\le C_g^{d+1}.
\end{equation}
Here and below $A_f$ denotes the transport on configurations.
When two constructions apply they agree by density. The same
reasoning applies to the inverse germ. Also, if one analytic disc is
strictly inside another, the norm of the same configuration in the larger disc
is at most a constant times its norm in the smaller disc. In uniformizing
coordinates the inclusion is a disc embedding and its unmarked operator gives
this estimate. For concentric discs with linear charts the operator is exactly
the ratio of radii raised to $\LL$.

\Needspace{10\baselineskip}
\begin{lemma}\label{weightedgerm}
Suppose a family of germs satisfies
$\norm{g_*P_h}\le B^{h+1}$ for all $h\ge0$, with $B\ge1$
independent of the germ. For $S\ge1$ and $a\in V$ one has
\begin{equation}\label{germnorm}
 \wn{S}{g_*a}\le \frac{2B}{\sqrt3}\,\wn{2BS}{a}.
\end{equation}
This applies in particular to a finite family of germs. It also
applies uniformly to all compositions of a fixed germ with
$z\mapsto z/(1-bz)$ and a dilation of factor $a_0$, whenever
$|b|\le b_0$ and $0<|a_0|\le a_1$, for fixed $b_0,a_1$.
\end{lemma}
\begin{proof}
The vector $g_*\Pi_h a$ belongs to $\Vle{h}$. Therefore
\[
 \wn{S}{g_*a}\le B\sum_{h\ge0}(BS)^h\norm{\Pi_ha} \le B\left(\sum_{h\ge0}4^{-h}\right)^{1/2}\wn{2BS}{a}.
\]
The finite-family case follows from \eqref{germ}. The fractional
linear germ in the statement is the time-$b$ flow of
$z^2\partial_z$. On $\Vle{h}$ its operator is $e^{bL_1}$.
By orthogonality of the block ranges and Lemma~\ref{virbound},
$\norm{L_1|_{\Vle{h}}}\le 2^{3/2}b_c(1+h)$.
The exponential series bounds the norm of the flow by
$\exp(2^{3/2} b_0 b_c(1+h))$. The dilation has norm at most
$\max(1,a_1)^h$ there. Multiplication of these bounds proves
the assertion since all factors preserve the same cutoff.
\end{proof}

\subsection{Univalence estimates}
For a meromorphic function $G$ univalent on $|w-z|<\rho$,
the Schwarzian of Section~\ref{realtransport} is defined at
a pole by postcomposition with a M\"obius map. This is
independent of the map by the Schwarzian chain rule.
The Kraus--Nehari estimate~\cite{Nehari} reads
\begin{equation}\label{kraus}
 |\Sch G(z)|\le 6/\rho^2 .
\end{equation}
To see the constant, rescale the disc to unit radius and send an omitted value
to infinity by a M\"obius transformation. Such a value exists since an
injective holomorphic map onto the sphere would be a homeomorphism. Normalize
the resulting function to $g(\zeta)=\zeta+a_2\zeta^2+a_3\zeta^3+\cdots$. The
exterior map has expansion
\[
 \frac1{g(1/\zeta)} =\zeta-a_2+(a_2^2-a_3)\zeta^{-1}+O(\zeta^{-2}).
\]
The area theorem~\cite{Duren} gives $|a_2^2-a_3|\le1$. Thus $|\Sch g(0)|=6|a_3-a_2^2|\le6$, which yields \eqref{kraus} by rescaling.

\section{From four points to the tangent disc}\label{sec:four}

\subsection{Moments of the tangent annulus}\label{sec:mom}
Fix $u\in V$ and write $f(z)=(2+z)/3$. Let $S$ denote transport by $f$ with extra mark $u(0)$ on $\Dom$. Acting on
$v\in V$, it transports the insertion at the origin to $2/3$ with local
derivative $1/3$ and adjoins $u$ at zero. Hence $S|_V=S_u$ as in \eqref{S}. On
$\Dom$ define
\[
 B=S^\dagger S,\qquad m_n(v)=\langle v,B^nv\rangle \quad(n\ge0,\ v\in V).
\]
By Proposition~\ref{sewingrule} both $S$ and $S^\dagger$ preserve $\Dom$, so
every power of $B$ is defined there. The identity $\langle x,By\rangle=\langle Sx,Sy\rangle$ for $x,y\in\Dom$ makes $B$ positive and symmetric on this
domain. No self-adjoint extension is needed.

To send the common tangency point $1$ to infinity, set
\[
 P(z)=\frac{1+z}{1-z},\qquad Q(z)=3P(z).
\]
In $Q(\D^\circ)$ each application of $B$ translates the old markings by four.

\Needspace{11\baselineskip}
\begin{lemma}\label{positions}
For $n\ge1$ and $v\in V$, the moment $m_n(v)$ is the normalized sphere
correlation with the following states and local parametrizations.
\[
\begin{array}{c@{\qquad}l@{\qquad}l}
\textnormal{State}&\textnormal{Local parameter}&\textnormal{Index}\\[2pt]
\Theta v & -Q(\zeta) &\textnormal{left endpoint}\\
\Theta u & 4j+2-P(\zeta) &0\le j<n\\
u & 4j+2+P(\zeta) &0\le j<n\\
v & 4n+Q(\zeta)&\textnormal{right endpoint}
\end{array}
\]
\end{lemma}
\begin{proof}
In the original coordinate the reflected annulus is represented by
\[
 R=\iota\circ f^{-1},\qquad R(z)=\frac1{3\bar z-2}.
\]
The pole $2/3$ is in $f(\D^\circ)$. The map $f^{-1}$ takes the exterior of the
inner disc to the exterior of $\D$, which $\iota$ reflects into $\D$. For
$|\zeta|=1$,
\[
 R(f(\zeta))=\zeta,\qquad R(\zeta)=g(\zeta),\qquad g(z)=\frac z{3-2z}.
\]
The map $g$ is a M\"obius self-embedding of $\D$ fixing zero. These boundary
descriptions agree at the tangency point $1$. Thus the reflected annulus is
the annulus of $g$, with label $\Theta u$ in the parametrization
$R(\bar\zeta)=1/(3\zeta-2)$.

The reflected action just computed has no additional scalar by
Proposition~\ref{sewingrule}, which was proved using round
reflection. In particular $A_f^*=A_g$ for the unmarked maps.

Direct substitution gives the identities of rational maps
\[
 P(f(z))=2+Q(z),\qquad Q(g(z))=2+P(z),\qquad Q(R(\bar\zeta))=2-P(\zeta).
\]
In particular $Q(g(f(z)))=4+Q(z)$. In $Q$-coordinates one application of $B$
translates each old parametrization by four. The mark inserted by $S$ is
transported by $g$ and has parametrization $2+P(\zeta)$, while the reflected
mark has parametrization $2-P(\zeta)$. Starting with the single input germ
$Q(\zeta)$ proves the formula for the last three rows by induction. More
explicitly, the pair created at the last application has index zero and each
older pair has its index increased by one. Each stage involves ordinary
insertions in the open unit disc since $f$ and $g$ map the interior into
itself and the marks are interior to their respective annuli.

The cap carries $\Theta v$ at infinity with parameter $1/\zeta$, giving
$Q(1/\zeta)=-Q(\zeta)$. The empty pairing is $\langle\Om,(A_g A_f)^n\Om\rangle=1$. Now apply \eqref{sewing}.
\end{proof}

The interior labels in this list depend on $u$, whereas $v$ occurs
only twice. To keep track of this distinction we shall prove a bound
with one norm factor per insertion. For a sphere point on the real
line the notation $a(x)$ refers to the translation parametrization.

\begin{proposition}\label{line}
There are constants $C_*,R_*\ge1$ and $l_*>0$ depending only on
$V$ with the following property. Let $x_1<\cdots<x_k$ be real
points, $k\ge1$, and let $L\ge1$ satisfy
$L(x_{j+1}-x_j)\ge l_*$ for every $j<k$. Then, for arbitrary
$v_1,\ldots,v_k\in V$,
\begin{equation}\label{linebound}
 \left|\langle v_1(x_1)\cdots v_k(x_k)\rangle_{\CP}\right| \le C_*^k e^{cL(x_k-x_1)/4}\prod_{j=1}^k\wn{R_* L}{v_j}.
\end{equation}
\end{proposition}

Only a lower bound on consecutive gaps is needed here. The diameter
appears explicitly. In applications with a common upper gap bound
the exponential in the diameter can be absorbed into a constant
to the power $k$. The proof has three steps. First, exchanging two
cuts gives exponential control in the energy of a pair of labels.
Second, that control provides one annulus width for all labels.
Third, a logarithm converts separated points to pairs at geometric
scales. Its effect on the vacuum accounts for the diameter term.

\subsection{Two cuts of a four-point sphere}\label{cuts}
Put $p=1/\sqrt3$ and use translation parametrizations at $p$ and $-p$. Write
$\mathbb B_d=\{a\in\Vle{d}:\norm a\le1\}$. Define
\[
 W(u,v)=|u(p)v(-p)\rangle,\qquad M_d=\sup_{u,v\in \mathbb B_d}\norm{W(u,v)} \quad(d=0,1,\ldots).
\]
By Lemma~\ref{vectors}, $W$ takes values in $\HH$. On each
pair of finite-dimensional cutoffs it is bilinear and continuous,
so $M_d$ is finite. The balls are nested, so $M_d$ is
nondecreasing. In degree
zero both labels are multiples of $\Om$, and the two vacuum
marks give $\Om$, whence $M_0=1$.

\begin{theorem}\label{main}
There is an $A\ge1$ such that $M_d\le A^d$ for all $d\ge0$.
\end{theorem}

We estimate the component of $W(u,v)$ of energy at most $h$ by means of $M_h$
and control the higher energies by a dilation. The identity $p^{-1}=3p$ lets
us use the same pair of insertion points in the low-energy estimate.

\begin{lemma}\label{low}
There is a constant $C\ge1$ such that for $0\le h\le d$ and $u,v$ in the unit
ball of $\Vle{d}$,
\[
 \norm{P_hW(u,v)}^2\le C^{d+1} M_dM_h .
\]
\end{lemma}
\begin{proof}
Take a unit vector $w\in \Vle{h}$. In the sphere for $\langle w,W(u,v)\rangle$
the points $p,-p,\infty$ carry $u,v,\Theta w$ in their respective charts. The
M\"obius map $z\mapsto p(z+p)/(z-p)$ sends them to $\infty,0,p$. Use the unit
circle in the new chart and reflect the label at infinity to the origin of the
outer disc. Formula \eqref{sewing} gives
\[
 |\langle w,W(u,v)\rangle| =|\langle u',Y(w',p)v'\rangle| \le\norm{u'}\norm{Y(w',p)v'} .
\]
To make the coordinate changes explicit, write $F(z)=p(z+p)/(z-p)$.
The three centered target parameters, in the order $p,-p,\infty$,
are obtained from
\[
 \frac1{F(p+\zeta)}=\frac{\zeta}{p(2p+\zeta)},\qquad F(-p+\zeta)=\frac{p\zeta}{\zeta-2p},\qquad F(1/\zeta)-p=\frac{2p^2\zeta}{1-p\zeta}.
\]
All three linear terms are nonzero. The cap at infinity is
reflected once more to put its label in the first slot.
Explicitly, if $g_1,g_2,g_3$ are the three displayed germs,
the transformed states are
\[
 u'=\Theta (g_1)_*u,\qquad v'=(g_2)_*v,\qquad w'=(g_3)_*\Theta w.
\]
The coefficients of the displayed germs are real, and reflection
conjugates their coefficients. Here $u',v'\in \Vle{d}$ and $w'\in \Vle{h}$.
All changes of germs, including those expressed in $1/z$ at infinity, are
fixed. Thus \eqref{germ} and antiunitarity of $\Theta$ give
$\norm{u'},\norm{v'}\le C_1^{d+1}$ and $\norm{w'}\le C_1^{h+1}$.

Doubling the disc for $Y(w',p)v'$ expresses its squared norm as a four-point
function. The labels with cutoff $h$ occur at $p,p^{-1}$, the labels with
cutoff $d$ at $0,\infty$. Cut along $|z-2p|=1$. In the inner chart $z-2p$ the
first pair becomes $-p,p$. In the reflected outer chart $1/(\bar z-2p)$ the
second pair becomes $-\sqrt3/2,0$. The disc automorphism
$z\mapsto(z+p)/(1+pz)$ sends these last
two points to $-p,p$ in that order. Indeed $-\sqrt3/2=-1/(2p)$,
so the first image is $2p-1/p=-p$ and the second is $p$. Applying it to the
outer vector preserves its norm. Again all germs are independent of the states
and the cutoffs. Let $D\ge1$ bound the four new changes in
the sense of \eqref{germ}. Each label on the first side has
norm at most $(DC_1)^{h+1}$ and on the other side at most
$(DC_1)^{d+1}$. Put $C_2=(DC_1)^2$. Bilinearity then bounds
the two vector norms by $C_2^{h+1}M_h$ and $C_2^{d+1}M_d$.
The disc automorphism has only been used to compute a norm.
The original cut is round, so its empty pairing is
one. Cauchy--Schwarz therefore gives
\[
 \norm{Y(w',p)v'}^2\le C_2^{h+d+2}M_hM_d .
\]
Since $h\le d$, the accumulated factor
$C_1^{2(d+1)} C_2^{h+d+2}$ is at most
$(C_1^2 C_2^2)^{d+1}$. Finally $\norm{P_hW(u,v)}$ is the supremum
of $|\langle w,W(u,v)\rangle|$ over the stated unit sphere.
No sum over a basis of $V_h$ enters this estimate.
\end{proof}

For $s>0$ let $\mathcal E_s$ be the closed ellipse with semiaxes $2\cosh(\pi s/2)$ and $2\sinh(\pi s/2)$ on the real and imaginary axes. At $2$ and $-2$
use the respective parametrizations
\[
 \phi_+(u)=2\cos\sqrt u,\qquad \phi_-(u)=-2\cos\sqrt u .
\]
These are ordinary power series in $u$, with derivatives $-1,1$ at zero.
Choose a uniformization of $\mathcal E_s$ by $\D$ and let $\xi_s(a,b)$ be the
vector for these two markings, in the indicated order. Write
\[
 N_s(d)=\sup_{a,b\in \mathbb B_d}\norm{\xi_s(a,b)}.
\]
The two cuts in the next proof come from the torus description of the
four-point sphere, also used in the pillow construction of Maldacena,
Simmons-Duffin and Zhiboedov~\cite{MSZ}. We use the torus to compute the local
parameters on the quotient. All pairings are genus zero.

\Needspace{10\baselineskip}
\begin{lemma}\label{flip}
For $0<t<1$ let $D_t=(-t^{-2})^{\LL}$ on $V$. For any $a,b\in V$,
\begin{equation}\label{flipid}
 \norm{\xi_t(a,b)}^2 =\big\langle \xi_{1/t}(D_t\Theta b,D_tb),\, \xi_{1/t}(D_ta,D_t\Theta a)\big\rangle.
\end{equation}
In particular,
\begin{equation}\label{flipbound}
 N_t(d)^2\le t^{-8d}N_{1/t}(d)^2 .
\end{equation}
\end{lemma}
\begin{proof}
On $T_t=\C/(2\pi\Z+2\pi it\Z)$ consider the involution $z\mapsto-z$. Its four
fixed points, in the order we shall use, are
\[
 0,\quad\pi,\quad i\pi t,\quad \pi+i\pi t .
\]
Each has ramification index two in the quotient map. If the quotient has genus
$g$, Riemann--Hurwitz gives $0=2(2g-2)+4$, hence $g=0$ \cite{Forster}. The
strip $|\operatorname{Im}z|\le\pi t/2$ modulo $2\pi\Z$ and the involution maps
onto $\mathcal E_t$ by $x=2\cos z$. Indeed
\[
 2\cos(x_0+iy)=2\cos x_0\cosh y-2i\sin x_0\sinh y.
\]
As $y$ increases from zero to $\pi t/2$ the images run from the segment
$[-2,2]$ through the nested ellipses to $\partial \mathcal E_t$. For the
injectivity statement, put $a=e^{iz}$ and $b=e^{iz'}$.
Equality of the cosines gives $(a-b)(ab-1)=0$, hence
$z'=\pm z\bmod 2\pi$. At the two branch points the coordinate $u=(z-z_0)^2$
gives precisely $\phi_+(u)$ and $\phi_-(u)$. This proves that the induced map
is conformal up to the boundary.

Consider the reflection $\sigma_t(z)=\bar z+i\pi t$.
The identity $\sigma_t(-z)=-\sigma_t(z)+2\pi it$ shows
that it descends to the quotient. The upper boundary is fixed pointwise, and a
point of the lower
boundary is translated by $2\pi it$. The complementary strip
$\pi t/2\le\operatorname{Im}z\le3\pi t/2$ is the image of
the first strip. The involution therefore interchanges the two
discs and is their boundary reflection. At a reflected branch point it sends
the square coordinate to $\bar u$. Consequently the quotient is the double
used to compute $\norm{\xi_t(a,b)}^2$ and its ordered labels are
\[
 a,\quad b,\quad\Theta a,\quad\Theta b .
\]
To verify the identification with the standard double, let
$q_t$ be the quotient map and let $h$ be the map from the
first half to $\D$ obtained by following $2\cos z$ by a
uniformizing coordinate of the ellipse. Use $h$ on this
half and $1/\overline{h\circ\sigma_t}$ on the other half.
The maps agree on the seam because $\sigma_t$ fixes it and
$|h|=1$ there. In an analytic boundary chart they are Schwarz
reflections of each other and so form a single holomorphic
map to $\CP$. Each half maps bijectively onto its respective
closed hemisphere, with only the boundary identified. Thus
the quotient sphere is exactly the double of \eqref{sewing}.
In particular the parametrizations of the interior marks in
this sphere are $u\mapsto h(q_t(z_0+\sqrt u))$ for
$z_0=0,\pi$, independent of the sign of the square root.

Now $R_t(z)=z/(it)$ takes a period basis to $-2\pi i/t,2\pi$ and commutes with
negation. It maps the four displayed points, modulo the new periods, to
\[
 0,\quad i\pi/t,\quad\pi,\quad \pi+i\pi/t .
\]
It is important to distinguish the two reflections. In the
new torus coordinate $w$ we find
\begin{equation}\label{reflections}
 R_t\sigma_tR_t^{-1}(w)=\pi-\bar w,\qquad \sigma_{1/t}(w)=\bar w+i\pi/t .
\end{equation}
For the first identity substitute $z=itw$ in $\sigma_t$ and
divide by $it$. The first reflection exchanges $0$ and $\pi$,
whereas the second exchanges $0$ and $i\pi/t$. They induce
different involutions even on the quotient. We therefore
transport all four markings on the sphere before making the
second cut. In particular $R_t$ is not being used as a map
of one chosen half onto the next.

For a lift $z_0$ of any branch point, the new square parameter is
\[
 \big(R_t(z)-R_t(z_0)\big)^2=-t^{-2}(z-z_0)^2.
\]
Changing a lift by a period or negating the difference leaves this formula
unchanged. More explicitly, with $\delta_{z_0}(u)=q_t(z_0+\sqrt u)$
and $\delta'_{w_0}$ the corresponding parametrization on the
new quotient, the induced sphere map $\widehat R_t$ satisfies
\[
 \widehat R_t\circ\delta_{z_0}=\delta'_{R_tz_0}\circ (u\mapsto -t^{-2}u).
\] The change of parameter is a pure dilation. Higher positive
modes do not enter the label change even for descendants,
so the action on every state is exactly $D_t$. In the standard order of the new
four points the labels are therefore
\[
 D_ta,\quad D_t\Theta a,\quad D_tb,\quad D_t\Theta b.
\]
In the new cut, $0,\pi$ lie in the standard half and
$i\pi/t,\pi+i\pi/t$ in its reflection. Acting with
$\sigma_{1/t}$ on the latter points returns them to $0,\pi$
in that order and conjugates their square parameters. Integer weights imply that $D_t$ has real eigenvalues
and commutes with $\Theta$, so the reflected pair is $(D_t\Theta b,D_tb)$. To check the normalization independently on each side, let
$X_s$ denote the sphere obtained by doubling $\mathcal E_s$ for
$s=t$ or $1/t$. Identify its first half with $\D$ and its second
half by reflection. The empty pairing on $X_s$ in this description
is $\langle\Om,\Om\rangle=1$. Both cuts therefore compute normalized correlations.
Write $H_s:X_s\to\CP$ for the uniformization by reflection
just constructed. The map $H_{1/t}\widehat R_t H_t^{-1}$
is a biholomorphism of the Riemann sphere and hence
a M\"obius transformation. Sphere covariance and
\eqref{sewing} give \eqref{flipid}. There is no torus partition
function or change of a torus vacuum normalization in this step.

For $a,b$ in the unit ball of $\Vle{d}$, each transported label still belongs
to $\Vle{d}$ and has norm at most $t^{-2d}$. Each vector on the right of
\eqref{flipid} thus has norm at most $t^{-4d}N_{1/t}(d)$. Cauchy--Schwarz
followed by the supremum over $a,b$ gives \eqref{flipbound}.
\end{proof}

\begin{proof}[Proof of Theorem~\ref{main}]
Let $\D_R$ be the closed round disc of radius $R$ about zero, identified with
$\D$ by $x\mapsto x/R$. Put $R_0=2/p=2\sqrt3$. On $\D_{R_0}$ the two germs
$\ell_\pm(u)=\pm2+R_0u$ give the vector $W$. Choose $t>0$ small enough that
\[
 \mathcal E_t\subset\Int \D_{R_0},\qquad \D_{R_0}\subset\Int \D_R,\qquad \D_R\subset\Int \mathcal E_{1/t}, \qquad R=\tfrac12 e^{\pi/(2t)} .
\]
The first inclusion follows from $2\cosh(\pi t/2)\to2$. For the last one the
smaller semiaxis of $\mathcal E_{1/t}$ is $e^{\pi/(2t)}-e^{-\pi/(2t)}>R$ for
small $t$. Denote $R_0/R$ by $\mu=4\sqrt3 e^{-\pi/(2t)}$.

In $\mathcal E_t$ express the markings $\ell_\pm$ in the $\phi_\pm$ charts,
and then include $\mathcal E_t$ in $\D_{R_0}$. For the reverse comparison
start in $\D_{R_0}$ with $\phi_\pm$ expressed in the $\ell_\pm$ charts,
include $\D_{R_0}$ in $\D_R$ and finally include $\D_R$ in $\mathcal E_{1/t}$.
The middle inclusion acts by $\mu^{\LL}$. Set
$g_\pm=\phi_\pm^{-1}\circ\ell_\pm$.
The two labels in $\mathcal E_t$ that represent the markings
$\ell_\pm$ are $(g_+)_*u,(g_-)_*v$. In the opposite direction the
labels for the $\ell_\pm$ charts are obtained using $g_\pm^{-1}$.
Here the parametrizations are germs. To use the same germs
on the thinner ellipse we only need a neighborhood of each
marked point in its interior. The neighborhood may shrink with
$t$, but its restriction does not change the Taylor coefficients.
All four germs are fixed independently of $t$. In particular,
when applying \eqref{germ} we shrink the argument in a fixed
local coordinate, independently of the ambient ellipse. Choose $B_0\ge1$
in \eqref{germ} for all four, and put
\[
 Z_d(\mu)=\sup\{\norm{\mu^{\LL}W(u,v)}: u,v\in\Vle{d},\ \norm u,\norm v\le1\}.
\]
If $I_t,I'_t$ are the two nonconcentric inclusion operators in
the order just described, bilinearity gives
\[
 M_d\le \norm{I_t} B_0^{2(d+1)}N_t(d),\qquad N_{1/t}(d)\le \norm{I'_t}B_0^{2(d+1)} Z_d(\mu).
\]
No estimate on the growth of $\norm{I_t}$ or $\norm{I'_t}$ as
$t$ decreases is needed. Both are finite for each fixed $t$. Indeed the ellipse boundaries
are analytic Jordan curves. Their uniformizing maps extend
conformally across the boundary by Schwarz reflection in local
analytic charts, also for the inverse maps. Thus the inclusions
in these charts are among the embeddings of
Proposition~\ref{discaction}.

We next estimate $Z_d(\mu)$ before inserting it in the
comparison. The low grades are controlled by the projection
before dilation. On their orthogonal complement the dilation
has norm at most $\mu^{h+1}$. For $h=\lfloor d/2\rfloor$ split the orthogonal sum at energy $h$. For inputs
in the same unit balls this gives
\[
 \norm{\mu^{\LL}W(u,v)}^2 \le \norm{P_h W(u,v)}^2+\mu^{2h+2}\norm{W(u,v)}^2 .
\]
Taking the supremum and applying Lemma~\ref{low} gives
$Z_d(\mu)^2\le C^{d+1}M_d M_h+\mu^{2h+2}M_d^2$.
Squaring the first comparison, applying \eqref{flipbound}
and squaring the second comparison give
\[
 M_d^2\le \norm{I_t}^2\norm{I'_t}^2 B_0^{8(d+1)}t^{-8d} Z_d(\mu)^2 .
\]
Hence with $C_3=B_0^8 C$ and
$K_t=C_3\max(1,\norm{I_t}^2\norm{I'_t}^2)$ we obtain for $d\ge1$
\begin{equation}\label{recur}
 M_d^2\le K_t(C_3t^{-8})^d \big(M_d M_h+\mu^{2h+2} M_d^2\big).
\end{equation}
Since $t^{-8}\exp(-\pi/(2t))\to0$, we can fix $t$ such that
$\beta=C_3t^{-8}\mu<1$. For this fixed $t$, $K_t$ is finite. Since $2h+2\ge d$
and $0<\mu<1$, the coefficient of $M_d^2$ on the right
of \eqref{recur} satisfies
\[
 K_t(C_3t^{-8})^d\mu^{2h+2} \le K_t(C_3t^{-8}\mu)^d=K_t\beta^d.
\]
We can now choose $d_0\ge2$ with $K_t\beta^{d_0}\le1/2$.
The same bound holds for all $d\ge d_0$ without changing
the ellipse or either inclusion. Moving the last term in
\eqref{recur} to the left and dividing by $M_d\ge1$ gives
\[
 M_d\le 2K_t(C_3t^{-8})^dM_{\lfloor d/2\rfloor} \qquad(d\ge d_0).
\]
Take $C_4$ at least
$2K_t C_3 t^{-8}$ and at least $M_j^{1/j}$ for $1\le j<d_0$.
Since $M_{\lfloor d/2\rfloor}\ge1$, we then have
$M_d\le C_4^d M_{\lfloor d/2\rfloor}$ for every $d\ge1$.
At step $j$ the remaining index is $\lfloor d/2^j\rfloor$.
It eventually equals zero, and the sum of all exponents is at most
$d\sum_{j\ge0}2^{-j}=2d$. Since $M_0=1$, $A=C_4^2$ works.
\end{proof}

\subsection{One annulus width for all labels}
A product of bounded operators on successive annuli can now be used to
estimate a many-point function. This use of dilations is related to the scaled
intertwiners of K\"onig and Scholz~\cite{KS}. We need to choose the width of
the annuli before we know the weights of the two states at the ends of the
product.

\begin{lemma}\label{shell}
For $0<\lambda<1$ let $J_\lambda(a,b)$ be the operator of the annulus
$\lambda\le |z|\le\lambda^{-1}$ with markings $a(1),b(-1)$. The boundary maps
are $\lambda\zeta,\lambda^{-1}\zeta$ for $|\zeta|=1$ and the unmarked operator
acts by $\lambda^{2\LL}$. There exist $0<\lambda<1$ and $K,S\ge1$ depending
only on $V$
such that all these operators on $\Dom$ extend to bounded operators
on $\HH$ with
\begin{equation}\label{shellweight}
 \norm{J_\lambda(a,b)}\le K\wn{S}{a}\wn{S}{b}\qquad(a,b\in V).
\end{equation}
\end{lemma}
\begin{proof}
Fix $\lambda$ for the moment and abbreviate $J=J_\lambda(a,b)$. First take
unit vectors $a,b$ homogeneous of degrees $d_a,d_b$. For unit vectors $x\in V_h$ and $y\in V_k$, cap the two boundary circles to compute $\langle y,Jx\rangle$. At $0$ the input coordinate is $\lambda\zeta$ and at infinity
the reflected coordinate in $1/z$ is also $\lambda\zeta$. The empty pairing is
$\langle\Om,\lambda^{2\LL}\Om\rangle=1$. Thus the two caps contribute
$\lambda^{h+k}$ to the four-point function with fixed coordinates and labels
$x,a,b,\Theta y$ at $0,1,-1,\infty$.

Cut along $|z-1/2|=\sqrt3/2$. The linear chart of the inner disc sends $0,1$
to $-p,p$. The reflected outer chart $z\mapsto\sqrt3/(2\bar z-1)$ sends
$-1,\infty$ to $-p,0$. The latter are the images of $-p,p$ under
$e(z)=(z-p)/2$, which maps $\D$ strictly inside itself since $(1+p)/2<1$. For
clarity the inner parameters centered at their new points
are both $2\zeta/\sqrt3$. The outer ones, still using
$\zeta$ for the original parameter, are obtained from the maps
\[
 -1+\zeta\longmapsto\frac{\sqrt3}{-3+2\zeta},\qquad 1/\zeta\longmapsto\frac{\sqrt3\,\zeta}{2-\zeta}
\]
after reflection. Pull these two outer parameters back by
$e^{-1}(w)=2w+p$ and subtract their new centers. This gives
germs fixing zero with nonzero derivative, independent of
$\lambda$. Apply $A_e$ to the vector for these pulled-back
markings at $-p,p$ to recover the outer vector. The operator
$A_e$ is a contraction by the M\"obius factorization in
Section~\ref{sec:prelim}. Theorem~\ref{main} bounds the inner and outer contributions, apart
from fixed germ factors, by $A^{\max(h,d_a)}$ and $A^{\max(k,d_b)}$. By
\eqref{germ} all the other factors are bounded exponentially in the
corresponding weights. In detail, if $B_1$ is a common constant for the four
changes
of local parameter, the product of the two vector norms is at most
\[
 \norm{A_e} B_1^{h+k+d_a+d_b+4} A^{\max(h,d_a)+\max(k,d_b)}.
\]
The exponent of $A$ is at most $h+k+d_a+d_b$. Restoring
$\lambda^{h+k}$ and taking the supremum over both grade unit
spheres gives a constant $C\ge1$ such that
\[
 \norm{\Pi_k J\Pi_h} \le C^{1+d_a+d_b}(\lambda C)^{h+k}.
\]
For instance we may take $C=\max(1,\norm{A_e})B_1^4 A$,
enlarging $B_1$ to at least one. Here $C$ depends only on the
fixed charts and the VOA. In particular it is independent of
$\lambda$. This estimates each block in operator norm, so the dimensions of
the grades do not occur.

Choose $\lambda$ with $\lambda C<1$. For homogeneous unit inputs
the sum of all block norms is at most
$C^{1+d_a+d_b}(1-\lambda C)^{-2}$, by two geometric series.
The corresponding operator series converges absolutely in
$\BH$. Its finite-energy matrix elements are those of $J$,
since each pair of grades selects exactly one block. Equality
on $V$ follows by density of the test vectors. Lemma~\ref{domain}
then gives equality on $\Dom$.

For unrestricted $a$ and $b$ take the finite sum over their
grades. With $K_0=C/(1-\lambda C)^2$ the triangle inequality gives
\[
 \norm{J_\lambda(a,b)}\le K_0 \left(\sum_{h\ge0}C^h\norm{\Pi_h a}\right) \left(\sum_{k\ge0}C^k\norm{\Pi_k b}\right).
\]
Cauchy--Schwarz with $2^{-h}$ bounds the first sum by
$(2/\sqrt3)\wn{2C}{a}$ and the second by $(2/\sqrt3)\wn{2C}{b}$.
Thus $S=2C$ and $K=4K_0/3$ work, with no dependence on an
energy cutoff.
\end{proof}

Fix the value of $\lambda$ just obtained. Scaling the marked annulus by
$\rho>0$ replaces its two local parameters by $\pm\rho+\rho\zeta$. For
$0<\rho'<\rho$ the two scaled annuli are disjoint precisely when
\[
 \rho'/\lambda<\lambda\rho,\qquad\text{or equivalently}\qquad \rho'/\rho<\lambda^2 .
\]

\Needspace{8\baselineskip}
\begin{lemma}\label{pairs}
Let $\rho_1,\ldots,\rho_k>0$ with
$\rho_{j+1}<\lambda^2\rho_j$ for $j<k$. For marks with labels
$a_j^\pm\in V$ and parametrizations
$\eta_j^\pm(\zeta)=\pm\rho_j+\rho_j\zeta$, let $F$ denote their
normalized sphere correlation. With the constants of
Lemma~\ref{shell} one has
\[
 |F|\le K^k\prod_{j=1}^k\wn{S}{a_j^+}\wn{S}{a_j^-}.
\]
\end{lemma}
\begin{proof}
Cut out $\lambda\rho_j\le |z|\le\rho_j/\lambda$.
The chart $z/\rho_j$ changes the two given parameters to translations
at $1,-1$. Thus the $j$th annulus acts by $J_j=J_\lambda(a_j^+,a_j^-)$.
The outer radius of annulus $j+1$ divided by the inner radius
of annulus $j$ is $q_j=\rho_{j+1}/(\lambda^2\rho_j)$.
The intervening unmarked annulus acts by $q_j^{\LL}$.
Starting at the inner cap, the pairing is therefore
\[
 F=\langle\Om,J_1 q_1^{\LL} J_2\cdots q_{k-1}^{\LL}J_k\Om\rangle .
\]
For $k=1$ this denotes $\langle\Om,J_1\Om\rangle$.
The product agrees with sewing on $\Dom$, since all those
restrictions agree with the bounded extensions. Removing every
mark replaces each $J_j$ by $\lambda^{2\LL}$, so the empty pairing
is one. Each $0<q_j<1$ gives a contraction because the spectrum of
$\LL$ is nonnegative. Apply \eqref{shellweight} to each $J_j$
and use $\norm\Om=1$.
\end{proof}

\begin{remark}[Why the weights matter]\label{weightsmatter}
A Hilbert norm bound on one varying label does not suffice even if all other
labels are fixed. Suppose $c>0$ and fix $0<s<\lambda^2$. For $n\ge2$ put
\[
 \nu_n^2=\frac{c}{12}(n^3-n),\qquad v^{(n)}=\nu_n^{-1}L_{-n}\Om,\qquad \nu_n>0.
\]
Since $\norm{L_{-n}\Om}^2=\langle\Om,[L_n,L_{-n}]\Om\rangle=\nu_n^2$, we have
$\norm{v^{(n)}}=1$. Take the labels $v^{(n)},\Om,\omega,\Om$ at $1,-1,s,-s$,
respectively, with the parametrizations of Lemma~\ref{pairs}. Only the first
label varies. The chart at $s$ contributes $s^2\omega$ in translation
coordinates. To compute the other field, use
$[L_{-1},L_{-j}]=(j-1)L_{-j-1}$ and $L_{-1}\Om=0$.
Starting at $L_{-2}\Om=\omega$ and iterating gives
$L_{-1}^{n-2}\omega=(n-2)!L_{-n}\Om$. Translation covariance
therefore gives
\[
 Y(L_{-n}\Om,z)=\frac{\partial_z^{\,n-2}T(z)}{(n-2)!}.
\]
For $|z|>s$, pairing the terms of $T(s)\Om$ with the vacuum
after applying $T(z)$ leaves only $L_j L_{-j}$, $j\ge2$.
Since $\nu_j^2=(c/2)\binom{j+1}{3}$, the binomial series gives
\[
 \langle T(z)T(s)\rangle_{\CP} =\sum_{j\ge2}\nu_j^2s^{j-2}z^{-j-2}=\frac{c}{2(z-s)^4}.
\]
The radial series converges locally uniformly for $|z|>s$,
so it can be differentiated at $z=1$.
Differentiate $n-2$ times and set $z=1$. The derivative of
$(z-s)^{-4}$ divided by $(n-2)!$ contributes
$(-1)^{n-2}\binom{n+1}{3}(1-s)^{-n-2}$.
The absolute value of the correlation is
\[
 \frac{cs^2}{2\nu_n}\binom{n+1}{3}(1-s)^{-n-2} =\frac{s^2\nu_n}{(1-s)^{n+2}}\longrightarrow\infty .
\]
Replacing the weight on $v^{(n)}$ by its Hilbert norm would
give a uniform bound, contradicting the last display.
\end{remark}

\Needspace{10\baselineskip}
\subsection{The vacuum in logarithmic coordinates}\label{sec:log}
To prove Proposition~\ref{line} we map the real configuration into the disc by
the inverse of a logarithm. Doubling gives the pairs of Lemma~\ref{pairs}. We
first estimate the norm of the transformed vacuum as the configuration grows.

For $0<r<1$ let
\[
 F_r(z)=-\log(1-rz),\qquad f_r(z)=\kappa_r F_r(z),\qquad \psi_r=A_{f_r}^*\Om .
\]
The principal logarithm gives a univalent $F_r$ near $\D$ since
$\operatorname{Re}(1-rz)>0$ there. Choose $\kappa_r>0$ with
$f_r(\D)\subset\D^\circ$. Decreasing $\kappa_r$ postcomposes $f_r$ with a
dilation whose adjoint fixes $\Om$, so $\psi_r$ is unchanged.

For $0<r<s<1$, use a common $\kappa$ for both maps. Then $f_r(w)=f_s(qw)$ with
$q=r/s$. The composition law gives
\begin{equation}\label{scale}
 \psi_r=q^{\LL}\psi_s .
\end{equation}

\Needspace{9\baselineskip}
\begin{lemma}\label{vac}
For $1/2\le r<1$ one has
\begin{equation}\label{vacbound}
 \norm{\psi_r}\le \norm{\psi_{1/2}} \left(\frac{2\sqrt3\,r^2}{\sqrt{1-r^2}}\right)^{c/2}.
\end{equation}
In particular $\norm{\psi_r}\le C(1-r)^{-c/4}$ with $C$ independent of $r$.
\end{lemma}

\begin{proof}
Put $H(r)=\norm{\psi_r}^2$. Since $A_{f_r}\Om=\Om$, we have
$\langle\Om,\psi_r\rangle=1$ and $H(r)\ge1$. Fix $r<s<1$. For $0<x<s$ formula
\eqref{scale} gives
\[
 H(x)=\sum_{h\ge0}(x/s)^{2h}\norm{\Pi_h\psi_s}^2 .
\]
On any compact subinterval of $(0,s)$ each differentiated series is dominated
by a summable series, since any fixed power of $h$ times a geometric factor of
ratio less than one is bounded. This also puts $\psi_r$ in every power domain
of $\LL$. Hence
\begin{equation}\label{der}
 r\frac{\dif}{\dif r}\log\norm{\psi_r} =\frac{rH'(r)}{2H(r)} =\frac{\langle\psi_r,\LL\psi_r\rangle}{H(r)} .
\end{equation}
No differentiability of the auxiliary choice $r\mapsto \kappa_r$ is needed.

We only need the mean of the transformed stress tensor.
Choose the exterior uniformization $\chi$ for this $f_r$
and the lift $\gamma$ in Proposition~\ref{discaction}. By
\eqref{weldvac} the unit vector $\psi_r/\norm{\psi_r}$ is
a phase times $U^*\Om$. Both vectors are smooth. Test
\eqref{angstress} against the constant function one. With
$T[1]=\LL$ on $\sm$, change variables $y=\gamma(x)$ to get
\[
 (U\LL U^*)|_{\sm}=T[\gamma'\circ\gamma^{-1}]+\left(\int_{S^1} E_\gamma\,\dif\sigma\right)1 .
\]
All vacuum expectations of the modes $L_n$ vanish, by
orthogonality for $n\ne0$ and $\LL\Om=0$ otherwise. Taking
the vacuum expectation gives the exact identity
\begin{equation}\label{mean}
 \frac{\langle\psi_r,\LL\psi_r\rangle}{H(r)}=\langle\Om,U\LL U^*\Om\rangle=\int_{S^1} E_\gamma\,\dif\sigma .
\end{equation}
The scalar in \eqref{weldvac} has canceled. This argument
only uses a smoothly smeared field.

Set $G_r=\chi^{-1}\circ f_r$ on the exterior side of the
circle near $S^1$. The curve $f_r(S^1)$ is analytic and
$G_r$ extends holomorphically across the circle by Schwarz
reflection. For $z=e^{ix}$ we have $G_r(z)=e^{i\gamma(x)}$.
The Schwarzian chain rule, with $\Sch_x(e^{ix})=1/2$, gives
\[
 -z^2\Sch G_r(z)+1/2=\Sch_x\gamma(x)+\gamma'(x)^2/2 .
\]
Substitution into \eqref{angstress} identifies the scalar
integrand in \eqref{mean} as
\begin{equation}\label{stress}
 E_\gamma(x)=\frac c{12}z^2\Sch G_r(z).
\end{equation}

The size of the neighborhood on which $G_r$ is univalent
matters here. We claim it extends univalently to
\[
 \mathcal U_r=\C\setminus\big([0,r]\cup[1/r,\infty)\big).
\]
On $\C\setminus[1/r,\infty)$ the principal logarithm defines
$f_r$, and exponentiation recovers $w$ from $f_r(w)$ through
$rw=1-\exp(-f_r(w)/\kappa_r)$. Hence if $|w|>1$ in this
domain, $f_r(w)$ lies outside $f_r(\D)$. The exterior formula
$G_r(w)=\chi^{-1}(f_r(w))$ is therefore injective, with
$1<|G_r(w)|<\infty$ since $\chi(\infty)=\infty$.
Inversion $w\mapsto1/\bar w$ interchanges the two parts of
$\mathcal U_r$ off $S^1$. On the inner part set
\[
 G_r(w)=1/\overline{G_r(1/\bar w)} .
\]
This is holomorphic, injective and has modulus less than one.
On $S^1$ the boundary map is a diffeomorphism onto $S^1$.
The reflection principle identifies the two formulas with
one holomorphic continuation at the seam. The three image
sets have disjoint moduli, proving the claim.

For $|z|=1$ let $x=\Re z$ and $A=|1-rz|=|z-r|$. The distance
to the outer slit is $|z-1/r|=A/r$, since $x\le1<1/r$.
The distance $\rho$ to the inner segment is at most $A$.
Projecting onto that segment gives
\begin{equation}\label{radius}
 \rho=\dist(z,[0,r]),\qquad \rho^2=1-x^2+\big(x-\min(r,\max(0,x))\big)^2 .
\end{equation}
Thus the open disc of radius $\rho$ about $z$ lies in
$\mathcal U_r$. We claim that $\rho^{-2}\le 1+A^{-2}$.
For $x\le0$ we have $\rho=1$, and for $x\ge r$ we have
$\rho=A$. In the remaining case $0<x<r$,
$A^2=1-x^2+(r-x)^2$. Since $r-x\le1-x$,
\[
 0\le \rho^{-2}-A^{-2}=\frac{(r-x)^2}{(1-x^2)A^2} \le\frac{(1-x)^2}{(1-x^2)^2}=\frac{1}{(1+x)^2}\le1 .
\]
This proves the claim, including the two real points of the
circle by the first two cases.

The geometric series for $(1-rz)^{-1}$ converges absolutely
and uniformly on the circle. Multiplying by the conjugate series
and integrating keeps only terms with equal powers. Hence
\[
 \int_{S^1}|1-rz|^{-2}\dif\sigma(z)=\sum_{j\ge0}r^{2j}=\frac1{1-r^2}.
\]
Use \eqref{der} and \eqref{mean}, then take absolute values inside
the integral. By \eqref{stress}, \eqref{kraus} and the bound
on $\rho^{-2}$, we obtain
\[
 0\le r\frac{\dif}{\dif r}\log\norm{\psi_r} \le\frac c2\int_{S^1}\rho^{-2}\dif\sigma(z) \le\frac c2\left(1+\frac{1}{1-r^2}\right).
\]
The lower bound is positivity of $\LL$. After division by $r$,
the function in parentheses contributes the primitive
\[
 \int_{1/2}^r\left(\frac1x+\frac1{x(1-x^2)}\right)\dif x =\log\frac{2\sqrt3\,r^2}{\sqrt{1-r^2}}.
\]
Indeed the integrand equals $2/x+x/(1-x^2)$ and the logarithm
vanishes at $1/2$. Exponentiating gives \eqref{vacbound}.
Finally $r^2\le1$ and $1-r^2\ge1-r$ give the stated power
bound, also when $c=0$.
\end{proof}

\subsection{From geometric separation to real gaps}
\begin{proof}[Proof of Proposition~\ref{line}]
Choose once and for all $l_*>0$ with $e^{-l_*}<\lambda^2$,
using the width in Lemma~\ref{shell}. Let $L$ be as in the
statement. The affine change $x\mapsto L(x-x_1)$ sends the
points to $y_j=L(x_j-x_1)$ and changes the translation labels
to $w_j=L^{\LL}v_j$. Put
\[
 \varepsilon=\tfrac12e^{-y_k},\qquad r=1-\varepsilon,\qquad b_j=e^{-y_j},\qquad z_j=\frac{1-b_j}{r}.
\]
Then $1/2\le r<1$, and $0=z_1<\cdots<z_k<1$ when $k>1$. For $k=1$ we have
$z_1=0$. Let $\xi$ be the vector for the $w_j$ in $\D$ with local maps
\[
 h_j(\zeta)=F_r^{-1}(y_j+\zeta) =\frac{1-b_je^{-\zeta}}{r}.
\]
Since $f_r(h_j(\zeta))=\kappa_r(y_j+\zeta)$, transport by $A_{f_r}$ followed
by the vacuum pairing gives the original sphere correlation. The factor
$\kappa_r$ here is a single global change of sphere coordinate. It acts on
both the points and their parametrizations. Lemma~\ref{vac} therefore gives
\begin{equation}\label{linevac}
 |\langle\Om,A_{f_r}\xi\rangle| \le \norm{\psi_r}\norm{\xi} \le C_1\,2^{c/4}e^{cy_k/4}\norm{\xi}.
\end{equation}

In particular $\kappa_r$ has produced no separate factor for
the individual states. To estimate $\norm{\xi}$, double the disc and pass to
the coordinate $\Phi(z)=(1-z)/(1+z)$. The interior points become
\[
 \rho_j=\Phi(z_j)=\frac{b_j-\varepsilon}{2-\varepsilon-b_j}>0.
\]
Since $\Phi(1/\bar z)=-\overline{\Phi(z)}$, the reflected points are
$-\rho_j$, including the reflection of $z_1=0$. The denominator increases with
$j$. Also $b_j\ge2\varepsilon$ and
\[
 \frac{\rho_{j+1}}{\rho_j}\le \frac{b_{j+1}-\varepsilon}{b_j-\varepsilon} \le\frac{b_{j+1}}{b_j}\le e^{-l_*}<\lambda^2 .
\]
The parametrizations must be compared on the scale of each $\rho_j$. Write
$\alpha_j=\varepsilon/b_j$ and $s_j=2-\varepsilon-b_j$. Relative to the
parametrization $\rho_j+\rho_j\zeta$ the new germ is
\[
 \gamma_j(\zeta)=\frac{\Phi(h_j(\zeta))}{\rho_j}-1 =\frac{e^{-\zeta}-\alpha_j}{1-\alpha_j}\, \frac{s_j}{s_j+b_j(1-e^{-\zeta})}-1.
\]
Here $0<\alpha_j\le1/2$, $0<b_j\le1$ and $1/2\le s_j\le2$. In particular
\[
 \gamma_j'(0)=-\frac1{1-\alpha_j}-\frac{b_j}{s_j}, \qquad |\gamma_j'(0)|\ge1 .
\]
To obtain a constant independent of the number and weights of
the states, we need more than boundedness of each fixed jet.
Write $b'_j=b_j/s_j$ and $a'_j=1/(1-\alpha_j)+b'_j$.
With $g(\zeta)=e^{-\zeta}-1$ one obtains the exact factorization
\begin{equation}\label{gammafactor}
 \gamma_j(\zeta)=a'_j\frac{g(\zeta)}{1-b'_j g(\zeta)}, \qquad 0<b'_j\le2,\quad 1\le a'_j\le4 .
\end{equation}
Indeed the first fraction of the preceding expression for
$1+\gamma_j$ is $1+g/(1-\alpha_j)$, and the second is
$(1-b'_jg)^{-1}$. Subtracting one gives \eqref{gammafactor}.
In the reflected chart $-\rho_j+\rho_j\zeta$ the centered
germ is $\widetilde\gamma_j(\zeta)=-\overline{\gamma_j(\bar\zeta)}$.
The coefficients in \eqref{gammafactor} are real, so the reflected
germ differs by a final dilation by $-1$.

The doubled labels are $a_j^+=(\gamma_j)_* w_j$ and
$a_j^-=(\widetilde\gamma_j)_*\Theta w_j$. Apply
Lemma~\ref{weightedgerm} at the fixed weight $S$ of
Lemma~\ref{shell} with one common constant $B_2$ for these germs.
The equality $\wn{T}{\Theta w}=\wn{T}{w}$ holds for $T\ge1$.
Putting $R_*=2B_2S$ and $D_0=2B_2/\sqrt3$ gives
\[
 \wn{S}{a_j^\pm}\le D_0\wn{R_*}{w_j} =D_0\wn{R_*L}{v_j}.
\]
Since the empty pairing for the double of the standard disc
is one, Lemma~\ref{pairs} now yields
\[
 \norm{\xi}^2\le (K D_0^2)^k\prod_{j=1}^k\wn{R_*L}{v_j}^{2}.
\]
Use the square root in \eqref{linevac}. As $k\ge1$ the choice
$C_*=\max(1,2^{c/4}C_1)\sqrt K D_0$ absorbs the one vacuum
factor. This proves \eqref{linebound} because
$y_k=L(x_k-x_1)$. All constants were fixed before choosing $L$,
the configuration or the labels.
\end{proof}

\Needspace{8\baselineskip}
\subsection{Removal of the endpoint weights}\label{mainproofs}
\begin{proof}[Proof of Theorem~\ref{tangent}]
Lemma~\ref{positions} gives the ordered points $-3$, then
$4j+1,4j+3$ for $0\le j<n$, and finally $4n+3$.
The first gap is $1-(-3)=4$ and the last is
$(4n+3)-(4n-1)=4$. The intervening gaps are two and the
diameter is $4n+6$. In the translation charts the inner labels
are $(1-P)_*\Theta u$ and $(P-1)_*u$, each repeated $n$ times.
The two end labels are $(3-Q)_*\Theta v$ and $(Q-3)_*v$.
There are just four centered germs, all independent of $n$.

Take $L=\max(1,l_*/2)$ in \eqref{linebound}, and use
Lemma~\ref{weightedgerm} with $S=R_* L$ on this finite list.
Choose $B_3\ge1$ working for all four germs, and put
$R=2B_3R_*L$. The norm $\wn{R_*L}{\cdot}$ of an inner label is
at most $(2B_3/\sqrt3)\wn{R}{u}$, and that of an end label is
at most $(2B_3/\sqrt3)\wn{R}{v}$. Since $4n+6\le4(2n+2)$,
$K=(2B_3/\sqrt3)C_* e^{cL}$ gives
\begin{equation}\label{mom}
 |m_n(v)|\le \big(K\wn{R}{v}\big)^2 \big(K\wn{R}{u}\big)^{2n}\qquad(n\ge1).
\end{equation}
These same $K,R$ work for every $u,v\in V$.

For $j\ge0$, all vectors $B^j v$ belong to $\Dom$. Moving $j$
copies of $B$ to the first slot by symmetry shows
\[
 m_{2j}(v)=\norm{B^jv}^2,\qquad m_{2j+1}(v)=\langle B^jv,BB^jv\rangle=\norm{SB^jv}^2 .
\]
In particular every moment is nonnegative. Fix $v\in V$ with
$\norm v=1$. Cauchy--Schwarz gives
$m_j(v)^2\le\norm{B^jv}^2=m_{2j}(v)$. Applying this successively
at $1,2,4,\ldots,2^{l-1}$ and using \eqref{mom} yields
\[
 \norm{S_u v}^2=m_1(v)\le m_{2^l}(v)^{1/2^l} \le \big(K\wn{R}{u}\big)^2\big(K\wn{R}{v}\big)^{2/2^l}.
\]
For this fixed $v$ the last factor tends to one, since
$1\le K\wn{R}{v}<\infty$. The remaining bound is independent
of $v$, so taking the supremum over all unit vectors of $V$ is
now legitimate. Homogeneity gives \eqref{S}, also when either
input vanishes. Density of $V$ gives a unique bounded extension
in the second variable of $(u,v)\mapsto S_u v$.

For the extension in $u$, uniqueness on the dense subspace
$V\subset\HH$ makes $u\mapsto S_u$ linear into $\BH$.
If $u\in\mathcal V_R$, the estimates just proved give
\[
 \norm{S_{P_Mu}-S_{P_Nu}}_{\op} \le K\wn{R}{(P_M-P_N)u}\longrightarrow0 \qquad(M,N\to\infty).
\]
Completeness of $\BH$ gives a limit $S_u$. Since
$\wn{R}{P_Nu}\to\wn{R}{u}$, passing to the limit in
$\norm{S_{P_Nu}}_{\op}\le K\wn{R}{P_Nu}$ proves the same bound
for $S_u$. Limits of these linear maps are linear. Approximation in
$\wn{R}{\cdot}$ by any other
sequence of finite-energy vectors gives the same limit.
\end{proof}

\section{From the tangent disc to closed smeared fields}\label{sec:direct}

We derive strong locality directly from \eqref{S}. The first
step follows the round comparison in [\href{https://arxiv.org/abs/2612.14770v1}{arXiv:2612.14770v1}]. For the
domain problem we use a heat evolution localized by a
nonnegative smooth function. We prove its required regularizing
property without passing to an annulus with a nonsmooth
inverse at a common boundary arc.

\subsection{The dependence on the weight}
\Needspace{9\baselineskip}
\begin{proposition}\label{energy}
There are $C_0,R_0\ge1$ such that, for $a\in V_d$,
$C_a=C_0 R_0^d\norm a$ satisfies
\begin{equation}\label{round}
 \norm{J_{1-t,1+t}(a)}\le C_a t^{-d}\qquad(0<t<1).
\end{equation}
For every $n\in\Z$ and $\xi\in V$ one has
\begin{equation}\label{modes}
 \norm{a_n\xi}\le 2^d e C_a(1+|n|)^d\norm{(1+\LL)^d\xi}.
\end{equation}
\end{proposition}
\begin{proof}
The map
\[
 \Phi_t(z)=\frac{(1+t)(1-z)}{(1+t)^2-z}
\]
takes the outer disc onto $\D$ and the marked point to zero. Indeed
$\Phi_t((1+t)z)=(\beta_t-z)/(1-\beta_t z)$ with $\beta_t=(1+t)^{-1}$. The
image of the inner disc is a round disc with real diameter endpoints
\[
 \Phi_t(1-t)=\frac{1+t}{3+t}>\frac13,\qquad \Phi_t(t-1)=\frac{(1+t)(2-t)}{2+t+t^2}<1 .
\]
The differences from the endpoints $1/3$ and $1$, measured
towards the interior, are $2t/(3(3+t))$ and $2t^2/(2+t+t^2)$,
respectively. Both circles have centers on the real axis, and the diameter of
$f(\D)$ is $[1/3,1]$ for $f(z)=(2+z)/3$. The strict inequalities at the
endpoints therefore put the entire image of the closed inner disc in
$f(\D^\circ)$. Put
\[
 \alpha_t(z)=\Phi_t((1+t)z),\quad \eta_t(z)= f^{-1}(\Phi_t((1-t)z)),\quad k_t(\zeta)=\Phi_t(1+t\zeta)=-\frac{(1+t)\zeta}{2+t-\zeta}.
\]
Here $\alpha_t$ is a disc automorphism, and $\eta_t$ is a strict M\"obius
embedding. Hence $A_{\alpha_t}$ is unitary and $\norm{A_{\eta_t}}\le1$. Since
$\Phi_t(1+\zeta)=k_t(\zeta/t)$, covariance gives on $V$
\begin{equation}\label{factor}
 A_{\alpha_t} J_{1-t,1+t}(a) =t^{-d} S_{(k_t)_*a}\, A_{\eta_t}.
\end{equation}
Indeed $f\circ\eta_t$ and the transported input embedding both equal
$\Phi_t((1-t)z)$. The marking is at zero with germ
$k_t\circ(t^{-1}\mathrm{id})$, which acts on $a$ by $t^{-d}(k_t)_*$. These parameters describe the actions on configuration vectors. On $A_{\eta_t}V\subset\Dom$ one may use the bounded
extension of $S_{(k_t)_*a}$ by Lemma~\ref{domain}. Write
$k_t(\zeta)=a_0\zeta/(1-b\zeta)$, where
$a_0=-(1+t)/(2+t)$ and $b=1/(2+t)$. Thus $0<|a_0|\le1$
and $|b|\le1/2$. Lemma~\ref{weightedgerm}, with the identity
as fixed germ, gives $B_4\ge1$ independent of $t,d$ such that
\[
 \wn{R}{(k_t)_*a}\le (2B_4/\sqrt3)(2B_4R)^d\norm a .
\]
Here $R$ is the weight in Theorem~\ref{tangent}. Apply \eqref{S}
and take norms in \eqref{factor}. Unitarity of $A_{\alpha_t}$
and contractivity of $A_{\eta_t}$ give \eqref{round} on $V$
with $C_0=2KB_4/\sqrt3$ and $R_0=2B_4R$.
Lemma~\ref{domain} identifies the extension with the marked
action on $\Dom$.

Fix $n\in\Z$. For $m\ge0$ put $k=m-n$. The block vanishes if $k<0$. If
$k\ge0$, write $R_+=1+t$ and $r=1-t$. Scaling the outer disc to $\D$ sends the
marked state to $R_+^{-d}a$ at $1/R_+$ and the input to $(r/R_+)^m\Pi_m\xi$.
The only mode reaching $V_k$ is $a_{m-k}$. Thus the scalar multiplying it is
$R_+^{-d}(r/R_+)^m R_+^{m-k+d}=R_+^{-k}r^m$, giving
\[
 \Pi_k J_{1-t,1+t}(a)\Pi_m =(1+t)^{-k}(1-t)^m a_n\Pi_m .
\]
This is a matrix coefficient identity at finite energy. In particular it
requires no operator $Y(a,1)$ on $\HH$. Set $t=1/(m+k+2)$. The integral
formulas for $\log(1+t)$ and $-\log(1-t)$ bound
each by $t/(1-t)$, whence
\[
 k\log(1+t)-m\log(1-t)\le\frac{m+k}{m+k+1}\le1.
\]
Since $m+k+2=2m-n+2\le2(1+m)(1+|n|)$, inversion of the
scalar block and \eqref{round} give
\[
 \norm{a_n\Pi_m}\le e C_a(m+k+2)^d \le e C_a\,2^d(1+m)^d(1+|n|)^d.
\]
For fixed $n$ the output grades for different $m$ are orthogonal. Squaring the
last bound on each $\Pi_m\xi$ and summing produces the factor
$\sum_m(1+m)^{2d}\norm{\Pi_m\xi}^2=\norm{(1+\LL)^d\xi}^2$, as required in
\eqref{modes}. This choice of $t$ includes $m=k=0$ and $d=0$.
\end{proof}

\subsection{Smooth domains}
Proposition~\ref{energy} makes \eqref{smear} and \eqref{formsmear} available
for every state. We need their extensions to the smooth domain. On $V$ we have
$X_0(a^\sharp,\bar h)\subset X_0(a,h)^*$. For an inhomogeneous state the
finite sum over its homogeneous components is taken before closure.

For $a\in V_d$, \eqref{modes} and the shift of grade imply
\[
 \norm{a_n\xi}_{\HH_j}\le C_{a,j}(1+|n|)^{d+j}\norm{\xi}_{\HH_{j+d}}.
\]
Indeed $1+m-n\le(1+m)(1+|n|)$ on every nonzero block. Rapid decay of $\widehat h(n)$ gives absolute convergence of the smeared series in $\HH_j$ for inputs
in $\HH_{j+d}$ and continuity between these two spaces. Applying the estimate
to $P_N\xi$ and using closedness shows that $\HH_{j+d}\subset\opdom X(a,h)$
and that the series agrees there with $X(a,h)$. In particular $X(a,h)$ maps
$\sm$ into itself. This subspace is a core because it contains the original
domain $V$.

For $\xi,\eta\in\sm$, apply \eqref{formsmear} to
$P_N\xi,P_N\eta$. Choose one $d$ with
$a,a^\sharp\in\Vle{d}$. Convergence in $\HH_d$ and the bounds
just established give, for $X=X(a,h)$,
\[
 \langle\eta,X\xi\rangle =\langle X(a^\sharp,\bar h)\eta,\xi\rangle.
\]
For fixed $\eta$ both sides are continuous in the graph norm
of $X$. Since $\sm$ is a core, the identity holds for every
$\xi\in\opdom X$. It follows that
\[
 X^\natural:=X^*|_{\sm}=X(a^\sharp,\bar h)|_{\sm}.
\]
This argument does not require $\sm$ to be a core for $X^*$.

\subsection{Commutation on smooth vectors}
Let $a\in V_d$, $b\in V_e$ and $\xi\in\sm$. Applying the
single-mode estimate first to $a_n$ gives
\[
 \norm{a_n b_m\xi}_{\HH_j} \le C_{a,j}(1+|n|)^{d+j}\norm{b_m\xi}_{\HH_{j+d}} .
\]
Using the estimate for $b_m$ with $j+d$ derivatives yields
\[
 \norm{a_n b_m\xi}_{\HH_j} \le C_{a,j}C_{b,j+d}(1+|n|)^{d+j}(1+|m|)^{e+j+d} \norm{\xi}_{\HH_{j+d+e}} .
\]
In the reverse order we get
\[
 \norm{b_m a_n\xi}_{\HH_j} \le C_{b,j}C_{a,j+e}(1+|m|)^{e+j}(1+|n|)^{d+j+e} \norm{\xi}_{\HH_{j+d+e}} .
\]
The Fourier coefficients of a smooth function on the two-torus
are bounded by a constant times
$(1+|n|)^{-q}(1+|m|)^{-q}$ for every positive integer $q$.
Choose $q>j+d+e+1$. The two resulting series are absolutely
summable in $\HH_j$, with a bound continuous in the input
norm of $\HH_{j+d+e}$. For a product test function their sums
are the two iterated smearings by the single-field continuity
and absolute convergence.

On $V$, algebraic locality says that multiplication by $(z-w)^N$ kills the
commutator for some $N$, coefficient by coefficient. The factors $z^d,w^e$
used in shifted modes preserve this identity. Passing from $P_\ell\xi$ to
$\xi$ in $\HH_{j+d+e}$ proves it on $\sm$. If $\supp h$ and $\supp k$ are
disjoint, the function $h(z)k(w)/(z-w)^N$, extended by zero near the diagonal,
is smooth. Testing with it gives $X(a,h)X(b,k)\xi=X(b,k)X(a,h)\xi$. Finite sums give the assertion for inhomogeneous labels. By
\eqref{formsmear} and the core argument above it also holds
when either field is replaced by its adjoint on $\sm$, since
complex conjugation leaves the test function support unchanged.

\subsection{A local heat estimate}\label{localheat}
The following argument uses only round annuli. Its purpose is
to replace a positive rotation speed by one that vanishes on
an open set, without losing the boundedness of the regularized
field. We first record covariance on $\sm$, before taking any
operator closures.

Write $Z(a,x)=Y(z^{\LL}a,z)$ for $z=e^{ix}$ as a distribution.
Given an angle lift $\gamma$ as in Section~\ref{realtransport}, define the formal
centered coordinate $k_{\gamma,x}$ by the Taylor series in $s$
\[
 k_{\gamma,x}(e^{is}-1)=\exp\big(i(\gamma(x+s)-\gamma(x))\big)-1 .
\]
Only finite jets occur, so $\gamma$ need not be analytic.
Let $U$ implement a path from the identity to $\gamma$ as in
Lemma~\ref{stresscov}. On smooth vectors,
\begin{equation}\label{fieldcov}
 UZ(a,x)U^*=Z((k_{\gamma,x})_*a,\gamma(x)).
\end{equation}
The meaning of the right side is pullback of a distribution
against the given diffeomorphism, with the indicated smooth
state coefficients. To prove this formula, use first $v=e^{imx}$ and the
infinitesimal change $\dot z=iz^{m+1}$. The commutator
\eqref{ward} for arbitrary integer $m$ has the same expression
with $j\ge0$ and generalized binomial coefficients, by the VOA
Jacobi identity. It truncates on every label. The point term
is the translation derivative. In the centered multiplicative
coordinate $w$ the infinitesimal change is
\[
 i e^{imx}\big((1+w)^{m+1}-(1+w)\big).
\]
Indeed it is obtained by differentiating the quotient of
the images of $z(1+w)$ and $z$. The subtraction accounts for
the derivative of the prefactor $z^{\LL}$ in $Z$. The
coefficients of $w^j$, $j\ge1$, act by $L_{j-1}$, precisely
the remaining terms of $[iL_m,Z(a,x)]$ after subtracting
$v\partial_x Z(a,x)$. For example, for a label of weight $d$, the $j$th
term with $j\ge1$ is
$i e^{imx}\binom{m+1}{j}Z(L_{j-1}a,x)$ before subtracting the
derivative of the prefactor. The subtraction removes
$i e^{imx}Z(L_0a,x)$, as required. This proves the infinitesimal rule.
The coefficients used at any fixed degree grow polynomially
in $m$, so the estimates for the modes and the rapid Fourier
decay of a smooth velocity give the same rule for $D(v)$.
The identity $k_{\alpha\circ\gamma,x} =k_{\alpha,\gamma(x)}\circ k_{\gamma,x}$ follows by substituting
the defining series. It shows that the derivative of the
right side of \eqref{fieldcov} along the path is its commutator
with $D(v_t)$. After smearing, the change of variables
$y=\gamma_t(x)$ produces smooth test functions depending
smoothly on $t$, with labels in a fixed finite sum of grades.
The bounds at all levels therefore permit differentiating
on $\sm$. Conjugating back gives zero derivative,
which proves \eqref{fieldcov}.

\begin{lemma}\label{smallarc}
Fix $0<\epsilon\le1$, $a\in V_d$ and $h\in C^\infty(S^1)$.
Suppose the angle lift $\gamma$ has derivative
$\lambda\in(0,1]$ on a neighborhood of $\supp h$. For $\lambda\le\beta\le 2\lambda$ one has
\begin{equation}\label{arcbound}
 \left\|\int h(x) Z(a,\gamma(x))e^{-\epsilon\beta\LL}\,\dif\sigma(x)\right\|\le C_{a,h}(\epsilon\lambda)^{-d}.
\end{equation}
The norm is that of the extension from finite-energy vectors.
The constant is independent of $\epsilon,\beta,\lambda,\gamma$.
\end{lemma}
\begin{proof}
Put $l=\epsilon\beta$ and take unit vectors $\eta,\xi\in V$.
For $-l/2\le s\le0$ let
\[
 b(s)=\int h(x)\left\langle\eta,\sum_n a_n e^{-n(s+i\gamma(x))}e^{-l\LL}\xi\right\rangle\,\dif\sigma(x).
\]
The tested sum is finite. For $-l/2\le s<0$, set $R=e^{-s}$
and $r=e^{-l-s}$. Before rotation by $\gamma(x)$, the block
from $V_m$ to $V_k$ has multiplier
$e^{-s(m-k)-lm}=R^{-k}r^m$. Thus the expression between the test vectors
is the corresponding matrix coefficient of
$e^{i\gamma(x)\LL}J_{r,R}(a)e^{-i\gamma(x)\LL}$, by
Proposition~\ref{energy}. Indeed the phase on this block is
$e^{i(k-m)\gamma(x)}$. With
$t=\min(1-r,R-1)$ we have
\[
 J_{r,R}(a)=\big((1+t)/R\big)^{\LL}J_{1-t,1+t}(a)\big(r/(1-t)\big)^{\LL}.
\]
This equality holds on configuration vectors by composing
the concentric inclusions with the marked annulus. The outer
factors are contractions. Since $0<l\le2$ and
$l+s\ge -s$, we have $1-r\ge e^{-2}(-s)$ and $R-1\ge-s$.
Equation \eqref{round} bounds the tested sum by
$C_a e^{2d}(-s)^{-d}$. Each $s$-derivative acts on the
exponential as $-i\lambda^{-1}\partial_x$ on the support.
After integration by parts, with every derivative of $h$
still supported there, we have
\[
 |b^{(j)}(s)|\le C_a e^{2d}\lambda^{-j}\norm{h^{(j)}}_{L^1}(-s)^{-d}\qquad(0\le j\le d+1).
\]
Taylor expansion from $-l/2$ to zero gives
\[
 b(0)=\sum_{j=0}^d\frac{(l/2)^j}{j!}b^{(j)}(-l/2)+\frac1{d!}\int_{-l/2}^0(-s)^d b^{(d+1)}(s)\,\dif s .
\]
The $j$th finite term is bounded by a constant times
$\lambda^{-j}l^{j-d}$, and the factor $(-s)^d$ cancels
the singularity in the integral. Since
$\epsilon\lambda\le l\le2\epsilon\lambda$ and $\epsilon\le1$,
\[
 \lambda^{-j}l^{j-d}\le\epsilon^{j-d}\lambda^{-d}\le(\epsilon\lambda)^{-d},\qquad \lambda^{-d-1}l\le 2\epsilon\lambda^{-d}\le 2(\epsilon\lambda)^{-d}.
\]
The resulting bound is uniform in the finite energy supports
of $\eta,\xi$. The bounded sesquilinear form on $V\times V$
extends by density and yields the operator in \eqref{arcbound}.
For fixed $\gamma$, changing variables to $y=\gamma(x)$
gives the smooth test $(h/\gamma')\circ\gamma^{-1}$.
Approximation in $\HH_d$ by spectral truncations therefore
identifies the extension on $\sm$ with the smeared product.
\end{proof}

\begin{proposition}\label{boundary}
Let $0\le b\le1$ be smooth and equal to one near $\supp h$.
Denote by $A_\epsilon$ the time-$\epsilon$ evolution of $-T[b]$
in Lemma~\ref{gal}. For every $d\ge0$ there is a constant
$C_{d,h,b}$ such that for $a\in\Vle d$ and $0<\epsilon\le1$,
\begin{equation}\label{onereg}
 A_\epsilon\HH\subset\opdom X(a,h),\qquad \norm{X(a,h)A_\epsilon}_{\op}\le C_{d,h,b}\epsilon^{-d}\norm a .
\end{equation}
Moreover $A_\epsilon$ is self-adjoint, preserves $\sm$ and
converges strongly to the identity on every $\HH_j$ as
$\epsilon\downarrow0$.
\end{proposition}
\begin{proof}
For $0<\delta\le1$ put $b_\delta=b+\delta$. Choose
$\beta_\delta,\gamma_\delta,U_\delta$ as in
\eqref{straighten}. On the prescribed neighborhood the slope
is $\lambda=\beta_\delta/(1+\delta)$, which is at most one
since $\beta_\delta\le1+\delta$. There
$k_{\gamma_\delta,x}(w)=(1+w)^\lambda-1$.
On a homogeneous label of weight $d$ write
\[
 (k_{\gamma_\delta,x})_*a=\sum_{j=0}^d\lambda^j v_j(\lambda),\qquad v_j(\lambda)=\Pi_j\left(\frac{(1+w)^\lambda-1}{\lambda}\right)_*a .
\]
The factor $\lambda^j$ comes from postcomposing the
normalized germ by dilation through $\lambda$.
The normalized germs have derivative one and each Taylor
coefficient extends continuously to $\lambda=0$ by the binomial
formula. Indeed the coefficient of $w^m$ for $m\ge1$ is
$\prod_{i=1}^{m-1}(\lambda-i)/m!$, with value
$(-1)^{m-1}/m$ at zero. The limiting jet is that of
$\log(1+w)$ and still has derivative one. Compactness of
the normalized jets through order $d+1$ bounds all
$\norm{v_j(\lambda)}$ by a constant times $\norm a$, uniformly
in $\lambda$.

The evolution for $-T[b_\delta]$ is
$A_{\epsilon,\delta}=e^{-\epsilon\kappa_{b_\delta}} U_\delta^*e^{-\epsilon\beta_\delta\LL}U_\delta$ by
\eqref{straighten} and uniqueness on $\sm$. Apply \eqref{qei} to $b_\delta$ at the unit
vector $U_\delta^*\Om\in\sm$. By \eqref{straighten} this gives
$\kappa_{b_\delta}\ge-(c/12)\norm{b''}_\infty$, so the scalar
factor is bounded by $\exp((c/12)\norm{b''}_\infty)$ for
all the parameters considered here. Conjugate $X(a,h)A_{\epsilon,\delta}$ on $\sm$
by $U_\delta$ and use \eqref{fieldcov}. Each grade $j$ now
contributes $\lambda^j$ times the integral in
Lemma~\ref{smallarc} with label $v_j(\lambda)$. Here $\lambda\le\beta_\delta\le2\lambda$.
The bound in \eqref{arcbound} is uniform for labels in
bounded subsets of $V_j$ by expansion in a fixed orthonormal
basis of that finite-dimensional space. More precisely,
apply the estimate to each basis vector and use
Cauchy--Schwarz on its coefficients. The $j$th contribution
is bounded by a fixed constant times
\[
 \lambda^j(\epsilon\lambda)^{-j}\norm a=\epsilon^{-j}\norm a\le\epsilon^{-d}\norm a.
\]
Sum over these $j$, and then apply the homogeneous result
to each $\Pi_m a$ for $0\le m\le d$. Since
$\sum_{m=0}^d\norm{\Pi_m a}\le\sqrt{d+1}\norm a$, this gives
the desired bound on $\sm$ uniformly in $\delta$, without
bounds on the derivatives of $\gamma_\delta$ away from the
support of $h$.

Keep $\epsilon>0$ fixed. The velocities $i b_\delta$ converge
smoothly to $i b$ with a common numerical bound by \eqref{qei}.
Lemma~\ref{gal} gives strong convergence of $A_{\epsilon,\delta}$
to $A_\epsilon$ on every level. Taking matrix elements on
$\HH$ shows that $A_\epsilon$ is self-adjoint. For a smooth
$\xi$ and $a\in\Vle d$ we have
\[
 \norm{X(a,h)(A_{\epsilon,\delta}-A_\epsilon)\xi}\le C_{a,h}\norm{(A_{\epsilon,\delta}-A_\epsilon)\xi}_{\HH_d}\longrightarrow0.
\]
Thus the estimate uniform in $\delta$ passes to
$X(a,h)A_\epsilon$ on $\sm$. Denote its bounded extension
by $B_\epsilon$. For any $\xi\in\HH$,
\[
 (A_\epsilon P_N\xi,X(a,h)A_\epsilon P_N\xi)\longrightarrow(A_\epsilon\xi,B_\epsilon\xi)
\]
in $\HH\oplus\HH$. Closedness of $X(a,h)$ gives both
claims in \eqref{onereg}. Only now do we vary $\epsilon$.
Strong continuity at zero on each level follows from
Lemma~\ref{gal}. In particular this last limit uses no
uniform norm bound for $B_\epsilon$.
\end{proof}

\subsection{Commutation of closed fields}
We isolate the two uses of graph closure. In the second one
the vector to which the regularizer is applied may have no
known smoothness.

\begin{lemma}\label{reggraph}
Let $X,Y$ be closed densely defined operators on $\HH$ with
cores $\mathcal C_X,\mathcal C_Y$, respectively. Suppose
$A_\epsilon$ is bounded, $A_\epsilon\HH\subset\opdom X$ and
$T_\epsilon=XA_\epsilon$ is bounded. Assume that
\begin{enumerate}
\item[\textup{(i)}] each of $A_\epsilon,T_\epsilon$ and their
adjoints preserves $\mathcal C_Y$ and commutes with $Y$ there,
\item[\textup{(ii)}] $A_\epsilon\to1$ strongly on $\HH$ and
$T_\epsilon\xi\to X\xi$ for $\xi\in\mathcal C_X$.
\end{enumerate}
Then $W^*(X)\subset W^*(Y)'$.
\end{lemma}
\begin{proof}
Fix $\epsilon$ and put $D=A_\epsilon$ or $T_\epsilon$.
For $\eta\in\opdom Y$ choose $\eta_n\in\mathcal C_Y$ converging
to $\eta$ in the graph norm of $Y$. By \textup{(i)},
\[
 (D\eta_n,YD\eta_n)=(D\eta_n,DY\eta_n)\longrightarrow(D\eta,DY\eta).
\]
The closed graph is invariant under $D\oplus D$. Applying the same
argument to $D^*$ proves invariance under the adjoint. Thus its
orthogonal complement is also invariant under $D\oplus D$ and
Lemma~\ref{graphs} gives
\begin{equation}\label{commutant}
 A_\epsilon,T_\epsilon\in W^*(Y)'.
\end{equation}
Let $W$ be a unitary in $W^*(Y)$ and take $\xi\in\mathcal C_X$.
The pair on the left below lies in $\Gr(X)$ because
$A_\epsilon$ maps the whole Hilbert space into $\opdom X$.
By \eqref{commutant} and \textup{(ii)},
\[
 (A_\epsilon W\xi,XA_\epsilon W\xi) =(A_\epsilon W\xi,W T_\epsilon\xi)\longrightarrow(W\xi,WX\xi).
\]
In the first slot we use strong convergence at the fixed vector
$W\xi\in\HH$. Only in the second slot do we need convergence on
the core, and there the input is $\xi$. Closedness puts
$(W\xi,WX\xi)$ in $\Gr(X)$. For arbitrary $\eta\in\opdom X$
approximate its graph pair by pairs from $\mathcal C_X$ and
apply the bounded $W\oplus W$. Closedness again gives
$(W\eta,WX\eta)\in\Gr(X)$. The same argument for $W^*$ gives
commutation with $\gproj{X}$. By Lemma~\ref{graphs} and generation
by unitaries, $W^*(Y)\subset W^*(X)'$, as required.
\end{proof}

\Needspace{7\baselineskip}
\begin{proposition}\label{strong}
Let $a,b\in V$ and $h,k\in C^\infty(S^1)$ with disjoint supports. Put
$X_1=X(a,h)$ and $X_2=X(b,k)$. Then $W^*(X_1)\subset W^*(X_2)'$.
\end{proposition}
\begin{proof}
If a support is empty the corresponding field is zero, so
its generated algebra consists of scalars. Suppose both supports are nonempty.
Compactness gives positive distance between the supports. Choose a smooth function $0\le b_0\le1$ equal to one on a
neighborhood of $\supp h$ with support disjoint from $\supp k$.
Let $A_s$ be the evolution of $-T[b_0]$ in
Proposition~\ref{boundary}. Put $T_\epsilon=X_1A_\epsilon$.
All the range and norm hypotheses in Lemma~\ref{reggraph}
now hold. For $Z=X_2|_{\sm}$ or $X_2^\natural$ the commutation
on smooth vectors above gives $[T[b_0],Z]=0$. For
$\xi\in\sm$ and $0<s<\epsilon$,
\[
 \frac{\dif}{\dif s}\big(A_{\epsilon-s} Z A_s\xi\big)=A_{\epsilon-s}[T[b_0],Z]A_s\xi=0 .
\]
Indeed for $b,b^\sharp\in\Vle e$ differentiate $A_s\xi$
on level $e$ before applying $Z$. The difference quotient
of the left factor acts on the fixed smooth vector $ZA_s\xi$
by the initial-endpoint derivative of Lemma~\ref{gal}. The
remaining quotient converges in $\HH$ and the left factors
are uniformly bounded, which justifies the product rule.
Continuity at both endpoints proves $ZA_\epsilon=A_\epsilon Z$
on $\sm$. The adjoint of $A_\epsilon$ is itself. We have
$T_\epsilon^*|_{\sm}=A_\epsilon X_1^\natural$. Indeed for
$\eta\in\sm$ and any $\xi\in\HH$, \eqref{onereg} allows
us to use the adjoint on the pair $\eta,A_\epsilon\xi$.
Thus
\[
 \langle\eta,T_\epsilon\xi\rangle=\langle X_1^\natural\eta,A_\epsilon\xi\rangle=\langle A_\epsilon X_1^\natural\eta,\xi\rangle .
\]
 Both $T_\epsilon$
and $T_\epsilon^*$ preserve $\sm$, and there
\[
 X_2 T_\epsilon=X_1 X_2 A_\epsilon=T_\epsilon X_2,\qquad X_2 T_\epsilon^*=A_\epsilon X_1^\natural X_2=T_\epsilon^*X_2 .
\]
Thus condition \textup{(i)} holds with both cores equal to
$\sm$. For \textup{(ii)} use strong convergence on $\HH$
and, when $a\in\Vle d$, the estimate
\[
 \norm{T_\epsilon\xi-X_1\xi}\le C_{a,h}\norm{A_\epsilon\xi-\xi}_{\HH_d}\longrightarrow0\qquad(\xi\in\sm).
\]
Lemma~\ref{reggraph} gives the conclusion without a bound
uniform in $\epsilon$ for $T_\epsilon$.
\end{proof}

\begin{proof}[Proof of Theorem~\ref{thm}]
Theorem~\ref{tangent} and Proposition~\ref{energy} give
polynomial energy bounds. For disjoint arcs, the preceding
proposition puts every generating algebra of one arc in the
commutant of every generating algebra of the other. Taking
von Neumann joins gives locality. The construction of Carpi,
Kawahigashi, Longo and Weiner~\cite{CKLW} applies to this
simple unitary VOA and gives the asserted irreducible conformal
net. This finishes the proof before any assertion about bounded
maps on a Hilbert tensor product is used.
\end{proof}

\Needspace{7\baselineskip}
\begin{remark}[The case of a larger vacuum space]\label{nonsimple}
Strong locality extends to a unitary VOA with $\dim V_0>1$,
lower-bounded integral grading and finite-dimensional homogeneous
spaces. We give the reduction to the simple case. Let $x\ne0$ be of lowest weight $h$. Since
$L_1x=0$, the adjoint identity gives
$\norm{L_{-1}x}^2=2h\norm{x}^2$. Thus $h\ge0$, and the vacuum
implies $h=0$. Applying the identity to any $a\in V_0$ shows
$L_{-1}a=0$. By translation covariance $Y(a,z)$ is constant,
say $Z_a$. It preserves every grade. Comparing the coefficient of
$z^N$ in $(z-w)^N[Z_a,Y(b,w)]=0$ proves $[Z_a,Y(b,w)]=0$.

In weak associativity applied to $a,b$ and an arbitrary vector $x$,
the outer field on the product side is the constant $Z_a$, and
$Y(a,z_0)b=Z_a b$ on the iterate side. Both expressions, before
multiplication by the common factor $(z_0+w)^l$, are independent
of $z_0$. Taking the coefficient of $z_0^l$ gives
\[
 Y(Z_a b,w)x=Z_a Y(b,w)x.
\]
In particular $Z_aZ_b=Z_{Z_a b}$ for $a,b\in V_0$.
The adjoint of $Z_a$ on each grade is $Z_{\Theta a}$ by
\eqref{adjmode}. The restriction of this algebra to $V_0$ is
faithful since $Z_a\Om=a$. It is a commutative unital algebra
of normal matrices closed under adjoints.

Simultaneous diagonalization decomposes $V_0$ into the distinct
joint eigenspaces. The corresponding projections belong to the
algebra. Indeed a linear combination of a basis can be chosen
to separate the finitely many joint eigenvalues by avoiding
finitely many proper hyperplanes, and polynomial interpolation
then gives each projection. For one such projection $e$, every
$eZ_a\Om$ is a multiple of $e\Om$. As these vectors span
$eV_0$, we have $\dim eV_0=1$.

Faithfulness transfers the projection, orthogonality and sum
relations to $V$. The adjoint identity on each grade makes the
projections contractive on $V$, so they extend to $\HH$.
Self-adjointness and $\Theta Z_a\Theta=Z_{\Theta a}$ imply
$\Theta e=e\Theta$. Centrality makes $eV$ an ideal, and
$Y(eb,w)=eY(b,w)$ supplies its vacuum $e\Om$ and conformal
vector $e\omega$. On this ideal the Virasoro modes are the
original restrictions. Rescaling the form by $\norm{e\Om}^{-2}$
makes the summand unitary of CFT type and hence simple~\cite{CKLW}.

Apply Theorem~\ref{thm} to each summand. There are finitely many,
so taking the largest exponents and constants gives an energy
bound for each state of $V$. The graph of a finite block sum
closes to the sum of the closed graphs, since one may approximate
in each of the finitely many summands at once. The graph
projections are therefore block diagonal, and their entries
commute for disjoint arcs by locality in every block. This gives
strong locality for the sum. The irreducibility assertion concerns
only a simple summand. In the rest of the paper $V$ is again simple.
\end{remark}

\section{Two separated inputs}\label{sepsection}
Our goal in this section is to bound insertion from two
disjoint closed discs in the Hilbert tensor norm. Either input
may meet the output boundary. We first construct an operator
for larger discs with common boundary arcs, following the
intertwining and rotation argument of Henriques and
Tener~[\href{https://arxiv.org/abs/2608.24437v1}{arXiv:2608.24437v1}].
The split property gives an initial intertwiner. Moving the
arcs and averaging rotations fixes its vacuum value. We then
identify the operator on the original fields by scalar
boundary values. The construction only uses the conformal
net after the proof of Theorem~\ref{thm}.

\subsection{Inclusions along shared boundary arcs}
For a smooth closed Jordan disc $B$, let $\HH(B)$ be a copy
of $\HH$ in a choice of uniformizing coordinate, with vacuum
$\Om_B$. Changes between uniformizations act by the unitaries
of Section~\ref{discs}. Write $\mathcal A_B(I)$ for the net
in this coordinate. We use cyclicity and separation of the vacuum for proper
interval algebras, as well as Haag duality
$\mathcal A_B(I)'=\mathcal A_B(I')$ \cite{CKLW}, where
$I'$ is the interior of the complement on the boundary.

\smallskip
\noindent\emph{The use of the split property.}
The irreducible net in Theorem~\ref{thm} is conformally
covariant on the circle. The split theorem of Morinelli,
Tanimoto and Weiner \cite{MTW} therefore applies. For open
arcs $I,J$ with disjoint closures choose a proper open arc
$I_+$ containing $\overline I$ and missing $\overline J$.
There is a type~I factor $N$ with
\[
 \mathcal A_B(I)\subset N\subset\mathcal A_B(I_+),\qquad \mathcal A_B(J)\subset N' .
\]
The last inclusion is locality. Under the tensor decomposition
$\HH(B)=K_1\otimes_2 K_2$ of the type~I factor, $N$ becomes
$\mathcal B(K_1)\otimes1$ and $N'$ becomes $1\otimes\mathcal B(K_2)$.
Thus the two algebras act as $\pi_I(x)\otimes1$ and
$1\otimes\pi_J(y)$, with faithful normal representations.
Indeed the respective representations are recovered by taking
a unit vector slice on the unused factor. Products now act as
$\pi_I(x)\otimes\pi_J(y)$. By the spatial tensor product
construction \cite{Tak}, multiplication extends to a normal isomorphism
\begin{equation}\label{splitmul}
 \mathcal A_B(I)\,\overline\otimes\,\mathcal A_B(J)\longrightarrow \mathcal A_B(I)\vee\mathcal A_B(J),\qquad x\otimes y\longmapsto xy .
\end{equation}
We will only use this when the closures are disjoint. We impose
no product condition on the vacuum state pulled back along
\eqref{splitmul}.

\smallskip
\noindent\emph{Identification on a common arc.}
For an orientation-preserving boundary diffeomorphism use the unitary of
Lemma~\ref{gal} along any interpolating path of angle lifts.
By \eqref{fieldcov} conjugation carries smeared fields to
finite sums of smeared fields with transported test functions,
initially on $\sm$. The closure on this
core of the transported sum equals the conjugated closed field
because the unitary and its inverse preserve $\sm$. For affiliation, consider a finite
sum $F$ on $\sm$ with all test supports compactly contained
in the image interval. The sum $F^\natural$ of the formal
adjoints there is contained in $F^*$, so $F$ is closable.
For a field $Y$ supported in the complementary interval,
choose a single cutoff as in Proposition~\ref{strong} for
the union of the supports in $F$. The estimates of
Proposition~\ref{boundary} add, giving a bounded extension
$T_\epsilon$ of $FA_\epsilon|_{\sm}$. For $\xi\in\HH$ we have
\[
 (A_\epsilon P_N\xi,FA_\epsilon P_N\xi)\longrightarrow(A_\epsilon\xi,T_\epsilon\xi).
\]
Thus $\overline F A_\epsilon=T_\epsilon$ on $\HH$. We have
$T_\epsilon^*|_{\sm}=A_\epsilon F^\natural$ and the
commutations with $Y$ and convergence to $F$ required in
Lemma~\ref{reggraph} follow term by term as in
Proposition~\ref{strong}. This puts $W^*(\overline F)$ in
$W^*(Y)'$ for every such $Y$. Haag duality proves affiliation.
Applying this also
to the inverse diffeomorphism proves equality of the interval
algebras under transport. Two paths with the same endpoint
implement the same transformation of all closed fields, so
their unitaries differ by a scalar by irreducibility.
If two diffeomorphisms agree just on an open arc, their
conjugations agree on its algebra by the same field formula.

Write $\mathcal A(I)=\mathcal A_V(I)$ on a parameter circle. Suppose $K,H$ positively
parametrize the boundaries of $E,B$ and agree on $I$.
Let $U_K:\HH\to\HH(E)$ and $U_H:\HH\to\HH(B)$ implement
these parameters in the respective uniformizations. The
identification along the common arc is
\begin{equation}\label{arcid}
 U_K x U_K^*\longmapsto U_H x U_H^*,\qquad x\in\mathcal A(I).
\end{equation}
To distinguish the physical arc from its two coordinates,
let $c_E:E\to\D$ and $c_B:B\to\D$ be the uniformizations.
The map $H\circ K^{-1}$ fixes the physical arc pointwise.
The circle map implemented by $U_HU_K^*$ is
\[
 c_B\circ H\circ K^{-1}\circ c_E^{-1}.
\]
On $c_E(K(I))$ this is the change from the $E$ coordinate to
the $B$ coordinate at the same boundary point. It need not be
the identity. Any other pair of parameters for the same physical
arc gives the same circle map there. By \eqref{fieldcov} the
conjugations agree on every generating field supported there,
including its graph projection. They therefore agree on the
arc algebra. The composition rule for the centered jets gives
compatibility with successive identifications and restriction
to subarcs.
For a smooth embedding of a closed arc with positive angular
derivative and total angular increment less than $2\pi$,
extend its derivative positively
over the gap. Use short endpoint collars with total integral
less than the length of the image gap, then a small positive
interpolation and an interior bump to adjust the integral.
Integration gives the required circle diffeomorphism.

\Needspace{8\baselineskip}
\begin{lemma}\label{inclusions}
If $E\subset B$ are smooth closed Jordan discs, transport of
interior configurations defines a bounded map
$A_{BE}:\HH(E)\to\HH(B)$ preserving the vacuum. These maps
compose and intertwine the identified algebras of common open
boundary arcs. Their norms are uniformly bounded for a fixed
pair moved by a smooth compact family of ambient diffeomorphisms.
\end{lemma}
\begin{proof}
We first produce a smooth nested sweep. In the strict case use
the round uniformization in Proposition~\ref{discaction}.
Identical discs require no sweep. In the remaining case map
$B$ to $\D$ with $0$ interior to $E$. Write $f:\D\to E$
for a uniformization fixing zero. On $S^1$ the quotient
$zf'(z)/f(z)$ has a continuous argument $a(z)$ which vanishes
at every contact. Indeed use the homotopy
\[
 \frac{f(z)-f(tz)}{(1-t)f(z)},\qquad 0\le t\le1 ,
\]
with the derivative value at one. It starts at one, is
nonzero throughout and is smooth including the last endpoint.
At a contact the real part is positive for $t<1$ since
$|f(tz)|<1=|f(z)|$, and the endpoint is positive by tangency
and orientation. This proves the assertion about the argument
with a single continuous choice at all contacts.

In a narrow tubular neighborhood of $\partial E$ extend $a$
constantly along its normals and multiply by a smooth cutoff
equal to one on the curve and zero outside that neighborhood.
Call the resulting angle $\alpha(w)$. Use the real plane vector
field $X(w)=w e^{i\alpha(w)}$ on the region between the curves.
On $\partial E$ it is a positive multiple of the outward normal.
The collar can be chosen so narrow that on $\partial B$ the
angle has absolute value less than $\pi/3$, by compactness and
its vanishing at contacts. Thus the field points strictly
outwards there too. It has no zero in the closed region.
A periodic orbit in its interior is impossible. Indeed the
common point of the two curves joins $E$ to the exterior of
$B$ without crossing the orbit. Its bounded Jordan interior
therefore avoids $E$ and lies in $B$, where the field would
give a nonvanishing extension of the orbit tangent of winding
number one in absolute value. An orbit trapped in the closed region
in either time direction would have a nonempty compact invariant
limit set. Transversality excludes both boundaries from that
set. The planar Poincar\'e--Bendixson theorem \cite{Perko}
would then give a periodic orbit.

Write $\Phi_s$ for the flow and $e(x)$ for a positive
parametrization of $\partial E$. Every maximal orbit segment
in the region starts on $\partial E$ and ends on $\partial B$.
Indeed each crossing of either curve is outward, so reentry
is impossible. At a contact the segment consists of one point. No
finiteness assumption on the contact set is needed.
The exit time $\tau(x)$ is smooth by transversality and the
implicit function theorem, also at a contact. There the
derivative of an outward defining function of $\partial B$
along $X$ is positive, so the nearby root is nonnegative and
is the first exit. Set $H_t(x)=\Phi_{t\tau(x)}(e(x))$. The
derivative of the time argument contributes a multiple of
$X(H_t)$, and the flow carries $X$ into itself. Hence
\[
 \det(\partial_xH_t,X(H_t))=\det(D\Phi_{t\tau(x)}(e(x)))\,\det(e'(x),X(e(x)))<0 .
\]
The curves are immersed and distinct starting points have
disjoint segments. They bound nested discs, obtained by adjoining
to $E$ the initial segments up to time $t\tau(x)$.
The velocity $\dot H_t=\tau(x)X(H_t)$ has nonnegative outward
component and vanishes at every contact. This construction is related
to the transverse foliations in [\href{https://arxiv.org/abs/2410.05929v1}{arXiv:2410.05929v1}].

Apply the interior part of Proposition~\ref{discaction} to
this sweep, with a fixed interior pole and normalized Riemann
maps $\phi_t$. That proof used only smoothness of the curves
and nonnegative outward speed. It gives bounded transport with
velocity $p_t=-\dot\phi_t/\partial_x\phi_t$, agreeing on every
configuration. It therefore preserves the vacuum and composes
by density. For an ambient deformation push the sweep forward
with the discs. Take the image of a fixed point of $\Int E$ as
pole throughout each deformed sweep. Translating this pole
to zero reduces the parameter dependence to the moving-domain
argument in Proposition~\ref{discaction}. On the compact
parameter set the derivatives of the Riemann maps are uniformly
bounded and $|\partial_x\phi_t|$ is bounded away from zero
by continuity and nonvanishing. Thus \eqref{qei} gives the
asserted uniform norm bound.

To see the action on arcs, let $H_t$ be any smooth positive
parametrization of the sweeping curves. Write
$H_t(x)=\phi_t(e^{i\gamma_t(x)})$ and $v_t=\dot\gamma_t\circ\gamma_t^{-1}$.
Choose the implementing unitaries $U_t$ by joining the identity
to $\gamma_0$ first and then solving $\dot U_t=D(v_t)U_t$.
Write $A_t$ for the inclusion from the initial disc to the
disc at time $t$ in uniformizing coordinates. It agrees
with the evolution of $D(p_t)$ on configurations and hence
by boundedness on $\HH$. Thus $\dot A_t=D(p_t)A_t$ on $\sm$.
Put $R_t=U_t^*A_tU_0$ and
\begin{equation}\label{framevel}
 b_t=\frac{p_t\circ\gamma_t-\dot\gamma_t}{\gamma_t'}=-\frac{\dot H_t}{\partial_x H_t}.
\end{equation}
The last equality is the chain rule and $\Im b_t\ge0$.
Since $(\gamma_t'b_t)\circ\gamma_t^{-1}=p_t-v_t$,
smearing \eqref{angstress} gives on $\sm$
\[
 U_tD(b_t)U_t^*=D(p_t-v_t)+i\int_{S^1} b_t E_{\gamma_t}\,\dif\sigma\,1 .
\]
Differentiating $R_t$ thus gives $\dot R_t=(D(b_t)+\mu_t)R_t$
with $\mu_t=-i\int_{S^1} b_t E_{\gamma_t}\,\dif\sigma$.
These differentiations are valid on every level for smooth
data by Lemma~\ref{gal}, using one higher level before each
generator. Let $W_b(t,s)$ denote the evolution of $D(b_t)$.
Since $R_0=1$, uniqueness after removal of the scalar gives
\begin{equation}\label{paramtransport}
 U_t^*A_tU_0=\lambda(t)W_b(t,0),\qquad \lambda(t)=\exp\Big(\int_0^t\mu_s\,\dif s\Big)\ne0 .
\end{equation}
The velocity can be complex, so we retain the modulus of
this scalar.

If $H_t(x)=H_0(x)$ on an open interval $I$ for all $t$, then
$b_t$ vanishes there. For any closed field $X$ smeared with
a test supported in $I$, the commutator with $D(b_t)$ vanishes
on $\sm$ by Section~\ref{sec:direct}. Hence on $\sm$
\[
 \frac{\dif}{\dif t}\big(W_b(1,t)XW_b(t,0)\big)=W_b(1,t)[X,D(b_t)]W_b(t,0)=0 .
\]
As in Proposition~\ref{strong}, differentiate the inner
evolution on a level compensating for the finite loss of $X$,
and the outer one on the fixed smooth vector $XW_b(t,0)\xi$.
Continuity at the endpoints gives commutation on the core.
Put $\widetilde b_t=-\overline{b_{1-t}}$. This velocity also
has nonnegative imaginary part and vanishes on $I$.
For smooth $x,y$ the derivative of
$\langle W_{\widetilde b}(1-t,0)y,W_b(t,0)x\rangle$ is zero
because $D(b)^*|_{\sm}=-D(\bar b)$. The two endpoint values
give $W_b(1,0)^*=W_{\widetilde b}(1,0)$. Thus both $W_b(1,0)$
and its adjoint preserve the core and commute with $X$ there.
By graph closure as in Lemma~\ref{reggraph} they preserve
$\opdom X$ and commute with $X$ on that domain. Lemma~\ref{graphs}
and generation of the interval algebra now give
\begin{equation}\label{stationaryarc}
 W_b(1,0)\in\mathcal A(I)' .
\end{equation}
Choose the flow parameters on any shared arc, so it is
stationary. By \eqref{paramtransport} and \eqref{stationaryarc},
$U_1^*A_1U_0$ commutes with $\mathcal A(I)$. Equivalently,
$A_1 U_0 x U_0^*=U_1 x U_1^* A_1$ for $x\in\mathcal A(I)$,
as required by \eqref{arcid}.
\end{proof}

\Needspace{15\baselineskip}
\begin{lemma}[Changing one common boundary arc]\label{patch}
Suppose $B_1,B_2\subset B$ are disjoint, each sharing a
closed nondegenerate boundary arc $J_i$ with $B$. All three discs are smooth closed Jordan discs. In interval
algebras we take interiors relative to the boundary. Let $L$ be a
nondegenerate closed subarc of $\Int J_1$. Adjoin to both $B$ and $B_1$ a closed
Jordan region $P$ with $P\cap B=P\cap B_1=L$. Assume that
$\partial P$ consists of $L$ and a replacement arc $L'$ meeting
$L$ only at their endpoints, and that $B'=B\cup P$ and
$B_1'=B_1\cup P$ are smooth discs. Let $J_1'$ be obtained
from $J_1$ by replacing $L$ by $L'$. Set $B_2'=B_2$ and
$J_2'=J_2$. If a bounded map $T:\HH(B_1)\otimes_2\HH(B_2)\to\HH(B)$
intertwines both common arc algebras, there is an intertwiner
$T'$ for the new arcs with
\begin{equation}\label{patchid}
 T'(\Om_{B_1'}\otimes\Om_{B_2})=A_{B'B}T(\Om_{B_1}\otimes\Om_{B_2}),\qquad \norm{T'}\le\norm{A_{B'B}}\norm T .
\end{equation}
\end{lemma}
\begin{proof}
Take the flow parametrization of Lemma~\ref{inclusions}
from $B_1$ to $B_1'$, denoted by $H_{\mathrm i,t}$. Let $I$ be
the preimage of $\Int J_1$ under $H_{\mathrm i,0}$. Extend
its restriction to $\overline I$ to a positive parametrization
$H_{\mathrm o,0}$ of $\partial B$ by the arc extension above.
The orientations coincide on $J_1$ since both interiors lie on
the same side. In the same ambient coordinate set
\[
 H_{\mathrm o,t}|_{\overline I}=H_{\mathrm i,t}|_{\overline I},\qquad H_{\mathrm o,t}|_{I'}=H_{\mathrm o,0}|_{I'}.
\]
On either side of each endpoint the prescribed curves are
stationary, since $L\subset\Int J_1$. Thus the new parametrization
is smooth there. The moving part stays in $P$ and is disjoint
from the fixed complementary arc. Adjoining to $B$ the same
initial flow segments as for $B_1$ gives a nested sweep to $B'$
with nonnegative outward speed.

Use indices $\mathrm i,\mathrm o$ for the inner and outer sweeps.
Write $A_{\mathrm i}=A_{B_1'B_1}$, $A_{\mathrm o}=A_{B'B}$, and let
$U_{d,k}$ implement the boundary parameters of sweep $d$ at
$k=0,1$. The two parametrizations coincide on $I$ at every
time and are separately stationary on $I'$. In \eqref{framevel} the ratio $-\dot H_t/\partial_xH_t$
is unchanged by a fixed conformal coordinate change, since its
derivative cancels. On $I$ the ratios coincide, on $I'$ both are
zero, and continuity covers the endpoints. Thus the two
evolutions use the same $b_t$ on the entire parameter circle. Equations \eqref{paramtransport} and \eqref{stationaryarc}
on the complementary interval, followed by Haag duality, give
\begin{equation}\label{commonsweep}
 U_{d,1}^*A_dU_{d,0}=\lambda_d W,\qquad W=W_b(1,0)\in\mathcal A(I')'=\mathcal A(I).
\end{equation}
Here $\lambda_d$ is the nonzero scalar at time one for sweep $d$.
Only $W$ is common to the two formulas. In particular the
two scalar moduli have not been identified.

To compare the intertwiners put
$C=U_{\mathrm o,0}^*T(U_{\mathrm i,0}\otimes1)$.
In the common parameters, \eqref{arcid} says exactly that
\[
 C(x\otimes1)=xC,\qquad C(1\otimes y)=\rho_2(y)C
\]
for $x\in\mathcal A(I)$ and $y\in\mathcal A_{B_2}(\Int J_2)$.
Here $\rho_2$ identifies the second algebra with its image
on the output parameter circle. This map is unchanged at
time one since the output parameters are fixed on $J_2$.
Hence both equations also describe the new arcs in their
endpoint parameters. It follows that
\[
 T'=\frac{\lambda_{\mathrm o}}{\lambda_{\mathrm i}}\,U_{\mathrm o,1}C(U_{\mathrm i,1}^*\otimes1)
\]
intertwines both new algebras. Rephasing $U_{d,k}$ by $\alpha_{d,k}$
multiplies the coefficient in \eqref{commonsweep} by
$\overline{\alpha_{d,1}}\alpha_{d,0}$, canceling the phases
in the expression for $T'$.
Taking $x=W$ yields
\[
 T'(A_{\mathrm i}\otimes1)=\lambda_{\mathrm o}U_{\mathrm o,1}C(WU_{\mathrm i,0}^*\otimes1)=\lambda_{\mathrm o}U_{\mathrm o,1}WU_{\mathrm o,0}^*T=A_{\mathrm o}T .
\]
The inclusion $A_{\mathrm i}$ sends $\Om_{B_1}$ to $\Om_{B_1'}$.
This proves the vacuum identity and implies $\norm{A_{\mathrm i}}\ge1$.
In particular $W\ne0$. Taking norms in \eqref{commonsweep} gives
\[
 \norm{T'}=\left|\frac{\lambda_{\mathrm o}}{\lambda_{\mathrm i}}\right|\norm T=\frac{\norm{A_{\mathrm o}}}{\norm{A_{\mathrm i}}}\norm T\le\norm{A_{\mathrm o}}\norm T .
\]
No vacuum invariance of the parametrizing unitaries is needed.
\end{proof}

\subsection{A vacuum-preserving intertwiner}
Consider two disjoint smooth closed discs $D_1,D_2$ in a
smooth output disc $D$. We require that their intersections
with $\partial D$ be contained in the interiors of two
disjoint closed arcs, respectively. For each
strictly interior input assume a simple smooth path to the
assigned arc is available, disjoint from the other input and
the other assigned arc. Take these paths disjoint, with
interiors outside both inputs and inside $D$. We may uniformize $D$ as $\D$.

\Needspace{11\baselineskip}
\begin{lemma}\label{arms}
There exist disjoint smooth discs $E_i$ containing $D_i$
and meeting the outer circle in nondegenerate arcs $K_i$.
After an automorphism of the output disc one can choose
a small round disc $B$ about zero and disjoint caps $B_i$
in $B$ with disjoint common arcs $J_i$ on $\partial B$
as follows. Enlarge $B$ and the two caps successively as
in Lemma~\ref{patch}, obtaining discs $B',B_i'$ inside $D$
such that $E_i\subset B_i'$ and $K_i$ is a common boundary
arc of $E_i,B_i',B',D$. The same construction works for
all rotations of the small configuration, with uniformly
bounded inclusion maps.
\end{lemma}
\begin{proof}
To separate the inputs, let $C_i$ be the union of $D_i$,
its assigned closed boundary arc and, for a strictly interior
disc, the joining path. Each $C_i$ is compact and connected,
and the two sets are disjoint. Choose a smooth
function equal to zero and one on neighborhoods of the two
sets, respectively, with a single monotone transition along
each of the two remaining outer gaps. Such data extend by
a collar and a partition of unity, taking the function
constant near the ends of the gaps and strictly increasing or
decreasing wherever the boundary value is in $(0,1)$. By
Sard's theorem choose a value in $(0,1)$ regular for both
the function in the interior and its boundary restriction.
The level set is a compact one-dimensional manifold with exactly two
boundary points, one in each gap. Its unique interval component
is a crosscut. Any circle components can be discarded. The crosscut separates
the two boundary intervals by the Jordan curve theorem.
Each connected set lies wholly on its respective side since
it misses the crosscut.
A narrow strip about the arc misses the inputs. Two nearby
disjoint crosscuts in the strip give the two outer caps
$E_i$ and leave an open middle region. At each endpoint make
the cap boundary run into the outer circle with infinite
order contact. In collar coordinates $(x,y)$, $y\ge0$ inward,
one can use a graph zero on one side and $a e^{-1/x}$ for
$x>0$ on the other side, reflected if necessary, and smoothly
join to the transverse part inside the strip. These changes
are made in disjoint neighborhoods away from the inputs.
The resulting common arcs $K_i$ are separated. In particular
the crosscuts have been modified only in the middle strip
and neither cap has lost any point of its input.

To describe the enlargements, join the two inward-facing
edges of $E_i$ by a smooth simple arc in the open middle
region, transverse to the two edges at its endpoints.
Such an arc is obtained by joining two short inward segments
in the strip, removing loops and smoothing the corners.
Move an interior point of the arc to zero by an output
automorphism. Straighten it on a small neighborhood of the center,
and take $B$ a sufficiently small concentric disc. Two
disjoint thin tubes around the remaining portions now connect
opposite arcs of $\partial B$ to the respective caps. Inside
$B$ choose $B_i$ to be small caps facing the tubes, with
boundary on $\partial B$ along arcs $J_i$ strictly wider
than the tube mouths. For example, in
coordinates $(x,y)$ with $y$ inward from the small circle,
take the shared segment $[-a,a]\times\{0\}$. From its right
end continue to increasing $x$ with $y$ positive and flat
at $x=a$, turn in $y>0$ to a parallel return segment, and
use its mirror at the left end. The turns can be smoothed
away from $y=0$ by convolving the unit-speed right angles
locally with a small even nonnegative mollifier. The velocity
is a convex combination of two perpendicular unit vectors,
so projection onto their sum is strictly increasing through
each turn. Evenness leaves the straight parts unchanged
outside the smoothing neighborhoods. Taking $a$ and the
depth sufficiently small keeps the caps disjoint. The arc
shared by the two discs is precisely the given segment.

Replace a middle portion of each $J_i$ by a path along
one side of the tube, around $E_i$ and back along the other
side. At the far end use the boundary of $E_i$ except for
a short segment on its inner edge where the tube enters.
At each of the four junctions per tube, round the inward
corner on the exterior of the union, leaving $K_i$ unchanged.
In disjoint small coordinate rectangles join the crossing
graphs by replacing their maximum
by $(f+g+\varrho(f-g))/2$, where $\varrho$ is a smooth convex
majorant of absolute value equal to it outside a small
interval (convolve with an even mollifier). Use a minimum
for the opposite orientation. The boundary is unchanged
near the ends of $J_i$. The added lobes are disjoint, lie in
$D$, and each contains the required $E_i$. The $i$th lobe
meets $B$ precisely in the closed subarc of $J_i$ between
the two points where the replacement arc leaves the circle.
This segment lies in $\Int J_i$. On the new boundary the
whole of $K_i$ lies in $\Int J_i'$ since the far junctions
are on the inward edge away from $K_i$.

Finally take $\max_{z\in B}|z|<r_0<r_1<\min_{z\in E_1\cup E_2}|z|$,
possible by the choice of the small disc. Choose a smooth radial
cutoff $\rho$ equal to one up to $r_0$ and zero from $r_1$ on.
Apply $z\mapsto e^{it\rho(|z|)}z$ to the entire construction
for $0\le t\le2\pi$. It is a diffeomorphism with inverse
given by $-t$, rotates all three small discs, and fixes the
target caps. All inclusions in the construction now vary by
a compact smooth family. Lemma~\ref{inclusions} gives the
uniform bounds.
\end{proof}

\Needspace{10\baselineskip}
\begin{lemma}\label{vacint}
For the caps $E_i$ there is a unique bounded operator
$S:\HH(E_1)\otimes_2\HH(E_2)\to\HH(D)$ intertwining
the two common arc algebras on $K_i$ and carrying the product
vacuum to $\Om_D$.
\end{lemma}
\begin{proof}
On the small configuration choose a bounded intertwiner
$T$ for the two arc algebras such that
\[
 \xi=A_{DB}T(\Om_{B_1}\otimes\Om_{B_2}),\qquad \langle\Om_D,\xi\rangle=1 .
\]
Write $M_i=\mathcal A_{B_i}(\Int J_i)$ and
$M=M_1\,\overline\otimes\, M_2$. Its defining representation
$\pi_{\rm in}$ on $\HH(B_1)\otimes_2\HH(B_2)$ is faithful and
normal. Let $\theta_i$ identify $M_i$ with the algebra of the
same physical arc on $B$ by \eqref{arcid}. Since the two closed
arcs on $\partial B$ are disjoint, \eqref{splitmul} gives a
normal representation on $\HH(B)$ determined by
\[
 \pi_{\rm out}(x_1\otimes x_2)=\theta_1(x_1)\theta_2(x_2).
\]
Use the same element of $M$ in both summands and put
\[
 N=\{\pi_{\rm in}(x)\oplus\pi_{\rm out}(x):x\in M\},\qquad \zeta_B=\Om_{B_1}\otimes\Om_{B_2},\qquad \eta=(\zeta_B,0).
\]
The diagonal image $N$ is a von Neumann algebra. Indeed the
representation is normal and faithful, so the unit ball of $N$
is the ultraweakly compact image of the unit ball of $M$.
By Kaplansky density \cite{Tak} every contraction in $N''$ is a strong
limit of contractions in $N$. On this bounded set strong
convergence implies ultraweak convergence, hence $N=N''$.

Each vacuum is separating for $M_i$ and hence cyclic for
$M_i'$. The vectors $(x_1'\otimes x_2')\zeta_B$, $x_i'\in M_i'$,
therefore span a dense subspace. An element of $\pi_{\rm in}(M)$
annihilating $\zeta_B$ annihilates this entire subspace. If
$\pi_{\rm in}(x)\zeta_B=0$, faithfulness now gives $x=0$,
so the second entry $\pi_{\rm out}(x)$ vanishes too. Thus
$\eta$ is separating for $N$.

The space $\overline{N'\eta}$ reduces $N'$, so its projection
belongs to $N$. The complementary projection annihilates
$\eta$ and must vanish. For $Z\in N'$ its input-to-output
block $T_Z$ satisfies $T_Z\pi_{\rm in}(x)=\pi_{\rm out}(x)T_Z$.
Projecting the dense space $N'\eta$ onto the output summand
shows that the vectors $T_Z\zeta_B$ are dense in $\HH(B)$.
The continuous functional $y\mapsto\langle\Om_D,A_{DB}y\rangle$
takes value one at $\Om_B$. Choose a block with nonzero value
and rescale to obtain $T$. This normalizes only one matrix
coefficient. The other components of $\xi$ are removed below.

For $Q=B,B_1,B_2,D$ write $R_t^Q$ for the unitary from
$\HH(Q)$ to $\HH(e^{it}Q)$ induced by the conformal rotation.
It preserves the vacuum, and $A_{DB}R_t^B=e^{it\LL}A_{DB}$
by equality on configurations. The radial twist of
Lemma~\ref{arms} is used only to move the geometric construction
with uniform bounds. On the rotated small discs use
\[
 T_t=R_t^B T\big((R_t^{B_1})^*\otimes(R_t^{B_2})^*\big).
\]
By \eqref{arcid} this intertwines the rotated arcs.
Apply Lemma~\ref{patch} first to one input and then, after
exchanging factors, to the other. Restoring their order gives
an intertwiner $T'_t$ on the enlarged
discs $B'_{1,t},B'_{2,t}$ with target $B'_t$. Set
\[
 S_t=A_{D B'_t}T'_t(A_{B'_{1,t}E_1}\otimes A_{B'_{2,t}E_2}),\qquad \zeta=\Om_{E_1}\otimes\Om_{E_2}.
\]
The inclusions intertwine on the fixed arcs $K_i$ by
Lemma~\ref{inclusions}. Restriction of the enlarged arc
identifications to these arcs gives the same two actions
for every $t$. Applying \eqref{patchid} twice and composing
the vacuum-preserving inclusions gives
\[
 S_t\zeta=A_{DB}R_t^B T(\Om_{B_1}\otimes\Om_{B_2})=e^{it\LL}\xi .
\]
For the norm bound let $B_t^{(1)}$ be the output after
the first enlargement. By \eqref{patchid} at the two steps,
\[
 \norm{T'_t}\le\norm{A_{B'_t B_t^{(1)}}}\,\norm{A_{B_t^{(1)} B}}\,\norm{T}.
\]
The two inclusions here and the three in the formula for $S_t$
are images of fixed inclusions under the compact family of
twists in Lemma~\ref{arms}. Thus $\norm{S_t}\le C$ for all $t$.
The twist itself is never used as a conformal map.

For each integer $n>0$ let $S^{(n)}=n^{-1}\sum_{j=0}^{n-1}S_{2\pi j/n}$.
The mean of $e^{2\pi ijh/n}$ is one if $n$ divides $h$ and
zero otherwise. Since $V_0=\C\Om_D$ and
$\langle\Om_D,\xi\rangle=1$, it follows that
\[
 \norm{S^{(n)}\zeta-\Om_D}^2=\sum_{q\ge1}\norm{\Pi_{qn}\xi}^2\le\sum_{h\ge n}\norm{\Pi_h\xi}^2\longrightarrow0 .
\]
Let $x_i\in\mathcal A_{E_i}(\Int K_i)$ and write $\rho_i(x_i)$
for their images on $D$. Intertwining gives norm convergence
\[
 S^{(n)}(x_1\otimes x_2)\zeta=\rho_1(x_1)\rho_2(x_2)S^{(n)}\zeta\longrightarrow\rho_1(x_1)\rho_2(x_2)\Om_D .
\]
The vectors $(x_1\otimes x_2)\zeta$ span a dense subspace by
cyclicity in each factor. For any vector $v$ and any $v_0$
in this span,
\[
 \norm{(S^{(n)}-S^{(m)})v}\le 2C\norm{v-v_0}+\norm{(S^{(n)}-S^{(m)})v_0}.
\]
Approximating first and then taking $m,n$ large proves strong
convergence on the whole tensor product. The limit $S$ has
norm at most $C$, intertwines both actions and sends $\zeta$
to $\Om_D$. These conditions determine it on the dense span,
hence uniquely. Only finite averages were used, so there is
no measurability requirement on the choice of $S_t$.
\end{proof}

\Needspace{12\baselineskip}
\subsection{Identification of the operation}
\begin{proposition}[Separated discs]\label{sep}
Let $D_1,D_2\subset D$ be disjoint smooth closed discs
satisfying the arc and path conditions of Lemma~\ref{arms}.
In uniformizing coordinates let $g_i:\D\to\D$ be the
conformal embeddings of the inputs into the output disc.
The map on the algebraic tensor product $V\otimes V$ given by
\[
 a\otimes b\longmapsto |[g_1,a]\,[g_2,b]\rangle
\]
extends to a bounded operator $\HH\otimes_2\HH\to\HH$.
\end{proposition}
\begin{proof}
Use the output coordinate of Lemma~\ref{arms}, composing
both $g_i$ with the same automorphism if necessary. The inverse
change on configurations is unitary by Section~\ref{discs}.
Let $f_i:\D\to E_i$ be the cap uniformizations, and use them
to write the operator of Lemma~\ref{vacint} as
$S:\HH\otimes_2\HH\to\HH$. We first identify $S$ on two
insertions at arbitrary interior points of the caps.

\smallskip
\noindent\emph{Two scalar functions.}
Put $\tau_z(\zeta)=z+\zeta$ and define
\[
 p_a(z)=|(z^{\LL}a)(z)\rangle=\sum_{j\ge0}z^j a_{-j}\Om,\qquad |z|<1 .
\]
The series follows from creation and the shifted mode convention.
At zero $z^{\LL}$ denotes projection onto $V_0$. By linearity
take $a\in V_d$, $b\in V_e$ and $\eta\in V_q$. Compare
\begin{samepage}
\[
 F(z,w)=\langle\eta,S(p_a(z)\otimes p_b(w))\rangle
\]
with
\[
 G(z,w)=\langle\eta,|[f_1\circ\tau_z,z^{\LL}a]\,[f_2\circ\tau_w,w^{\LL}b]\rangle\rangle .
\]
\end{samepage}
By \eqref{modes} the two vector series for $F$ converge
absolutely on compact subsets of the open disc and its Taylor
coefficients satisfy
\[
 |F_{jk}|\le C_{a,b}\norm{\eta}\norm S(1+j)^d(1+k)^e .
\]

For $u\in V_s$, $v\in V_t$ let $C_{u,v}(x,y)$ be the rational
continuation of $\langle\eta,Y(u,x)Y(v,y)\Om\rangle$.
Translation covariance and creation rewrite the product on
the vacuum as $e^{yL_{-1}}Y(u,x-y)v$, expanded for $|y|<|x|$.
Moving $L_{-1}$ to the test vector leaves only powers
$\ell\le q$. The grade equation $t-n=q-\ell$ then gives
\begin{equation}\label{vacpole}
 C_{u,v}(x,y)=\sum_{\ell=0}^q\frac{y^\ell}{\ell!}(x-y)^{q-s-t-\ell}\langle L_1^\ell\eta,u_{t+\ell-q}v\rangle .
\end{equation}
Thus the only possible finite pole is on the diagonal. In
translation charts $G$ is a finite linear combination of
these functions at $x=f_1(z),y=f_2(w)$. Its coefficients
depend holomorphically on $z,w$ and finitely many jets of the
maps, with smooth extensions to the closed bidisc since
$f_i'$ never vanishes there. The two closed caps are disjoint.
Hence $G$ is holomorphic in the open bidisc and smooth up
to its boundary, including the axes.

Write $F-G=\sum_{j,k\ge0}d_{jk}z^jw^k$. The coefficients of
$G$ are bounded by its supremum, so $d_{jk}$ has polynomial
growth in both indices. The boundary distribution of $F-G$
paired linearly with a product $h_1\otimes h_2$ is
\begin{equation}\label{testtrace}
 \sum_{j,k\ge0}d_{jk}\widehat h_1(-j)\widehat h_2(-k).
\end{equation}
For smooth tests rapid Fourier decay gives absolute convergence
and justifies the radial limit by domination. For a general smooth test the joint Fourier coefficients
are $O_N((1+j+k)^{-N})$ for every $N$, by integration by parts.
The same argument defines a distribution on the torus.
Only its values on the indicated product tests will be needed.

\smallskip
\noindent\emph{Intertwining the closed fields.}
Set $I_i=f_i^{-1}(\Int K_i)$, taking interiors along the
boundary. Let $h_i\in C_c^\infty(I_i)$ and put $a_1=a$, $a_2=b$,
$X_i=X(a_i,h_i)$. Extend $f_i|_{I_i}$ to a positive circle
diffeomorphism with implementer $U_i$ as in \eqref{arcid}
and set $\widetilde X_i=U_iX_iU_i^*$. The part of
\eqref{testtrace} from $F$ is
$\langle\eta,S(X_1\Om\otimes X_2\Om)\rangle$ by \eqref{smear}.
To evaluate it, let $\iota_i$ insert a bounded operator in tensor
factor $i$ and let $\iota_i^{(2)}$ act entrywise on two by two
matrices. The entries of $\gproj{X_i}$ belong to $\mathcal A(I_i)$.
Their conjugates by $U_i$ are the entries of $\gproj{\widetilde X_i}$
because $U_i\oplus U_i$ carries one graph onto the other.
Thus the two intertwining relations of $S$ give
\begin{equation}\label{entrygraph}
 (S\oplus S)\iota_i^{(2)}(\gproj{X_i})=\gproj{\widetilde X_i}(S\oplus S).
\end{equation}
For $\xi\in\opdom X_1$ and $v\in\HH$ the input projection
for $i=1$ fixes $(\xi\otimes v,X_1\xi\otimes v)$. Its image
under $S\oplus S$ therefore belongs to the output graph.
For $i=2$ the corresponding pair is
$(v\otimes\xi,v\otimes X_2\xi)$ with $\xi\in\opdom X_2$.
Apply \eqref{entrygraph} first for $i=2$ to $\Om\otimes\Om$, then for $i=1$
to $\Om\otimes X_2\Om$. As $S(\Om\otimes\Om)=\Om$, this gives
\[
 S(\Om\otimes X_2\Om)=\widetilde X_2\Om,\qquad S(X_1\Om\otimes X_2\Om)=\widetilde X_1\widetilde X_2\Om .
\]
The first vector on the right belongs to $\opdom\widetilde X_1$
by the second graph application. This uses no domain invariance
of $S$. Both transported fields preserve $\sm$ by \eqref{fieldcov}.

\smallskip
\noindent\emph{The boundary value of the geometric correlation.}
On $I_i$ write $z=e^{ix}$ and $f_i(z)=e^{i\gamma_i(x)}$.
The map $f_i$ extends holomorphically across that open arc by
reflection. In $G$ the factor $z^{\LL}$ in the corresponding label amounts
to using the parameter $\zeta\mapsto f_i(z(1+\zeta))$.
Substitution of $\zeta=e^{i\theta}-1$ gives the centered jet
\[
 \frac{f_i(z(1+\zeta))}{f_i(z)}-1=k_{\gamma_i,x}(\zeta) .
\]
Thus the translation label on the output circle is
$f_i(z)^{\LL}(k_{\gamma_i,x})_*a_i$.
Expand the centered label in a fixed homogeneous basis and
change the angle in each test integral. In angular notation put
\begin{equation}\label{transporttest}
 (k_{\gamma_i,x})_*a_i=\sum_j c_{ij}(x)u_{ij},\qquad H_{ij}(\gamma_i(x))=\frac{h_i(x)c_{ij}(x)}{\gamma_i'(x)} .
\end{equation}
Only finitely many terms occur. The tests $H_{ij}$ extend smoothly
by zero since the supports of the $h_i$ are compact in $I_i$.
By \eqref{fieldcov}, $\widetilde X_i=\sum_j X(u_{ij},H_{ij})$
on $\sm$. The same change of variables in the boundary integral
of $G$ leaves a finite sum of integrals of
$x^s y^t C_{u,v}(x,y)$ in the output angles with tests $H,K$,
where $u\in V_s,v\in V_t$ are the corresponding basis states.

\Needspace{15\baselineskip}
\noindent\emph{The ordered radial limit.}
We have already evaluated the boundary integrand of $G$
in output coordinates. To integrate that smooth function on
the product of the two supports, we can choose a new approach
to the output circles. This step does not require the $f_i$
to send radial paths to radial paths. Keep $H,K$ fixed and
put $x=re^{i\theta}$, $y=r^2e^{i\phi}$, $0<r<1$. Formula \eqref{vacpole} gives uniform convergence of
these rational functions to their circle values on the separated
test supports as $r\uparrow1$. In the ordered expansion the
second mode is $-\ell$ with $\ell\ge0$ on the vacuum. To reach
grade $q$ the first must be $\ell-q$. The multiplier is
$r^{-(\ell-q)}r^{2\ell}=r^{q+\ell}\le1$. The integrated series is
\begin{equation}\label{orderedlimit}
 \sum_{\ell\ge0}r^{q+\ell}\widehat H(\ell-q)\widehat K(-\ell)\langle\eta,u_{\ell-q}v_{-\ell}\Om\rangle .
\end{equation}
For fixed $r$ the geometric decay and the two-mode bound of
Section~\ref{sec:direct} justify integration term by term.
More explicitly, $v_{-\ell}\Om$ has grade $\ell$, so
two applications of \eqref{modes} give
\[
 |\langle\eta,u_{\ell-q}v_{-\ell}\Om\rangle|\le C_{u,v}\norm\eta(1+|\ell-q|)^s(1+\ell)^{s+t}.
\]
Here $s,t$ are the weights of $u,v$. With $q$ fixed the right
side has polynomial growth in $\ell$, so rapid Fourier decay
gives a summable majorant independent of $r$. Letting $r\uparrow1$ in \eqref{orderedlimit}
gives $\langle\eta,X(u,H)X(v,K)\Om\rangle$, by the absolutely
convergent smeared expansion on $\sm$. Summation over the
finite bases gives $\langle\eta,\widetilde X_1\widetilde X_2\Om\rangle$.
This proves that \eqref{testtrace} vanishes for all the stated
product tests.

\Needspace{16\baselineskip}
\smallskip
\noindent\emph{Uniqueness and the original inputs.}
A holomorphic function in the disc with polynomially bounded
Taylor coefficients is zero if its boundary distribution $T$
vanishes on a nonempty open arc $I$. Indeed the geometric
series recovers the function by pairing $T$ with
$(1-ze^{-ix})^{-1}$. For a closed subarc of positive length
inside $I$, multiply the kernel by a smooth cutoff zero near
the subarc and one near the complement of $I$. The difference
is supported compactly in $I$, so the pairing is unchanged.
The modified kernel extends holomorphically across the subarc
as a smooth-test-valued function since its denominator stays
away from zero on the cutoff support. There the continuation
has locally uniform radial limits representing the zero
distribution, hence vanishes pointwise. The identity theorem
gives the claim.

Fix $h_2\in C_c^\infty(I_2)$. The coefficients
$D_j(h_2)=\sum_{k\ge0}d_{jk}\widehat h_2(-k)$ have polynomial growth
in $j$ by rapid decay. By \eqref{testtrace} the boundary
distribution of $\sum_{j\ge0}D_j(h_2)z^j$ vanishes on $I_1$.
Thus $D_j(h_2)=0$ for every $j$ and for every such $h_2$. For each fixed
$j$ this says that the boundary distribution of
$\sum_{k\ge0}d_{jk}w^k$ vanishes on $I_2$. A second application
of uniqueness gives $d_{jk}=0$ for all $j,k$, so $F=G$.

For $zw\ne0$ replace $a,b$ by $z^{-\LL}a,w^{-\LL}b$.
After cancellation the labels are fixed and both sides extend
continuously to the axes by Lemma~\ref{vectors}. Since the
finite-energy test vectors are dense, we have the vector identity
\[
 S(|a(z)\rangle\otimes|b(w)\rangle)=|[f_1\circ\tau_z,a]\,[f_2\circ\tau_w,b]\rangle
\]
throughout the open bidisc. Finally let $\ell_i=f_i^{-1}\circ g_i$,
$z_i=\ell_i(0)$ and $a_i'=(\ell_i-z_i)_*a_i$.
Lemma~\ref{inclusions} gives bounded maps $A_{\ell_i}$ with
$A_{\ell_i}a_i=|a_i'(z_i)\rangle$. Since
$f_i\circ\tau_{z_i}\circ(\ell_i-z_i)=g_i$, the composition
$S(A_{\ell_1}\otimes A_{\ell_2})$ has exactly the required
values. Boundedness and density of $V\otimes V$ prove the assertion.
\end{proof}

\clearpage
\section{Sharp radii for insertions}\label{sec:radii}

We need a bilinear bound for just one contacting pair. We give
the separating curve explicitly, following the recutting idea
of [\href{https://arxiv.org/abs/2612.14770v1}{arXiv:2612.14770v1}]. In particular no assertion about enlarging
arbitrary tangent subdiscs is needed.

\begin{lemma}\label{contact}
For the two maps
\begin{equation}\label{fixedpair}
 F(\zeta)=\frac{\zeta}{2+\zeta},\qquad G(\zeta)=\frac{1}{2-\zeta}
\end{equation}
there is a finite constant $K_0\ge1$ such that
\begin{equation}\label{twodisc}
 \norm{|[F,u]\,[G,v]\rangle}\le K_0\norm u\norm v\qquad(u,v\in V).
\end{equation}
\end{lemma}
\begin{proof}
The real diameters are $[-1,1/3]$ and $[1/3,1]$.
Postcompose both maps by the disc automorphism
$(w-1/3)/(1-w/3)$. Its action is unitary. The new maps are
\[
 p(\zeta)=\frac{\zeta-1}{\zeta+3},\qquad q(\zeta)=\frac{1+\zeta}{5-3\zeta}.
\]
Their images $D_-,D_+$ have diameters $[-1,0]$ and $[0,1]$.
In the double, reflection gives $p^\#(\zeta)=\iota(p(\bar\zeta))=1/p(\zeta)$
and $q^\#=1/q$. The images are the closed half-planes
$\Re w\le-1$ and $\Re w\ge1$, each including infinity. These
are smooth embedded discs on the sphere. In the coordinate
$1/w$ at infinity the derivatives at the two preimages are
$p'(1)=1/4$ and $q'(-1)=1/8$. Our cut groups $D_-$ with
$\iota D_+$ and $D_+$ with $\iota D_-$.

\begin{figure}[!htbp]
\centering
\begin{tikzpicture}[font=\small,line cap=round,line join=round]
\begin{scope}[scale=2]
\draw[thin] (0,0) circle[radius=1];
\draw[fill=black!17] (-.5,0) circle[radius=.5];
\draw[fill=black!5] (.5,0) circle[radius=.5];
\node at (-.5,0) {$D_-$};
\node at (.5,0) {$D_+$};
\foreach \x in {-1,0,1} {\fill (\x,0) circle[radius=.65pt];}
\node[left] at (-1,0) {$-1$};
\node[right] at (1,0) {$1$};
\node[above] at (0,.27) {$0$};
\draw[thin] (0,.05)--(0,.3);
\end{scope}
\begin{scope}[xshift=7.2cm,scale=.94]
\fill[black!5] (-2.75,-2.85) rectangle (-1,2.85);
\fill[black!17] (1,-2.85) rectangle (2.75,2.85);
\draw[thin] (-1,-2.85)--(-1,2.85) (1,-2.85)--(1,2.85);
\draw[fill=black!17] (-.5,0) circle[radius=.5];
\draw[fill=black!5] (.5,0) circle[radius=.5];
\node at (-1.91,0) {$\iota D_-$};
\node at (1.91,0) {$\iota D_+$};
\node[font=\scriptsize] at (-.51,0) {$D_-$};
\node[font=\scriptsize] at (.51,0) {$D_+$};
\draw[very thick] (0,3.3)--(0,3) .. controls (0,2.53) and (-1,2.47) .. (-1,2)
  --(-1,-.91) .. controls (-1,-.98) and (-.98,-1) .. (-.91,-1)
  --(-.09,-1) .. controls (-.02,-1) and (0,-.98) .. (0,-.91)
  --(0,.91) .. controls (0,.98) and (.02,1) .. (.09,1)
  --(.91,1) .. controls (.98,1) and (1,.98) .. (1,.91)
  --(1,-2) .. controls (1,-2.47) and (0,-2.53) .. (0,-3)--(0,-3.3);
\node[right] at (0,3.1) {$\infty$};
\node[left] at (0,-3.1) {$\infty$};
\end{scope}
\end{tikzpicture}
\caption{The normalized touching discs (left) and the cut on their
double (right, schematic). The heavy curve closes at infinity.
Each side contains one disc and the reflection of the other.
The two closed inputs on each side are disjoint}
\label{fig:cut}
\end{figure}
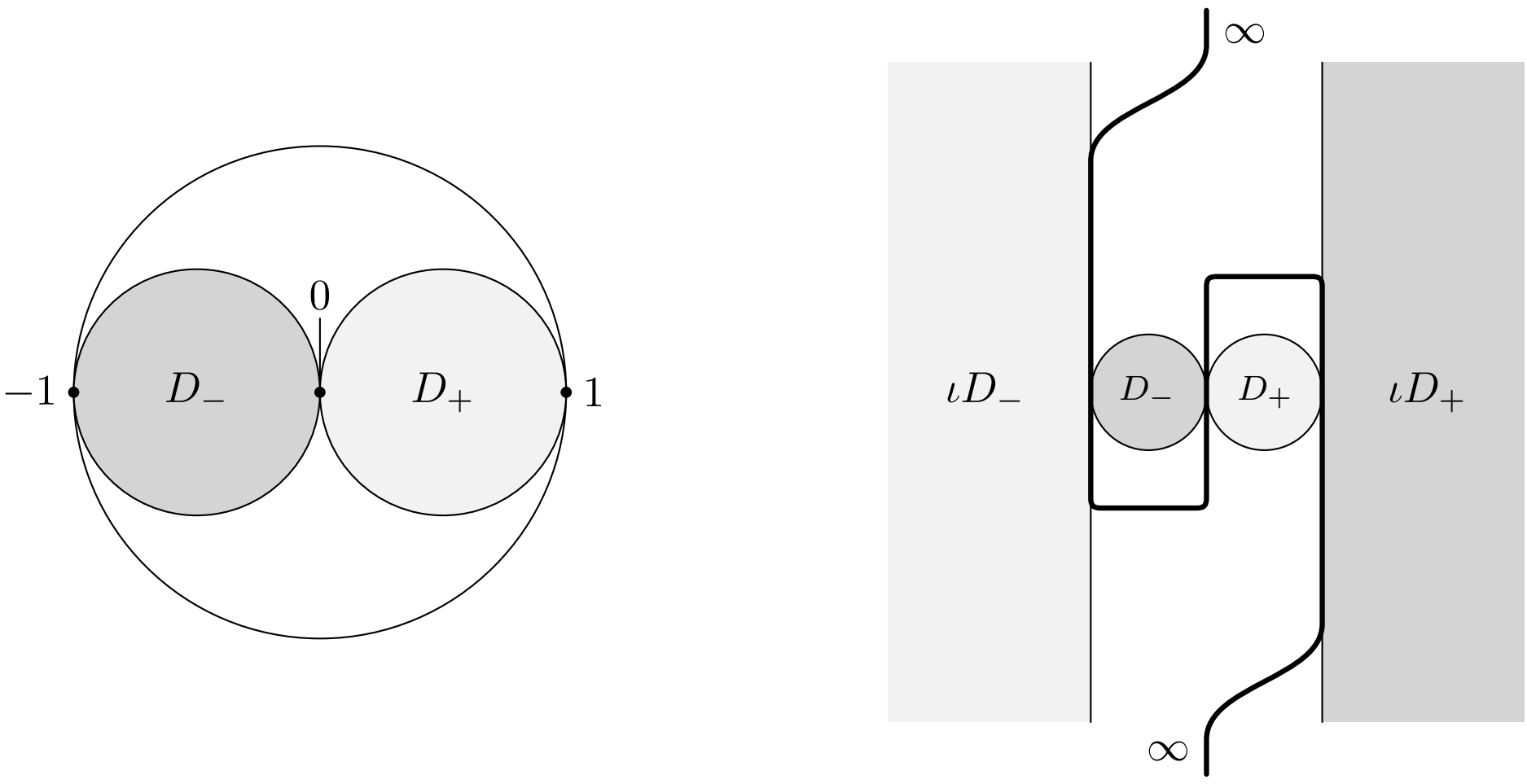

Construct the cut of Fig.~\ref{fig:cut} in coordinates $w=x+iy$.
Start downwards on $x=-1$ from $y=2$ to $y=-1$,
go right to $(0,-1)$, up to $(0,1)$, right to $(1,1)$
and down to $(1,-2)$. Above $y=2$ extend the first segment
by a smooth nondecreasing graph $x=x(y)$ equal to $-1$
up to $y=a$, strictly increasing to zero on $(a,b)$ and
zero thereafter, where $2<a<b<3$. Below $y=-2$
use the negative of this graph at $-y$. Continue vertically
at $x=0$ through infinity. These two ends form a smooth arc
in the coordinate $1/w$. Round the four right angles inside
the turns in disjoint balls of radius less than $1/8$.
For instance, convolve the unit-speed broken line locally
with a nonnegative even smooth kernel of sufficiently small
support. The velocity is a convex combination of perpendicular
unit vectors and never vanishes. The convolution agrees with
the straight pieces off the corners, stays in $-1\le x\le1$
and is injective in each corner by projection on the sum of
the two velocity vectors. It gives a smooth Jordan curve.

The cut avoids the four interiors. In fact the horizontal
segments and the rounded corners have $|y|>1/2$, the vertical
segments have $x=-1,0,1$, and the whole finite cut lies in
$-1\le x\le1$. The crossings of the real line at $-1,0,1$
are transverse. Traversing the line changes sides at each
crossing, which puts $D_-,\iota D_+$ in one closed side $C_1$
and $D_+,\iota D_-$ in the other $C_2$. On each side the finite
disc and the half-plane are separated by a positive horizontal
gap, and only the half-plane contains infinity.

We check the boundary condition of Proposition~\ref{sep}.
In order along the cut there is a closed segment $L_-$ on
$x=-1$, then the point $0$, then a closed segment $L_+$ on
$x=1$, and finally $\infty$. These four sets are pairwise
disjoint. Writing $\mathcal C$ for the cut, we have
\[
 \mathcal C\cap D_-=\{-1,0\},\qquad \mathcal C\cap\iota D_+=L_+\cup\{\infty\},
\]
\[
 \mathcal C\cap D_+=\{0,1\},\qquad \mathcal C\cap\iota D_-=L_-\cup\{\infty\}.
\]
Here $-1\in L_-$ and $1\in L_+$. For $C_1$ the consecutive
groups are $(L_-,0)$ and $(L_+,\infty)$. For $C_2$ they
are $(0,L_+)$ and $(\infty,L_-)$. In each case choose
two disjoint closed arcs by leaving short open gaps between
the two groups. All contacts are in the relative interiors
of the respective arcs. No auxiliary paths are needed.

Use the coordinates of Proposition~\ref{discaction}, a conformal
coordinate $\alpha:C_1\to\D$ and a reflected, anticonformal
coordinate $\beta:C_2\to\D$. They are smooth with nonzero
boundary differential. With $c_0(\zeta)=\bar\zeta$ the two
configuration vectors for this cut are
\[
 y=|[\alpha\circ p,u]\,[\alpha\circ q^\#,\Theta v]\rangle,\qquad x=|[\beta\circ q\circ c_0,\Theta v]\,[\beta\circ p^\#\circ c_0,u]\rangle .
\]
The maps in the second vector are holomorphic on the interiors
because both $\beta$ and $c_0$ reverse the complex structure.
Its last label is $\Theta^2u=u$. Thus Proposition~\ref{sep}
applies to each vector and gives $\norm y\le C_1'\norm u\norm v$
and $\norm x\le C_2'\norm u\norm v$, with constants for fixed
embeddings. The original double computes a squared norm by
\eqref{sewing}. For the new cut \eqref{weldpair}
expresses the same correlation as $e^\Lambda\langle x,Uy\rangle$
with $U$ unitary. Hence
\[
 \norm{|[F,u]\,[G,v]\rangle}^2\le |e^\Lambda|\,\norm x\,\norm y\le |e^\Lambda|C_1'C_2'\norm u^2\norm v^2 .
\]
The scalar $e^\Lambda$ depends on the fixed cut and its
coordinates, independently of $u,v$. Taking square roots proves
\eqref{twodisc}.
\end{proof}

\subsection{Two discs and two norms}

\begin{theorem}\label{affine}
Suppose $c>0$. Fix $0<z<1$ and $a,b>0$. For $u,v\in V$ put
\[
 D_{a,b,z}(u,v)=Y(b^{\LL}v,z)a^{\LL}u .
\]
This map extends to a bounded bilinear map $\HH\times\HH\to\HH$
if and only if
\begin{equation}\label{radii}
 a+b\le z,\qquad z+b\le1 .
\end{equation}
Its linearization extends to a bounded operator
$\HH\otimes_2\HH\to\HH$ if and only if $a+b<z$ and $z+b\le1$.
The bilinear norm is bounded by a constant depending only on $V$
for all parameters satisfying \eqref{radii}.
\end{theorem}

\begin{proof}
For sufficiency take $f(\zeta)=a\zeta$ and $g(\zeta)=z+b\zeta$.
The inequalities imply $a<1$, and $z+b\le1$ keeps the second
image in $\D$. Their open images are disjoint precisely when
$a+b\le z$ and the closed images are disjoint precisely when
$a+b<z$. In translation charts the two markings give
$D_{a,b,z}(u,v)$. When
$a+b<z$, join the first disc to $-1$ along the negative
real axis and, if necessary, the second to $1$ along the
positive real axis. The paths between the respective
boundaries and these endpoints are disjoint. Any outer
contact is at $1$ alone. Proposition~\ref{sep} gives the tensor
assertion.
To prove the bilinear assertion, including contact, we reduce
all the parameters to \eqref{fixedpair}.

\smallskip
\noindent\emph{A common constant.}
Let $B$ denote the bounded bilinear map in \eqref{twodisc}
for $F,G$. Use the real disc automorphism
\[
 \varphi(w)=\frac{w-t}{1-tw},\qquad t=\frac{a-1/3}{1-a/3}.
\]
Here $-1<t<1$ and $\varphi(a)=1/3$. It fixes both endpoints
of $[-1,1]$ and is increasing on that interval. The discs of
$f,g$ have diameters $[-a,a]\subset[-1,a]$ and
$[z-b,z+b]\subset[a,1]$, respectively. Real M\"obius maps
preserve real diameters for these circles. Containment of
intervals implies containment of the corresponding closed
discs because the distance of their centers plus the smaller
radius is at most the larger radius. Consequently
\[
 H=F^{-1}\circ\varphi\circ f,\qquad J=G^{-1}\circ\varphi\circ g
\]
are M\"obius self-embeddings of $\D$. Their operators are
contractions by Section~\ref{sec:prelim}.

We verify the transport identity
\begin{equation}\label{pairtransport}
 A_\varphi D_{a,b,z}(u,v)=B(A_Hu,A_Jv)\qquad(u,v\in V).
\end{equation}
For $w\in V$ fix the marking $[F,w]$ at $F(0)$ outside
$G(\D)$. On $V$, the marked action of the annulus of $G$
equals $B(w,\,\cdot\,)$. By Lemma~\ref{domain} the actions agree
on $\Dom$, in particular on $A_Jv$. This gives
$B(w,A_Jv)=|[F,w]\,[G\circ J,v]\rangle$. Now keep $v$ fixed.
The center $G(J(0))$ lies outside $F(\D)$ because it lies
strictly inside $G(\D)$. The last vector is therefore also the
action on $w$ of the annulus of $F$ with the second marking.
Apply Lemma~\ref{domain} again, now to the bounded map
$B(\,\cdot\,,A_Jv)$ at $A_Hu\in\Dom$. The resulting parameters
are $F\circ H=\varphi\circ f$ and $G\circ J=\varphi\circ g$,
which proves \eqref{pairtransport}. Since $A_\varphi$ is
unitary, $K_0$ bounds all the bilinear norms in
\eqref{radii}. This argument gives no uniform Hilbert tensor
bound as the two images approach each other.

\smallskip
\noindent\emph{The distance between the centers.}
Write $e_n=v^{(n)}=L_{-n}\Om/\nu_n$ as in Remark~\ref{weightsmatter}.
They form an orthonormal sequence since they have distinct weights.
For $m,n\ge2$ the $L_m$ term is the only term of the stress
tensor that can send $e_m$ into the vacuum space. Its coefficient
after pairing with $\Om$ is $\nu_m z^{-m-2}$. Differentiation
$n-2$ times and division by $(n-2)!\nu_n$ give
\begin{equation}\label{vacentry}
 |\langle\Om,Y(e_n,z)e_m\rangle|=\frac{\nu_m}{\nu_n}\binom{m+n-1}{n-2}z^{-m-n}.
\end{equation}
Indeed the derivative of $z^{-m-2}$ has sign $(-1)^{n-2}$
and unsigned coefficient $(m+2)\cdots(m+n-1)$, with the empty
product equal to one. Dividing by $(n-2)!$ gives the displayed
binomial coefficient. As a scalar sphere correlation
this identity holds for every real $z>0$, since the vacuum
projection has just one Laurent term.

For $N\ge0$ and $0\le j\le N$ set $m=N-j+2$ and $n=j+2$.
Write $d_{N,j}=|\langle\Om,D_{a,b,z}(e_m,e_n)\rangle|$ and
$P(k)=(k-1)k(k+1)$. The quotient of $\binom{N+3}{j}$ by
$\binom Nj$ is $P(N+2)/P(m)$, while $\nu_m/\nu_n=\sqrt{P(m)/P(n)}$.
Consequently
\begin{equation}\label{coeff}
 d_{N,j}=\frac{a^2b^2}{z^4}\frac{P(N+2)}{\sqrt{P(m)P(n)}}\binom Nj (a/z)^{N-j}(b/z)^j .
\end{equation}
Both $m$ and $n$ are at most $N+2$, and $P$ increases on the
integers from two onwards. The second fraction is at least one.
The binomial formula gives
\begin{equation}\label{mass}
 \sum_{j=0}^N d_{N,j}\ge\frac{a^2b^2}{z^4}\left(\frac{a+b}{z}\right)^N.
\end{equation}
If the bilinear norm is at most $C$, each summand is at most $C$.
Taking $N$-th roots in the comparison with $(N+1)C$ and letting
$N$ tend to infinity proves $a+b\le z$.

\smallskip
\noindent\emph{The outer circle.}
Let $\Pi_m$ denote the orthogonal projection onto $V_m$.
Creation gives $Y(e_n,z)\Om=\exp(zL_{-1})e_n$. Commuting
$L_{-1}$ past $L_{-k}$ gives $(k-1)L_{-k-1}$ on $\Om$.
Thus for $m\ge n$ the coefficient of $L_{-m}\Om$ is
$z^{m-n}(m-2)!/((m-n)!(n-2)!\nu_n)$, including the empty
product for $m=n$. Hence
\[
 \Pi_m D_{a,b,z}(\Om,e_n)=b^n\binom{m-2}{n-2}z^{m-n}\frac{\nu_m}{\nu_n}e_m.
\]
Take $m=N+2$ and $n=j+2$ for $0\le j\le N$. Each norm on the
left is at most $C$ and $\nu_m/\nu_n\ge1$. Summing gives
\[
 (N+1)C\ge b^2\sum_{j=0}^N\binom Nj b^j z^{N-j}=b^2(z+b)^N .
\]
Taking roots as before proves $z+b\le1$.

\smallskip
\noindent\emph{Failure on the Hilbert tensor product at contact.}
A bounded linearization gives a bilinear bound because
$\norm{u\otimes v}=\norm u\norm v$. It remains to exclude $a+b=z$.
If $T$ were a bounded linearization, the numbers $d_{N,j}$ would
be the moduli of the coefficients of $T^*\Om$ on the orthonormal
family $e_{N-j+2}\otimes e_{j+2}$. The pairs are all distinct,
since $m+n-4=N$ and $n-2=j$. At contact Cauchy--Schwarz and
\eqref{mass} give
\[
 \sum_{j=0}^N d_{N,j}^2\ge\frac{1}{N+1}\left(\sum_{j=0}^N d_{N,j}\right)^2\ge\frac{a^4b^4}{z^8(N+1)} .
\]
For a partial sum through $N=M$, Bessel's inequality would
therefore imply
\[
 \norm{T^*\Om}^2\ge (a^4b^4/z^8)\sum_{N=0}^M\frac1{N+1}\ge (a^4b^4/z^8)\log(M+2).
\]
This is impossible as $M$ tends to infinity.
\end{proof}

\begin{proof}[Proof of Theorem~\ref{sharp}\textup{(a),(b)}]
For any $R>0$, the restriction of $R^{\LL}$ to $V$ is a bijection
of $V$ with inverse $R^{-\LL}$. In Theorem~\ref{affine} take
$a=1/R$, $b=1/3$ and $z=2/3$. Then
$D_{a,b,z}(u,v)=S_{R^{-\LL}u}v$. The outer circle condition is
an equality and the other condition reads $1/R\le1/3$ in the
bilinear case and $1/R<1/3$ in the tensor product case.
Substitution of $R^{\LL}u$ for $u$ gives the claimed weighted
bound. For each $R\ge3$ and $u\in\mathcal V_R$, spectral
truncations converge to $u$ in $\wn{R}{\cdot}$, so their
operators converge in norm by this bound. Completeness of
$\BH$ and density of $V$ in $\mathcal V_R$ give the unique
bounded extension.
\end{proof}

\Needspace{7\baselineskip}
One can see the base three even on the diagonal. Putting $m=n$
in \eqref{vacentry} gives
\[
 \norm{S_{e_n}e_n}\ge(3/4)^n\binom{2n-1}{n-2} = (3/4)^n\frac{n-1}{2(n+1)}\binom{2n}{n}\sim\frac{3^n}{2\sqrt{\pi n}},
\]
where the last step is Stirling's formula. Together with part \textup{(a)} at $R=3$, this proves
$\lim_{n\to\infty}\norm{S_{e_n}e_n}^{1/n}=3$.

If $c=0$, then $\norm{\omega}^2=c/2=0$, so $\omega=0$ by
positivity. Hence $\LL=0$, and $V=V_0=\C\Om$. The two-disc
maps are scalar multiplication for every choice of radii
and the operator-valued map has rank one.

\subsection{The critical weight}

The diagonal estimate leaves a factor of order $n^{-1/2}$.
To test a smaller weight than $3^n$ we superpose different
energies. Throughout this subsection $c>0$. Denote the critical
bilinear map by
\[
 \mathcal B_3(u,v)=S_{3^{-\LL}u}v,\qquad b_3(u,v)=\langle\Om,\mathcal B_3(u,v)\rangle .
\]
Both expressions are initially defined on $V\times V$.
We use their continuous extensions given by Theorem~\ref{affine}.

For $a,b,z>0$ let the vacuum coefficient act on its second
argument as a linear functional,
\[
 \Gamma_{a,b,z}(u)(v)=\langle\Om,Y(b^{\LL}v,z)a^{\LL}u\rangle,\qquad u,v\in V .
\]
The right side is a scalar sphere correlation, defined
even when $z+b>1$. In particular $b_3(u,v)=\Gamma_{1/3,1/3,2/3}(u)(v)$.
The essential norm of an operator between Banach spaces is its
distance in operator norm to the compact operators.

\Needspace{17\baselineskip}
\begin{proposition}[The vacuum coefficient at contact]\label{weaktest}
Suppose $c>0$ and $a+b\le z$. Then $\Gamma_{a,b,z}$ extends
to a bounded linear operator $\HH\to\HH^*$ of norm one. It is
compact if $a+b<z$ and has essential norm one if $a+b=z$.
In the strict case its nonzero singular values are $q^h$,
each with multiplicity $\dim V_h$, where $0<q<1$ satisfies
\begin{equation}\label{singularratio}
 \frac{2q}{1+q^2}=\frac{2ab}{z^2-a^2-b^2}.
\end{equation}
For real $|t|<1$ put
\[
 u_t=\sqrt{2/c}\,(1-t^2)^2\sum_{m\ge2}t^{m-2}L_{-m}\Om .
\]
These are unit vectors tending weakly to zero as $|t|\to1$.
For $0<t,s<1$,
\begin{equation}\label{witness}
 \Gamma_{a,b,z}(u_t)(u_{-s})=\frac{a^2b^2(1-t^2)^2(1-s^2)^2}{(z-at-bs)^4}.
\end{equation}
\end{proposition}

\begin{proof}
Use the sphere coordinate $w\mapsto w/a$. The first parameter
becomes the identity. The second becomes $(z+b\zeta)/a$, with
center outside $\D$ since $z>a$. Reflect the second marking
in the unit circle. Its parameter and label are
\[
 j(\zeta)=\frac{a}{z+b\zeta},\qquad \Theta v .
\]
The pole of $j$ is outside $\D$ and
$\max_{\D}|j|=a/(z-b)\le1$. By \eqref{sewing},
\begin{equation}\label{vacreflect}
 \Gamma_{a,b,z}(u)(v)=\langle A_j\Theta v,u\rangle .
\end{equation}
The two conjugations make this expression linear in $v$.
Since $A_j$ is a contraction fixing the vacuum, this gives a
unique bounded extension of norm one, attained at
$u=v=\Om$. To determine the singular values, define
$\mathcal R_\Theta x(v)=\langle\Theta v,x\rangle$.
This is a linear isometry of $\HH$ onto $\HH^*$ by the Riesz
representation theorem and antiunitarity of $\Theta$. Indeed
$\mathcal R_\Theta x(v)=\langle\Theta x,v\rangle$. Thus
$\Gamma_{a,b,z}=\mathcal R_\Theta A_j^*$.

Suppose $a+b<z$. The real diameter of $j(\D)$ has endpoints
$l=a/(z+b)$ and $h_0=a/(z-b)<1$. For $\tau\in[l,h_0]$ put
$\alpha_\tau(w)=(w-\tau)/(1-\tau w)$. At $\tau=l$ the sum of the endpoint images is positive, and
at $\tau=h_0$ it is negative. By continuity some $\alpha_\tau$ sends
them to $-q,q$, where $0<q<1$. Subtracting the two fractions
and computing their product gives
\[
 \frac{\alpha_\tau(h_0)-\alpha_\tau(l)}{1-\alpha_\tau(h_0)\alpha_\tau(l)}=\frac{h_0-l}{1-h_0l}=\frac{2ab}{z^2-a^2-b^2}.
\]
This proves \eqref{singularratio}, with unique $q$ since the
left side of \eqref{singularratio} increases from zero to one.
The image $\alpha_\tau j(\D)$ is the round disc of radius $q$
about zero. Thus $\sigma=(\alpha_\tau\circ j)/q$ is a disc
automorphism. Transport on configurations and continuity give
$A_{\alpha_\tau}A_j=q^{\LL}A_\sigma$. Both automorphisms act unitarily,
so $\Gamma_{a,b,z}$ has the singular values of $q^{\LL}$.
Each $P_Mq^{\LL}$ has finite rank, and the error is at most
$q^{M+1}$. This also proves compactness.

We compute the pairing at contact and in the interior by
the same formula. Write $w(x)=|\omega(x)\rangle$ for $|x|<1$.
Creation gives $w(x)=\sum_{m\ge2}x^{m-2}L_{-m}\Om$.
Since $\nu_m^2=(c/2)\binom{m+1}{3}$, orthogonality gives
\[
 \langle w(x),w(y)\rangle=\frac c2\sum_{k\ge0}\binom{k+3}{3}(\bar x y)^k=\frac{c/2}{(1-\bar x y)^4}.
\]
Taking $x=y=t$ proves the normalization. Each fixed grade of
$u_t$ tends to zero. For any test vector $\eta$, the contribution
of grades above $M$ to its pairing with $u_t$ is at most
$\norm{(1-P_M)\eta}$. Choosing $M$ first proves weak convergence.

As $\Theta$ fixes the Virasoro vacuum descendants,
$\Theta u_{-s}=u_{-s}$. The centered parameter at $-s$ is
\[
 j(-s+\zeta)-j(-s)=j'(-s)\frac{\zeta}{1+b\zeta/(z-bs)},\qquad j'(-s)=-\frac{ab}{(z-bs)^2}.
\]
The fraction is the time $-b/(z-bs)$ flow of
$\zeta^2\partial_\zeta$. Its action fixes $\omega$ since
$L_1\omega=0$. The dilation acts by $j'(-s)^2$, so
$A_jw(-s)=j'(-s)^2w(j(-s))$ by transport on $\Dom$.
Substitution in \eqref{vacreflect} gives \eqref{witness},
using $1-tj(-s)=(z-at-bs)/(z-bs)$.

If $a+b=z$, take $a(1-t)=b(1-s)=\delta$ for
$0<\delta<\min(a,b)$. The denominator in \eqref{witness}
is $(2\delta)^4$, so the pairing equals
$(1+t)^2(1+s)^2/16\to1$ as $\delta\downarrow0$. For any
compact $K:\HH\to\HH^*$, $\norm{Ku_t}\to0$. Otherwise a
subsequence bounded away from zero would have a norm-convergent
subsequence with weak limit zero. Hence
\[
 \norm{\Gamma_{a,b,z}-K}\ge \big|\Gamma_{a,b,z}(u_t)(u_{-s})\big|-\norm{Ku_t}.
\]
Taking the limit gives the lower bound one. The zero compact
operator gives the matching upper bound.
\end{proof}

\smallskip
\noindent\emph{The scalar tensor norm below contact.}
For $a+b<z$ put $\gamma^{\rm lin}_{a,b,z}(u\otimes v)=\Gamma_{a,b,z}(u)(v)$.
The singular values give an exact norm on $\HH\otimes_2\HH$,
\begin{equation}\label{traceidentity}
 \norm{\gamma^{\rm lin}_{a,b,z}}^2=\sum_{h\ge0}q^{2h}\dim V_h=\operatorname{Tr}(q^{2\LL})<\infty .
\end{equation}
For boundedness, scale $a,b,z$ by a common positive factor
small enough that the scaled $z+b$ is less than one.
The vacuum coefficient is unchanged by sphere covariance,
and the tensor assertion of Theorem~\ref{affine} now applies.
The tensor functional agrees with $\Gamma_{a,b,z}(u)(v)$
on arbitrary simple tensors by density and continuity. For
an orthonormal basis $(e_i)$, Parseval on $e_i\otimes e_j$ gives
\[
 \norm{\gamma^{\rm lin}_{a,b,z}}^2=\sum_{i,j}|\Gamma_{a,b,z}(e_i)(e_j)|^2=\sum_i\norm{\Gamma_{a,b,z}(e_i)}^2 .
\]
Taking a singular vector basis for the first argument gives
\eqref{traceidentity}. Every $0<q<1$ occurs by setting
$a=b=z\sqrt q/(1+q)$ in \eqref{singularratio}. This recovers,
for the nets in Theorem~\ref{thm}, the trace class conclusion
of Henriques and Tener~[\href{https://arxiv.org/abs/2608.24437v1}{arXiv:2608.24437v1}].
No trace bound was required for the separated-disc construction.

\begin{proof}[Proof of Theorem~\ref{sharp}\textup{(c)}]
For $R>3$, truncate the first input at grade $M$. Since
$P_M$ has finite rank, $y\mapsto S_{P_My}$ has finite-dimensional
range. By part \textup{(a)} and the orthogonal grading,
\[
 \norm{S_y-S_{P_My}}_{\op}\le K_3\wn{3}{(1-P_M)y}\le K_3(3/R)^{M+1}\wn{R}{y}.
\]
The last inequality follows by comparing $3^d$ with
$(3/R)^{M+1}R^d$ for $d>M$. Thus the finite-rank maps converge
in operator norm, proving compactness.

At equality the map $u\mapsto 3^{-\LL}u$ is an isometry of
$\HH$ onto $\mathcal V_3$. The map $B\mapsto\langle\Om,B\,\cdot\,\rangle$
from $\BH$ to $\HH^*$ is a contraction. Precomposing the
insertion map by the isometry and postcomposing by this contraction
gives $\Gamma_{1/3,1/3,2/3}$. These compositions preserve compactness,
so Proposition~\ref{weaktest} gives an essential norm of at least
one for the insertion map. In particular \eqref{witness} with
$s=t$ gives
\[
 \norm{S_{3^{-\LL}u_t}}_{\op}\ge |b_3(u_t,u_{-t})|=\left(\frac{1+t}{2}\right)^4\longrightarrow1 .
\]

Now suppose the displayed estimate in part \textup{(c)}
held for some positive $w_d=o(3^d)$. Let $Q$ act
on $V_d$ by $w_d/3^d$. This defines a bounded operator on $\HH$
because the multipliers tend to zero. It is compact since $QP_M$
has finite rank and
$\norm{Q-QP_M}_{\op}\le\sup_{d>M}w_d/3^d\to0$.
For $x\in V$ the proposed estimate gives
$\norm{S_{3^{-\LL}x}}_{\op}\le C\norm{Qx}$. Both sides are
continuous in $x\in\HH$ by part \textup{(a)} and boundedness of $Q$.
At $x=u_t$ the right side tends to zero by compactness,
contradicting the preceding lower bound.
\end{proof}

\Needspace{13\baselineskip}
We next quantify the failure of boundedness in the tensor
norm by restricting the vacuum functional to a finite set of
Virasoro modes.

\begin{proposition}\label{finitecost}
For an integer $M\ge0$ let $E_M$ be the span of $e_m\otimes e_n$ with
$m,n\ge2$ and $m+n\le M+4$. Write $b_3^{\rm lin}$ for the
algebraic linearization of $b_3$. In the Hilbert tensor norm,
\begin{equation}\label{vand}
 \norm{b_3^{\rm lin}|_{E_M}}^2 =\sum_{N=0}^M4^{-N-4}\binom{2N+6}{N} \sim\frac{\sqrt M}{2\sqrt\pi}.
\end{equation}
\end{proposition}
\begin{proof}
An orthonormal basis of $E_M$ is indexed by $N=m+n-4$ and
$j=n-2$. In \eqref{vacentry}, cancelling factorials gives
\[
 \frac{\nu_m^2}{\nu_n^2}\binom{N+3}{j} =\frac{(m-1)m(m+1)}{(n-1)n(n+1)}\binom{N+3}{j} =\binom{N+3}{N-j}.
\]
Thus the squared modulus on each basis vector equals
$4^{-N-4}\binom{N+3}{j}\binom{N+3}{N-j}$.
Summing over $j$ extracts the coefficient of $x^N$ in
$(1+x)^{N+3}(1+x)^{N+3}$. Parseval's identity on the
finite-dimensional space proves the equality. The ratio of
$\binom{2N+6}{N}$ to $\binom{2N+6}{N+3}$ is
\[
 \frac{(N+1)(N+2)(N+3)}{(N+4)(N+5)(N+6)}\longrightarrow1.
\]
By Stirling's formula the summand is asymptotic to
$1/(4\sqrt{\pi N})$. For any $\epsilon>0$, the tail terms
are bounded above and below by $1\pm\epsilon$ times this
comparison sequence. The integral bounds for $x^{-1/2}$ give
$\sum_{N=1}^M N^{-1/2}\sim2\sqrt M$. Dividing by $\sqrt M$
removes the fixed initial segment and then letting $\epsilon$
decrease to zero gives \eqref{vand}.
\end{proof}

\Needspace{14\baselineskip}
\subsection{Individual radii on a line}
We can now remove the diameter factor in \eqref{linebound}.
Only one fixed pair of embeddings will be used, even when the
successive radii differ by arbitrarily large factors.

\Needspace{13\baselineskip}
\begin{theorem}\label{realsharp}
There is a constant $K_0\ge1$, depending only on $V$, with the
following property. Let $x_1<\cdots<x_k$ be real, $k\ge1$, and
let $r_i>0$. If
\begin{equation}\label{packing}
 x_{j+1}-x_j\ge r_j+r_{j+1}\qquad(1\le j<k),
\end{equation}
then for all $v_i\in V$,
\begin{equation}\label{sharpbound}
 |\langle v_1(x_1)\cdots v_k(x_k)\rangle_{\CP}|\le K_0^{k-1}\prod_{i=1}^k\wn{1/r_i}{v_i}.
\end{equation}
If $c>0$, the existence of any finite constant in place of
$K_0^{k-1}$ for a fixed configuration and all labels implies
\eqref{packing}.
\end{theorem}

\begin{proof}
For necessity keep two adjacent labels and set all others to
$\Om$. Vacuum insertions contribute the identity. Translate the
left point to zero, put $z=x_{j+1}-x_j$, and use the labels
$r_j^{\LL} e_m$ and $r_{j+1}^{\LL} e_n$ in that order.
The weighted norms are one. The resulting scalar is the vacuum
coefficient in \eqref{vacentry} times $r_j^m r_{j+1}^n$.
The argument of \eqref{mass} gives $r_j+r_{j+1}\le z$ even
when $z\ge1$, since it requires only the scalar identity.

For sufficiency let $\mathcal P$ be the closed half-plane
$\Re w\ge-1$ with $\infty$ adjoined. The map $\kappa(w)=w/(w+2)$
takes $\mathcal P$ onto $\D$, since $|w|\le|w+2|$ is equivalent
to $\Re w\ge-1$. Define
\[
 F=\kappa|_{\D},\qquad G=\kappa\circ(w\mapsto w+2)\circ\kappa^{-1}.
\]
These are precisely the maps in \eqref{fixedpair}, since
$\kappa^{-1}(\zeta)=2\zeta/(1-\zeta)$. In the half-plane these images correspond to the unit disc and
the half-plane $\Re w\ge1$. Their interiors are disjoint and the
second closed image misses zero. Thus the annulus of $G$ can be
marked at zero by $F_*u$, as $F(0)=0$. Write $B_u$ for this
marked action on $\Dom$. On $v\in V$ its value is
$|[F,u]\,[G,v]\rangle$. By \eqref{twodisc} its restriction to
$V$ extends boundedly with norm at most $K_0\norm u$, with the
constant of Lemma~\ref{contact}. Lemma~\ref{domain} identifies this extension
on all of $\Dom$ with the marked action. This identification lets
us apply the estimate to a disc already carrying several marks.

Set $u_i=r_i^{-\LL}v_i$. Using $u_i$ with the affine parameter
$x_i+r_i\zeta$ gives the original marking. For $i\ge j$ compose
these parameters with $M_j(y)=\kappa((y-x_j)/r_j)$ to obtain
the disc vector $\xi_j$ for the tail starting at $j$. Each
center is interior, and the normalized discs lie in $\mathcal P$
before applying $\kappa$. Indeed the leftmost real coordinate
is $-1$ for $i=j$, and for $i>j$ we have
$x_i-r_i\ge x_{i-1}+r_{i-1}>x_j$ by \eqref{packing}. In particular
$\xi_k=A_Fu_k$. Write
\[
 h_j=(x_{j+1}-x_j)/r_j,\qquad s_j=r_{j+1}/r_j,\qquad U_j=\kappa\circ(w\mapsto h_j-2+s_jw)\circ\kappa^{-1}.
\]
The affine map has minimum real part $h_j-2-s_j\ge-1$ on
the finite portion of $\mathcal P$ and fixes infinity. Thus
$U_j$ embeds $\D$ into itself. Since
$(y-x_j)/r_j=h_j+s_j(y-x_{j+1})/r_{j+1}$, we have
$M_j=G\circ U_j\circ M_{j+1}$. This transports every parameter
of the shorter tail, while $M_j(x_j+r_j\zeta)=F(\zeta)$ inserts
the missing mark. Sewing gives
\[
 \xi_j=B_{u_j}A_{U_j}\xi_{j+1},\qquad \norm{\xi_j}\le K_0\norm{u_j}\norm{\xi_{j+1}} .
\]
Iteration from $\norm{\xi_k}\le\norm{u_k}$ gives the claimed
product, including the case $k=1$. Since $M_1$ is a sphere
M\"obius transformation, the original correlation is
$\langle\Om,\xi_1\rangle$. The vacuum has norm one, which proves
\eqref{sharpbound}.
\end{proof}

\Needspace{9\baselineskip}
\begin{corollary}\label{tensorline}
Suppose $c>0$ and fix the points and radii of Theorem~\ref{realsharp}.
The functional
\[
 u_1\otimes\cdots\otimes u_k\longmapsto \langle (r_1^{\LL}u_1)(x_1)\cdots (r_k^{\LL}u_k)(x_k)\rangle_{\CP}
\]
is bounded in the Hilbert tensor norm if and only if all the
inequalities in \eqref{packing} are strict.
\end{corollary}

\begin{proof}
For $k=1$ this is the vacuum functional, since the dilation acts
trivially in grade zero. Suppose $k\ge2$. Boundedness implies
\eqref{packing} by testing on simple tensors. If equality holds
for a pair, insert vacuum vectors in all the other positions.
This embeds $\HH\otimes_2\HH$ isometrically into the tensor product
of all $k$ spaces. The restricted functional would have square
summable coefficients on the orthonormal family used after
\eqref{mass}. The same harmonic sum diverges, with $z$ now equal
to the distance between the two points. This excludes equality.

Conversely suppose the inequalities are strict. In the notation
of the proof above choose $0<\delta\le\min_{j<k}(h_j-1-s_j)$.
Replace the translation by $2$ in $G$ by translation by $2+\delta$
and subtract $\delta$ from the affine part of $U_j$. Denote the
resulting maps by $G_\delta$ and $U_{j,\delta}$. The latter are
still self-embeddings, since $h_j-2-\delta-s_j\ge-1$, and
$G_\delta U_{j,\delta}=G U_j$. The closed half-plane
$\Re w\ge1+\delta$ misses the closed unit disc. After applying
$\kappa$, the two input discs meet the outer circle only at
$-1$ and $1$, respectively. Proposition~\ref{sep} therefore gives a bounded operator $T_\delta$ on
$\HH\otimes_2\HH$ with values in $\HH$, taking $u\otimes v$ to
$|[F,u]\,[G_\delta,v]\rangle$ for $u,v\in V$. For fixed $u\in V$,
Lemma~\ref{domain} again identifies $T_\delta(u\otimes\,\cdot\,)$
with the marked action on $\Dom$.

Start with $E_k=A_F$. Inductively form bounded maps from the
Hilbert tensor product of the last $k-j+1$ spaces to $\HH$ by
\[
 E_j=T_\delta\circ\big(\mathrm{id}_{\HH}\otimes(A_{U_{j,\delta}} E_{j+1})\big).
\]
Indeed tensoring a bounded map with the identity preserves its
norm, as follows by expanding the first variable in an orthonormal
basis and summing squares. Thus $\norm{E_j}\le\norm{T_\delta}\norm{E_{j+1}}$.
On finite-energy simple tensors these are precisely the tail
vectors, by the unchanged composition of parameters. Pairing $E_1$
with the vacuum gives the required extension by density. Here
$\delta$ is chosen for a fixed finite configuration. We do not
use any bound on $\norm{T_\delta}$ as $\delta$ tends to zero.
\end{proof}

\Needspace{11\baselineskip}
\section*{Statements and Declarations}
\noindent\textbf{Use of artificial intelligence.}
The authors used OpenAI's ChatGPT and Codex in developing
and revising the mathematical arguments, including the circle
transport, local heat estimate, two-disc construction and
analysis of the vacuum coefficient.
The authors are solely responsible for all research content, proofs, conclusions and any errors in this manuscript.

\smallskip
\noindent\textbf{Data availability.}
The arguments are theoretical and use no research datasets.
\par
\ifx\FundingText\empty\else
\smallskip\noindent\textbf{Funding.} \FundingText\par
\fi
\ifx\ConflictText\empty\else
\smallskip\noindent\textbf{Competing interests.} \ConflictText\par
\fi

\Needspace{9\baselineskip}

\end{document}